\documentclass[aps,pra,reprint,notitlepage,superscriptaddress,floatfix,longbibliography,amsmath,amssymb]{revtex4-2}

\usepackage{amsthm,amsfonts,amscd}
\usepackage{booktabs,multirow}
\usepackage{xcolor}
\usepackage{graphicx,adjustbox}
\usepackage{needspace}
\usepackage{comment}
\usepackage{enumitem}
\usepackage{algpseudocode}
\usepackage{mathtools}
\usepackage{tikz}
\usepackage{hyperref,etoolbox}
\usetikzlibrary{positioning,fit,arrows.meta,shapes}

\theoremstyle{definition}

\newtheorem{theorem}{Theorem}
\newtheorem{lemma}{Lemma}

\newtheorem{proposition}{Proposition}

\newcommand{\wt}{\operatorname{wt}}

\newcommand{\supp}{\operatorname{supp}}

\makeatletter
\renewcommand*{\@bibstyle}{apsrev4-2-three-authors}
\newenvironment{notationtable}
  {\par\noindent\begin{minipage}{\linewidth}\def\@captype{table}}
  {\end{minipage}\par}
\newcounter{algorithm}
\newcommand{\fnum@algorithm}{Algorithm~\thealgorithm}
\newcommand{\ext@algorithm}{loa}
\newcommand{\algorithmcaption}[2]{%
  \hrule height .8pt
  \vskip 4pt
  {\small\raggedright\noindent\textbf{#1}\enspace #2\par}%
  \vskip 4pt
  \hrule height .4pt
  \vskip 3pt
}
\newenvironment{algorithmwide}[1][t]
  {\begin{figure*}[#1]%
   \def\@captype{algorithm}%
   \let\@makecaption\algorithmcaption}
  {\par\vskip 3pt\hrule height .8pt\end{figure*}}
\patchcmd{\frontmatter@abstract@produce}
  {\penalty-200\relax}
  {\penalty10000\relax}{}{\PackageError{manuscript}{Could not patch preprint abstract pagination}{}}
\makeatother
\algrenewcommand\algorithmicrequire{\textbf{Input:}}
\algrenewcommand\algorithmicensure{\textbf{Output:}}

\hypersetup{
  colorlinks=true,
  allcolors=blue
}
\newcommand{\insaddress}{Institute of Natural Sciences, Shanghai Jiao Tong University, Shanghai 200240, China}
\begin{document}
\title{Syndrome-based estimation of low logical error rates by error-stratified sampling with dynamic programming}
\author{Kun Tang}
\email{tangkun@sjtu.edu.cn}
\affiliation{\insaddress}
\affiliation{Shanghai UnitaryLab Quantum Technology Co., Ltd., Shanghai 200240, China}
\author{Zichen He}
\email{hezichen@sjtu.edu.cn}
\affiliation{\insaddress}
\author{Pei Zeng}
\email[Corresponding author: ]{peizeng@sjtu.edu.cn}
\affiliation{\insaddress}
\affiliation{School of Physics and Astronomy, Shanghai Jiao Tong University, Shanghai 200240, China}
\date[]{}

\begin{abstract}
Logical error rates $p_L$ of well-protected qubits are too small to measure directly, since a failure is observed only once in about $1/p_L$ shots. A noise model can instead be learned from syndrome data, but converting it into a logical error rate is again a rare-event problem. We present a syndrome-based method that closes this loop. In this method, we first learn a Pauli noise model with nonuniform coefficients from syndrome data. The errors of the learned model are then divided into strata, and strata that contain only correctable errors are skipped. Dynamic programming computes the stratum probabilities and draws conditional samples within each stratum. We prove that, for a family of $[[n,k,d]]$ stabilizer codes, when all local Pauli error probabilities are of the same order as their maximum $\tau$, our method requires $O(C_{\mathrm{syn}}(n,d)/(\tau\varepsilon^2))$ syndrome records and $O(C_{\mathrm{MC}}(n,d)/\varepsilon^2)$ classical samples for a target relative accuracy $\varepsilon$, whereas direct logical counting requires $O(1/(p_L\varepsilon^2))$ shots. For code families with $O(n)$ local noise sources of bounded support and minimum failure order $\Theta(d)$, we obtain $C_{\mathrm{syn}}(n,d)=O(nd^2\log n)$ in the uniform low-noise regime. When $n\tau/d\ll1$, the number of classical samples is reduced exponentially with $d$ relative to direct sampling. In simulations of a distance-15 surface-code memory with $p_L\approx2.9\times10^{-10}$, syndrome learning reached a $10\%$ relative error with $10^6$ syndrome records, whereas direct counting required $6.71\times10^{12}$ shots.
\end{abstract}

\maketitle
\section{Introduction}

Quantum error correction protects encoded information by repeatedly measuring stabilizers and correcting the errors they reveal. When the physical error rate is below threshold, it suppresses the logical error rate~\mbox{\cite{dennisTopologicalQuantumMemory2002b,fowlerSurfaceCodesPractical2012,terhalQuantumErrorCorrection2015}}. Recent experiments on superconducting \cite{googlequantumaiSuppressingQuantumErrors2023,googlequantumaiandcollaboratorsQuantumErrorCorrection2025}, \mbox{ion-trap}~\cite{postlerDemonstrationFaultTolerantSteane2024}, and neutral-atom platforms \cite{bluvsteinLogicalQuantumProcessor2024} have realized quantum error correction and even encoded logical circuits. In these experiments, the logical error rate $p_L$ is the key figure of merit for both the hardware and the decoder. However, $p_L$ decreases exponentially with the code distance $d$, so it becomes harder to estimate as experiments scale up. About $1/p_L$ shots are needed to observe a single logical failure, and direct estimation of $p_L$ to a relative standard error $\varepsilon$ requires $O(1/(p_L\varepsilon^2))$ shots, e.g., $10^{12}$ shots for $p_L=10^{-10}$ and $\varepsilon=10\%$. This shot count makes direct measurement impractical in the regime of small $p_L$ that quantum error correction aims to reach.

Syndrome data provide a way to overcome this limitation. Unlike logical failures, syndromes are obtained in every round of error correction, and their statistics depend directly on the physical noise. Detection event statistics have been used to optimize control parameters \cite{kellyScalableSituQubit2016,sivakReinforcementLearningControl2026a} and update decoder weights \cite{spitzAdaptiveWeightEstimator2018,bhardwajAdaptiveEstimationDrifting2026}. Thus, syndromes provide an accessible source of information for online calibration, even when few logical failures are observed. More generally, syndrome statistics can be used to infer the underlying noise model. Several studies have estimated the error probabilities in detector error models (DEMs) from correlations in syndrome data across error correction rounds \cite{googlequantumaiExponentialSuppressionBit2021,blume-kohoutEstimatingDetectorError2025,takouLogicalErrorEstimation2026a}, and for Pauli noise, the physical and logical noise can be learned from syndrome statistics under suitable conditions \cite{wagnerLearningLogicalPauli2023a,xiaoSituBenchmarkingFaultTolerant2026,zhengEfficientLearningLogical2026a}. Unlike methods that run additional characterization circuits \cite{hockingsScalableNoiseCharacterization2025a}, these approaches use only the syndrome data that error correction already produces. The learned noise models can be used to set device-specific decoder weights and generate training data \cite{darmawanOptimalAdaptationSurfacecode2025,bauschLearningHighaccuracyError2024}, as well as to mitigate errors at the logical level \cite{suzukiQuantumErrorMitigation2022,piveteauErrorMitigationUniversal2021}.

Even with a learned noise model, the logical error rate $p_L$ still has to be computed for a given code and decoder. The general approach is direct Monte Carlo sampling. It requires $(1-p_L)/(\varepsilon^2p_L)$ trials to achieve a relative standard error of $\varepsilon$, with one decoder call per trial. The cost becomes impractical at low $p_L$. Therefore, rare-event methods are needed to reduce the sampling cost. Zheng et al.~\cite{zhengEfficientLearningLogical2026a} enumerated fault combinations up to a fixed low order, but they estimated the number of syndrome records needed for a given relative accuracy of $p_L$ only heuristically. Splitting methods~\cite{bravyiSimulationRareEvents2013,mayerRareEventSimulation2026} reach the rare-event regime by estimating ratios of logical failure probabilities at successive noise strengths. Their estimates can be biased, however, if the sampling misses configurations that cause logical failure. Several methods that stratify by fault count~\cite{heussenDynamicalSubsetSampling2024a,beverlandFailFastTechniques2025a,yeScalableTestingQuantum2026} combine conditional failure rates using binomial weights, but the weights assume equal fault probabilities for all locations in a group. The coefficients of a model learned from a device generally lack this symmetry. Consequently, estimating the logical error rate of a learned noise model requires a method that handles nonuniform coefficients.

\begin{figure*}[t]
\centering
\includegraphics[scale=0.8]{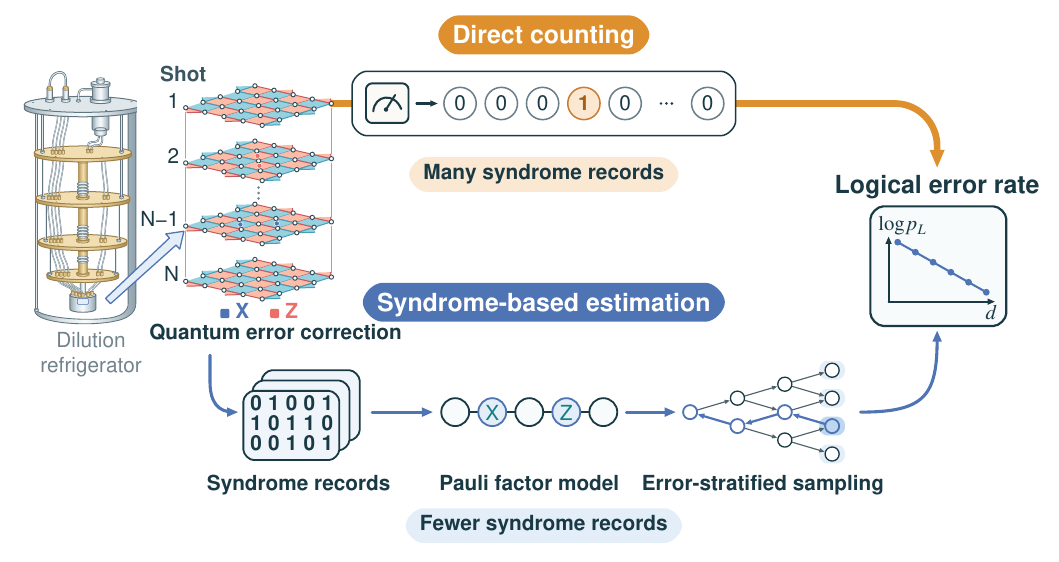}
\caption{Comparison of two routes to estimate the logical error rate. Each layer shows one shot of the $[[25,1,5]]$ surface code, with blue ($X$) and coral ($Z$) dots marking $-1$ check outcomes. Direct counting (upper route) needs many records to observe rare logical failures. The lower route learns a Pauli factor model from fewer syndrome records and estimates its logical error rate by error-stratified sampling. Section~\ref{sec:quantum-sampling} quantifies the reduction in records.}
\label{fig:sampling-overview}
\end{figure*}

This paper proposes a syndrome-based method that estimates the logical error rate of a stabilizer memory directly from syndrome data under a physically relevant sparse error model, with rigorous bounds on its statistical and truncation errors. Fig.~\ref{fig:sampling-overview} compares the two routes. The noise is learned from syndrome statistics as a product of Pauli factors, and \emph{error-stratified sampling} converts the learned coefficients into $p_L$. The method partitions fault configurations into strata. Some strata contain only errors that are too light to cause a logical failure, and these strata are skipped without decoding. Dynamic programming computes the stratum probabilities and draws independent samples within each stratum for nonuniform coefficients, at a cost polynomial in the number of factors. For a stabilizer code with parameters $[[n,k,d]]$, suppose that all local Pauli error probabilities are of the same order as their maximum $\tau$. As $\tau\to0$, error-stratified sampling with optimal allocation requires $O(C_{\mathrm{MC}}(n,d)/\varepsilon^2)$ classical samples for a relative standard error $\varepsilon$, whereas direct sampling requires $\Theta(1/(p_L\varepsilon^2))$ samples. Under the learning conditions of Theorem~\ref{thm:records}, syndrome learning requires $O(C_{\mathrm{syn}}(n,d)/(\tau\varepsilon^2))$ syndrome records for a relative error $\varepsilon$ at fixed confidence, whereas direct logical counting requires $O(1/(p_L\varepsilon^2))$ shots. Both $C_{\mathrm{MC}}(n,d)$ and $C_{\mathrm{syn}}(n,d)$ depend on the code, the decoder, and the noise model and are independent of $\tau$ and $\varepsilon$. Let $d_\star$ be the smallest number of Pauli factors that cause a logical failure. For a code family with $J=O(n)$ local noise sources of bounded support and $d_\star=\Theta(d)$, Eq.~\eqref{eq:syn-constant-bound} of Theorem~\ref{thm:records} gives $C_{\mathrm{syn}}(n,d)=O(nd^2\log n)$. By Eq.~\eqref{eq:mc-ratio-bound} of Theorem~\ref{thm:efficiency}, for any code and decoder, optimally allocated error-stratified sampling uses at most a fraction $(xe^{1-x})^{d_\star}$ of the direct samples, where $x=m_{\mathrm{phy}}c_+\tau/d_\star<1$, $m_{\mathrm{phy}}$ is the number of physical Pauli factors, and $c_+\tau$ is an upper bound on their coefficients. We test both results on surface-code memories under nonuniform local Pauli noise, at a mean local error rate of $3.5\times10^{-4}$ and a distance of $15$. At $10\%$ relative accuracy, error-stratified sampling uses $1.64\times10^{4}$ times fewer classical samples than direct sampling and runs $155$ times faster. The full method reaches the same accuracy with $10^6$ syndrome records per trial, compared with $6.71\times10^{12}$ shots for direct logical counting.

The paper is organized as follows. Section~\ref{sec:background} sets up the noise model, expresses it as a product of Pauli factors, and reviews syndrome-based learning. Section~\ref{sec:method} gives an overview of the method and the complete algorithm before detailing the learning stage and error-stratified sampling. Section~\ref{sec:theory} states the main results on classical sample complexity and syndrome record complexity. Section~\ref{sec:numerics} reports the numerical experiments, and Section~\ref{sec:conclusion} summarizes the results and outlines extensions of the method.

\section{Noise model and syndrome-based learning}\label{sec:background}

\begin{figure*}[htbp]
\centering
\includegraphics[scale=0.8]{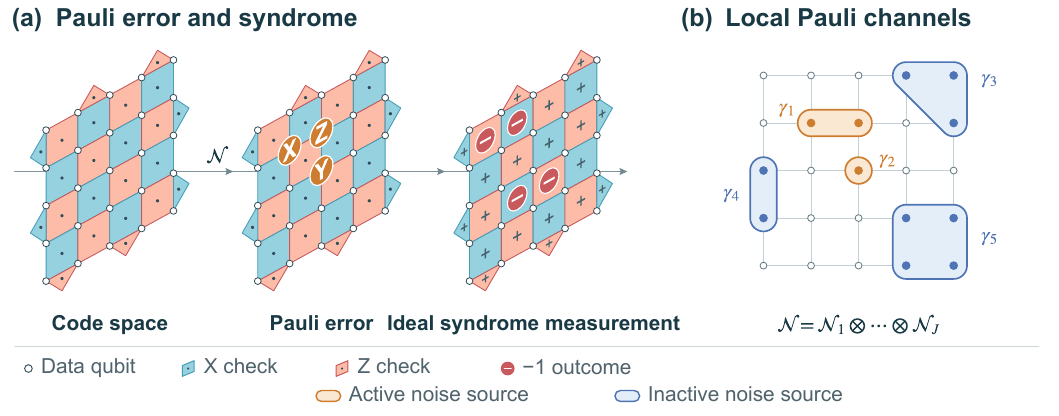}
\caption{Phenomenological local Pauli noise on the $[[25,1,5]]$ rotated surface code. (a) The illustrated error flips two $X$ checks and two $Z$ checks, marked by red minus signs. (b) The five noise sources of Eq.~\eqref{eq:local-noise} have disjoint supports in this example. The noise sources on $\gamma_1$ and $\gamma_2$ apply $X\otimes Z$ and $Y$, respectively. The remaining noise sources, including those on the three-qubit region $\gamma_3$ and the four-qubit region $\gamma_5$, apply the identity in this shot. The local Pauli noise can also be extended to the case of circuit-level noise by considering the spacetime code~\cite{xiaoSituBenchmarkingFaultTolerant2026}.}
\label{fig:stabilizer-memory}
\end{figure*}

For simplicity, we present the method for a stabilizer quantum memory. A fault-tolerant Clifford circuit with Pauli noise can be represented by its spacetime code~\cite{xiaoSituBenchmarkingFaultTolerant2026,zhengEfficientLearningLogical2026a}, so we expect the method to extend to this setting. In each shot of the memory experiment, local Pauli noise acts on the encoded state. The full syndrome is then measured without error, and the Pauli recovery chosen by the decoder is applied. Figure~\ref{fig:stabilizer-memory} illustrates the noise and measurement steps for a rotated surface code. In this section, we examine what repeated syndrome measurements reveal about the noise and under what conditions this information determines the logical error rate of a given decoder.

Section~\ref{sec:background-codes} sets up the notation for stabilizer codes and decoders, and Sec.~\ref{sec:background-noise} introduces the local Pauli noise model. Section~\ref{sec:factor-representation} rewrites the noise as a product of Pauli factors, which is the parametrization used for sampling. Theorem~\ref{thm:equivalence} gives a condition under which this factorization is exact. Theorem~\ref{thm:factor-bounds} then bounds the factor coefficients and shows that they agree with the local error probabilities to first order. Sections~\ref{sec:learning-equations}--\ref{sec:identifiability} review how to estimate the identifiable combinations of these coefficients from syndrome data. These estimates are the input to the sampling method in Sec.~\ref{sec:method}.

\subsection{Pauli errors and stabilizer codes}\label{sec:background-codes}

Let $\mathcal P_n$ denote the $n$-qubit Pauli group modulo phase, whose elements are represented by operators in $\{I,X,Y,Z\}^{\otimes n}$. Modulo phase, $\mathcal P_n$ is isomorphic to $\mathbb F_2^{2n}$, and multiplication becomes binary vector addition. The support of a Pauli operator, its weight, and the set of Pauli operators supported on a region $\gamma\subseteq[n]=\{1,\ldots,n\}$ are
\begin{equation}
 \begin{gathered}
 \supp(E)=\{v\in[n]:E_v\ne I\},\\
 \wt(E)=|\supp(E)|,\\
 \mathcal P(\gamma)=\{E\in\mathcal P_n:\supp(E)\subseteq\gamma\}.
 \end{gathered}
 \label{eq:pauli-support}
\end{equation}
An element of $\mathcal P(\gamma)$ need not act on every qubit of $\gamma$. For $\gamma=\{2,5\}$, for example, both $X_2$ and $X_2Z_5$ belong to $\mathcal P(\gamma)$. Commutation is recorded by the binary symplectic inner product $\langle Q,E\rangle$, which is $0$ when $Q$ and $E$ commute and $1$ when they anticommute. In the binary representations $Q=(q_X,q_Z)$ and $E=(e_X,e_Z)$,
\begin{equation}
 \begin{gathered}
 \langle Q,E\rangle=q_X\cdot e_Z+q_Z\cdot e_X\pmod2,\\
 QE=(-1)^{\langle Q,E\rangle}EQ,
 \end{gathered}
 \label{eq:symplectic-pairing}
\end{equation}
where the second relation holds for any choice of representatives. 

An $[[n,k,d]]$ stabilizer code is specified by $r=n-k$ independent commuting generators $S_1,\ldots,S_r$, with phases chosen so that the code space is their joint $+1$ eigenspace, of dimension $2^k$. The generators generate the stabilizer group $\mathcal S$, which acts trivially on the code space. The Pauli operators that commute with every stabilizer form the centralizer $\mathcal C=\mathcal S^\perp$. An element of $\mathcal C\setminus\mathcal S$ has zero syndrome but still changes the encoded information, so it acts as a nontrivial logical Pauli operator. The code distance is the minimum weight of such an operator,
\[d=\min_{E\in\mathcal C\setminus\mathcal S}\wt(E).\]
An error $E$ flips the measured sign of the generator $S_b$ when the two anticommute, so ideal stabilizer measurement returns the syndrome
\begin{equation}
 s=\sigma(E)=
 (\langle S_1,E\rangle,\ldots,\langle S_r,E\rangle)
 \in\mathbb F_2^r.
 \label{eq:syndrome}
\end{equation}
Since $\ker\sigma=\mathcal C$, distinct errors can share a syndrome, and the decoder must choose among them.

Let $\mathcal D$ be a decoder for the code. For each syndrome $s$ it returns a Pauli recovery $\mathcal D(s)$ with $\sigma(\mathcal D(s))=s$. Thus, the residual error $\mathcal D(\sigma(E))E$ has zero syndrome, and its action on the code space is the element
\begin{equation}
	\ell_{\mathcal D}(E)=\mathcal D(\sigma(E))E\mathcal S
	\label{eq:logical-map}
\end{equation}
of the quotient group $\mathcal C/\mathcal S$. Recovery succeeds if and only if $\ell_{\mathcal D}(E)=\mathcal S$. Errors in the same stabilizer coset $E\mathcal S=\{Eg:g\in\mathcal S\}$ have the same syndrome and the same logical action after recovery. For errors drawn from a distribution $P$, we define the failure indicator $F(E)$, the logical error rate $p_L$, and the probability $\rho_L(\ell)$ of each logical class $\ell$ by
\begin{equation}
	\begin{aligned}
	F(E)&=\mathbf1_{\{\ell_{\mathcal D}(E)\ne\mathcal S\}},\\
	p_L&=\mathbb E_{E\sim P}F(E),\\
	\rho_L(\ell)&=\sum_{E:\ell_{\mathcal D}(E)=\ell}P(E).
	\end{aligned}
	\label{eq:target}
\end{equation}
We study the accuracy and cost of estimating $p_L$. If $F$ is replaced by the indicator $\mathbf1_{\{\ell_{\mathcal D}(E)=\ell\}}$ of a logical class $\ell$, the same procedure estimates $\rho_L(\ell)$. These definitions apply to a single round of ideal syndrome measurement. For repeated syndrome measurements with noisy gates, the code is replaced by the spacetime code of the circuit, whose syndrome is given by the detection events of the measurements~\cite{xiaoSituBenchmarkingFaultTolerant2026}.

\subsection{Local Pauli noise}\label{sec:background-noise}
We next specify the structure of the errors. Physical qubits interact only with their neighbors in the hardware connectivity graph, so we decompose an error $E$ into a product of local errors. This locality assumption is also adopted in Refs.~\cite{xiaoSituBenchmarkingFaultTolerant2026,wagnerLearningLogicalPauli2023a,zhengEfficientLearningLogical2026a}. Accordingly, we model the error distribution $P$ of the quantum memory by $J$ independent local Pauli channels, which we call \emph{noise sources}. A noise source is specified by a known region of qubits and a Pauli channel whose errors are supported within that region. For noise source $j$, the region is $\gamma_j\subseteq[n]$ and the Pauli channel is
\begin{equation}
	\mathcal N_j=\sum_{a\in\mathcal P(\gamma_j)}p_j(a)[a],
	\qquad p_j(a)\ge0,\quad \sum_a p_j(a)=1,
	\label{eq:local-noise}
\end{equation}
where $\rho$ is the input state and $[a]$ denotes the conjugation channel associated with $a$, i.e., $[a](\rho)=a\rho a^\dagger$. We write $r_j=|\gamma_j|$ for the size of the region and $r_{\max}=\max_jr_j$ for the largest support size. Since physical qubits interact only with their neighbors, we treat $r_{\max}$ as a constant. In each shot, noise source $j$ draws a Pauli operator $a_j\in\mathcal P(\gamma_j)$ with probability $p_j(a_j)$ and applies it. As a result, errors on the qubits of one noise source may be correlated, but different noise sources act independently.

The total channel and the total error in one shot are
\begin{equation}
	\mathcal N=\mathcal N_1\circ\cdots\circ\mathcal N_J,\qquad
	E=a_1a_2\cdots a_J.
	\label{eq:global-noise}
\end{equation}
Here each $a_j$ is a random Pauli operator with distribution $p_j$ given in Eq.~\eqref{eq:local-noise}, and the random variables $a_1,\dots,a_J$ are mutually independent. The channel $\mathcal N$ does not depend on the order of composition, because $[a]\circ[b]=[ab]$ and Pauli operators commute up to a phase. Different combinations of noise source outcomes can multiply to the same error, so the probability of $E$ is
\begin{equation}
	P(E)=
	\sum_{\substack{a_j\in\mathcal P(\gamma_j)\\a_1\cdots a_J=E}}
	\prod_{j=1}^{J}p_j(a_j).
	\label{eq:global-error-probability}
\end{equation}

The only condition imposed on the local channels is that the identity term dominates each of them, i.e.
\begin{equation}
	\eta_j=1-p_j(I)<\frac12.
	\label{eq:identity-dominant}
\end{equation}
The error probabilities may vary across noise sources. We let $\eta<1/2$ be a uniform upper bound, so that $\eta_j\le\eta$ for all $j$. Condition~\eqref{eq:identity-dominant} ensures that all Pauli eigenvalues are positive, so the logarithms used in the learning procedure are real. This condition is sufficient but not necessary for positivity of the Pauli eigenvalues. For example, a single-qubit depolarizing channel has all Pauli eigenvalues positive even when $1/4<p_j(I)<1/2$.

\subsection{Pauli eigenvalues and Pauli factors}\label{sec:factor-representation}

The total error distribution in Eq.~\eqref{eq:global-error-probability} sums over all combinations of noise source outcomes, which makes it difficult to learn directly. Instead, we characterize the noise by its Pauli eigenvalues. This characterization has three advantages. First, the eigenvalues determine the error distribution through an invertible linear transform. Second, the composition of independent noise sources becomes a product of local eigenvalues, so the log eigenvalues are linear in the local parameters. Third, the eigenvalue of a stabilizer product equals the expectation value of a syndrome parity, and Sec.~\ref{sec:learning-equations} shows that it can be estimated directly from syndrome records. For $Q\in\mathcal P_n$, define the character $\chi_Q(E)=(-1)^{\langle Q,E\rangle}$, which satisfies $\chi_Q(EE')=\chi_Q(E)\chi_Q(E')$. Since $[E]^\dagger(Q)=\chi_Q(E)Q$, the eigenvalue of $\mathcal N$ on $Q$ is~\cite{wagnerLearningLogicalPauli2023a}
\begin{equation}
	\lambda(Q)=\sum_{E\in\mathcal P_n}P(E)\chi_Q(E),
	\qquad \mathcal N^\dagger(Q)=\lambda(Q)Q,
	\label{eq:eigenvalue}
\end{equation}
where $\mathcal N^\dagger$ is the adjoint channel, defined by ${\operatorname{Tr}}[O\mathcal N(\rho)]={\operatorname{Tr}}[\mathcal N^\dagger(O)\rho]$. Thus, $\lambda(Q)$ is the factor by which the noise scales the expectation value of $Q$. Exactly half of the Pauli operators in $\mathcal P_n$ anticommute with any nonidentity Pauli operator, so the characters satisfy $\sum_{Q\in\mathcal P_n}\chi_Q(E)=4^n\delta_{E,I}$. Using this orthogonality relation to invert the transform in Eq.~\eqref{eq:eigenvalue}, we obtain
\begin{equation}
	P(E)=4^{-n}\sum_{Q\in\mathcal P_n}\lambda(Q)\chi_Q(E).
	\label{eq:fourier-inverse}
\end{equation}

This transform is not restricted to the total channel. Each local channel $\mathcal N_j$ in Eq.~\eqref{eq:global-noise} acts only on $\gamma_j$, so its probabilities and eigenvalues are related by the same transform over $\mathcal P(\gamma_j)$. For noise source $j$, the probability vector $\boldsymbol p_j$ and the eigenvalue vector $\boldsymbol\lambda_j$ each have $4^{r_j}$ entries, indexed by $\mathcal P(\gamma_j)$ in a common order. With the $\pm1$ matrix $W_j[B,a]=\chi_B(a)$, they are related by
\begin{equation}
	\boldsymbol\lambda_j=W_j\boldsymbol p_j,\qquad
	W_j^{\mathsf T}W_j=4^{r_j}I,\qquad
	\boldsymbol p_j=4^{-r_j}W_j^{\mathsf T}\boldsymbol\lambda_j.
	\label{eq:local-fourier-matrix}
\end{equation}
Every Pauli operator is an eigenoperator of every local channel, and hence
\begin{equation}
	\begin{aligned}
	\lambda(Q)&=\prod_{j=1}^{J}\lambda_j(Q|_{\gamma_j}),\\
	\lambda_j(B)&=1-2\sum_{a:\langle B,a\rangle=1}p_j(a)
	\ge1-2\eta_j>0,
	\end{aligned}
	\label{eq:lambda-product}
\end{equation}
where $Q|_{\gamma_j}$ is the restriction of $Q$ to the $j$-th support $\gamma_j$. Positivity follows from Eq.~\eqref{eq:identity-dominant}, and taking logarithms turns the product into the sum $\log\lambda(Q)=\sum_j\log\lambda_j(Q|_{\gamma_j})$. 

To obtain a linear parametrization of the log eigenvalues, we use products of Pauli factors. For a nonidentity Pauli operator $P$ and a real coefficient $q<1/2$, define the Pauli factor
\begin{equation}
	\mathcal B_P(q)=(1-q)[I]+q[P].
	\label{eq:binary-factor}
\end{equation}
For $0\le q<1/2$, this Pauli factor is a Pauli channel that applies $P$ with probability $q$ and leaves the state unchanged otherwise. For $q<0$, the weight of $[P]$ is negative, so $\mathcal B_P(q)$ is not completely positive and is not a physical channel. Such coefficients are still required, because a product of factors with nonnegative coefficients cannot reproduce every correlation between the Pauli errors of a noise source $j$ in Eq.~\eqref{eq:local-noise}. Its eigenvalue on a Pauli observable $Q$ is $(1-q)+q\chi_Q(P)=(1-2q)^{\langle Q,P\rangle}$, so the log eigenvalue is $\langle Q,P\rangle\log(1-2q)$. For each noise source $j$, we introduce one factor $\mathcal B_a(q_{j,a})$ for each $a\in\mathcal P(\gamma_j)\setminus\{I\}$. Composing these factors across all noise sources gives
\begin{equation}
	\mathcal N_{\rm fac}
	=\mathop{\circ}_{j=1}^{J}
	\left(\mathop{\circ}_{a\in\mathcal P(\gamma_j)\setminus\{I\}}
	\mathcal B_a(q_{j,a})\right).
	\label{eq:global-factor-representation}
\end{equation}

The local model of Eq.~\eqref{eq:local-noise} and the product of Pauli factors in Eq.~\eqref{eq:global-factor-representation} are two different parametrizations of the same noise. In the local model, each noise source applies one Pauli operator per shot. In the factorization, a single term may include nonidentity Pauli operators from several factors of the same noise source, and the corresponding error is the product of these Pauli operators. For this reason, the coefficients $q_{j,a}$ generally differ from the probabilities $p_j(a)$ even when the two parametrizations represent the same channel. The factorization can require negative coefficients. We call a weight that arises in this way a quasiprobability~\cite{temmeErrorMitigationShortDepth2017}. Appendix~\ref{app:signed} states the properties that the sampler requires. The following theorem applies the parametrization of Ref.~\cite{zhengEfficientLearningLogical2026a} to each local source and gives a sufficient condition for factorization.

\begin{theorem}[Model equivalence]\label{thm:equivalence}
Suppose the local channels satisfy Eq.~\eqref{eq:identity-dominant}. For each noise source $j$ of Eq.~\eqref{eq:local-noise}, with one Pauli factor for each nonidentity local Pauli operator, there is a unique set of coefficients $q_{j,a}<1/2$ such that
\begin{equation}
 \mathcal N_j=
 \mathop{\circ}_{a\in\mathcal P(\gamma_j)\setminus\{I\}}
 \mathcal B_a(q_{j,a}).
 \label{eq:local-factorization}
\end{equation}
\end{theorem}

We prove Theorem~\ref{thm:equivalence} in Appendix~\ref{app:factorization} and outline the construction here. Composing Eq.~\eqref{eq:local-factorization} over the noise sources gives $\mathcal N_{\rm fac}=\mathcal N$, so the problem reduces to determining the coefficients of each source. These coefficients follow from the local eigenvalues through a linear equation. With rows and columns indexed by the nonidentity Pauli operators $B,a\in\mathcal P(\gamma_j)$, define
\begin{equation}
	H_j[B,a]=\langle B,a\rangle
	=\frac{1-\chi_B(a)}2,\qquad
	\xi_{j,a}=\log(1-2q_{j,a}).
	\label{eq:local-factor-matrix}
\end{equation}
Multiplying the factor eigenvalues gives $\log\boldsymbol\lambda_j'=H_j\boldsymbol\xi_j$, where the prime indicates that the identity entry is omitted. The matrix $H_j$ is invertible. If $W_j'$ denotes $W_j$ without its identity row and column, then
\[
H_j^{-1}=-\frac{2}{4^{r_j}}W_j',\qquad
q_{j,a}=\frac{1-e^{\xi_{j,a}}}{2}.
\]

For a single local Pauli channel, the following theorem relates the factor coefficients of Eq.~\eqref{eq:local-factor-matrix} to the error probabilities of Eq.~\eqref{eq:local-noise} and bounds the difference between them.

\begin{theorem}[Bounds on factor coefficients]\label{thm:factor-bounds}
Let a local Pauli channel supported on $\gamma$ have error distribution $p$ with $p(I)>1/2$, and write
\[
 N_{\mathrm{loc}}=4^{|\gamma|},\qquad \eta=1-p(I),\qquad \lambda_0=1-2\eta>0.
\]
Let $q_a<1/2$ be the factor coefficients of Theorem~\ref{thm:equivalence}, and let $\xi_a=\log(1-2q_a)$. For each $a\in\mathcal P(\gamma)\setminus\{I\}$,
\begin{equation}
 \frac{1-\lambda_0^{-(1-2/N_{\mathrm{loc}})}}2
 \le q_a\le\eta,\qquad
 |q_a|\le\frac{\eta}{\lambda_0},
 \label{eq:factor-coefficient-bounds}
\end{equation}
the log parameter and the original probability satisfy
\begin{equation}
 \left|-\frac{\xi_a}2-p(a)\right|
 \le\frac{\eta^2+\sum_{b\ne I}p(b)^2}{2\lambda_0}
 \le\frac{\eta^2}{\lambda_0},
 \label{eq:factor-log-probability-bound}
\end{equation}
and the factor coefficient satisfies
\begin{equation}
 |q_a-p(a)|
 \le\frac{\eta^2}{\lambda_0}
    +\frac{\eta^2}{\lambda_0^2}
       \exp\!\left(\frac{2\eta}{\lambda_0}\right).
 \label{eq:factor-probability-bound}
\end{equation}
Consequently, as $\eta\to0$,
\begin{equation}
 q_a=p(a)+O(\eta^2),\qquad
 -\frac{\xi_a}2=p(a)+O(\eta^2).
 \label{eq:factor-low-noise}
\end{equation}
\end{theorem}

Theorem~\ref{thm:factor-bounds} has two consequences that are used later. First, the coefficients and the local probabilities agree to first order, so a coefficient can be read as an error probability in the low noise regime. Second, negativity is a second-order effect. By Eq.~\eqref{eq:factor-probability-bound}, a coefficient can be negative only if the corresponding probability $p(a)$ is itself of order $\eta^2$, and its magnitude is then also of order $\eta^2$. This is why the cost of handling signs remains small, as Sec.~\ref{sec:estimator-bounds} shows. Appendix~\ref{app:factor-bounds} gives the proof.

We now return to the total channel. The factors in Eq.~\eqref{eq:global-factor-representation} are labeled by noise source, so a single Pauli operator can be supplied by more than one source. The candidates are the distinct nonidentity Pauli operators supported within at least one region $\gamma_j$ of Eq.~\eqref{eq:local-noise},
\[
\mathcal K=\bigcup_j\bigl(\mathcal P(\gamma_j)\setminus\{I\}\bigr)
=\{P_1,\ldots,P_{m_{\mathrm{phy}}}\},
\]
where $m_{\mathrm{phy}}=|\mathcal K|$ is the number of candidates. Merging the factors with the same Pauli operator gives one factor for each candidate, so the merged model has $m_{\mathrm{phy}}$ factors. The coefficient and the log parameter of the merged factor $i$ are
\begin{equation}
	\begin{aligned}
	1-2q_i&=\prod_{(j,a):\,a\mapsto P_i}(1-2q_{j,a}),\\
	x_i&=\log(1-2q_i)=\sum_{(j,a):\,a\mapsto P_i}\xi_{j,a},
	\end{aligned}
	\label{eq:merge}
\end{equation}
where $a\mapsto P_i$ means that the local Pauli operator $a$ embeds as $P_i$ in the full system. The total channel and its log eigenvalues then take the form
\begin{equation}
	\mathcal N=\mathop{\circ}_{i=1}^{m_{\mathrm{phy}}}\mathcal B_{P_i}(q_i),
	\qquad
	\log\lambda(Q)=\sum_{i=1}^{m_{\mathrm{phy}}}\langle Q,P_i\rangle x_i.
	\label{eq:global-factor-model}
\end{equation}

\subsection{Learning equations from syndrome data}\label{sec:learning-equations}

We now derive learning equations that determine the factor parameters from syndrome data. Equation~\eqref{eq:global-factor-model} relates these parameters linearly to the log eigenvalues, so the first step is to estimate eigenvalues from the syndrome records. A syndrome record contains the error only through its syndrome $\sigma(E)$, so it can provide only the eigenvalues of products of stabilizer generators. Let $s^{(1)},\ldots,s^{(N_{\mathrm{syn}})}\in\mathbb F_2^r$ be the syndrome records of $N_{\mathrm{syn}}$ independent shots under the same noise. An error $E$ gives the product $M_u=\prod_{b=1}^rS_b^{u_b}$, with $u\in\mathbb F_2^r$, the outcome $(-1)^{u\cdot\sigma(E)}$, so a syndrome record $s$ also gives the outcome $(-1)^{u\cdot s}$ of every such product. Thus, the eigenvalue of $M_u$ and its empirical estimate are
\begin{equation}
	\lambda(M_u)=\mathbb E(-1)^{u\cdot s},\qquad
	\widehat\lambda(M_u)=\frac1{N_{\mathrm{syn}}}
	\sum_{v=1}^{N_{\mathrm{syn}}}(-1)^{u\cdot s^{(v)}}.
	\label{eq:syndrome-eigenvalue}
\end{equation}

Equation~\eqref{eq:syndrome-eigenvalue} gives an estimate for each of the $2^r-1$ nonidentity stabilizer products, but this number grows exponentially with $r$. We use only a subset of $N_{\mathrm{mes}}$ products $M_{u_l}$ with $l=1,\ldots,N_{\mathrm{mes}}$ as observables. Each syndrome record gives the outcomes of all $N_{\mathrm{mes}}$ observables at once, so all eigenvalues are estimated from the same $N_{\mathrm{syn}}$ records. 

The estimated eigenvalues of these observables are the input to the learning equations. By Eq.~\eqref{eq:global-factor-model}, their logarithms $y_l=\log\lambda(M_{u_l})$ depend linearly on the factor parameters $x_i$, and the learning equations are
\begin{equation}
	y=A^{(0)}x,\qquad
	A^{(0)}_{li}
	=\langle M_{u_l},P_i\rangle
	=[u_l\cdot\sigma(P_i)]_2,
	\label{eq:linear-learning}
\end{equation}
where $[\cdot]_2$ reads a parity in $\mathbb F_2$ as the real number $0$ or $1$. Thus, $A^{(0)}_{li}=1$ if observable $l$ anticommutes with candidate $i$, and $A^{(0)}_{li}=0$ otherwise. The matrix $A^{(0)}\in\mathbb R^{N_{\mathrm{mes}}\times{m_{\mathrm{phy}}}}$ depends only on the code and the candidate set, not on the unknown coefficients. 

In general Eq.~\eqref{eq:linear-learning} cannot be solved for the individual $x_i$, because candidates with the same syndrome have identical columns in $A^{(0)}$. The syndrome data distinguish candidates only by their syndrome. Therefore, we group the candidates with the same syndrome and call the group a \emph{syndrome class}~\cite{zhengEfficientLearningLogical2026a}. The class with syndrome $c$ consists of the candidates
\begin{equation}
	\mathcal K_c=\{P_i\in\mathcal K:\sigma(P_i)=c\},
	\label{eq:syndrome-class}
\end{equation}
and only the sum of the log parameters within each syndrome class can be determined from syndrome data.

Let $\mathcal V=\{\sigma(P):P\in\mathcal K\}\setminus\{0\}$ be the set of nonzero syndrome class labels, and let $m_{\mathrm{cls}}=|\mathcal V|$ be their number. For each $c\in\mathcal V$, we define three equivalent \emph{syndrome class parameters}. The log parameter $t_c$ is the unknown of the learning equations, the eigenvalue factor $\theta_c$ is the product of the factors $1-2q_i$ in the class, and the factor coefficient $q_c$ is the coefficient of the class viewed as a single Pauli factor. These parameters are related by
\begin{equation}
	\begin{aligned}
		t_c&=\sum_{P_i\in\mathcal K_c}x_i,\\
		\theta_c&=e^{t_c}=\prod_{P_i\in\mathcal K_c}(1-2q_i),\\
		q_c&=\frac{1-\theta_c}{2}.
	\end{aligned}
	\label{eq:class-parameter}
\end{equation}
We list the elements of $\mathcal V$ as $c_1,\ldots,c_{m_{\mathrm{cls}}}$ and collect the terms of Eq.~\eqref{eq:linear-learning} by syndrome class. The learning equations then take the form
\begin{equation}
	y=At,\qquad
	A_{l c}=[u_l\cdot c]_2,\qquad
	A\in\mathbb R^{N_{\mathrm{mes}}\times m_{\mathrm{cls}}},
	\label{eq:class-design-matrix}
\end{equation}
where $t=(t_c)_{c\in\mathcal V}$. 

Equation~\eqref{eq:class-design-matrix} is a linear system for the $m_{\mathrm{cls}}$ syndrome class parameters $t_c$. When $A$ has full column rank, the solution is unique and the syndrome class parameters are determined by the measured log eigenvalues~\cite{zhengEfficientLearningLogical2026a}. Each syndrome class can then be represented by a single Pauli factor. We choose a representative $E_c\in\mathcal K_c$ for each $c\in\mathcal V$ and form the \emph{reduced factor model} with the $m_{\mathrm{cls}}$ factors $\mathcal B_{E_c}(q_c)$. Section~\ref{sec:identifiability} examines when this reduced model has the same logical noise as the physical model.

\subsection{What the syndromes determine}\label{sec:identifiability}
Equation~\eqref{eq:class-design-matrix} relates the measured log eigenvalues to the syndrome class parameters $t_c$. Two questions remain before these parameters can be used to estimate the logical error rate.
\begin{enumerate}[label=(\roman*),leftmargin=*]
	\item When does the matrix $A$ have full column rank, so that the syndrome class parameters $t_c$ are uniquely determined?
	\item Do the syndrome class parameters $t_c$ determine the logical noise, and hence the logical error rate $p_L$, of the given decoder?
\end{enumerate}
We address them in order.

To answer the first question, consider first the set of all observables. Let $A_{\rm all}$ be the matrix with one row for each $u\in\mathbb F_2^r\setminus\{0\}$. Character orthogonality gives~\cite{zhengEfficientLearningLogical2026a}
\begin{equation}
	A_{\rm all}^{\mathsf T}A_{\rm all}
	=2^{r-2}(I_{m_{\mathrm{cls}}}+\boldsymbol1_{m_{\mathrm{cls}}}\boldsymbol1_{m_{\mathrm{cls}}}^{\mathsf T}),
	\label{eq:full-design-gram}
\end{equation}
where $\boldsymbol1_{m_{\mathrm{cls}}}$ is the all-ones column vector of length $m_{\mathrm{cls}}$. Appendix~\ref{app:learning-matrix} gives the derivation. The right-hand side is positive definite, so $A_{\rm all}$ has full column rank and the full syndrome distribution determines every $t_c$ uniquely, even when the syndromes $c$ are linearly dependent over $\mathbb F_2$. With a subset of the observables, the matrix $A$ consists of the selected rows of $A_{\rm all}$, and the syndrome class parameters remain uniquely determined if and only if $\operatorname{rank}_{\mathbb R}A=m_{\mathrm{cls}}$. With observables drawn uniformly at random, this condition holds with high probability for $N_{\mathrm{mes}}=O(m_{\mathrm{cls}}\log m_{\mathrm{cls}})$ observables. Appendix~\ref{app:random-observables} gives the result.

The second question is whether the syndrome class parameters determine the logical noise. Equation~\eqref{eq:logical-map} shows that errors in the same stabilizer coset have the same logical action after recovery, so the logical error rate depends on $P$ only through the coset distribution. The Fourier coefficients of this distribution are the eigenvalues of the noise on the centralizer $\mathcal C=\mathcal S^\perp$, since the character $\chi_Q(E)$ is constant on each stabilizer coset if and only if $Q\in\mathcal C$. It follows that the syndrome class parameters determine the logical noise if they determine these eigenvalues.

However, the eigenvalues on $\mathcal C$ are not directly accessible. Syndrome measurements give direct access only to the eigenvalues on $\mathcal S$, since the observables $M_u$ of Eq.~\eqref{eq:syndrome-eigenvalue} are products of stabilizer generators. Since $\mathcal C$ is in general larger than $\mathcal S$, the syndrome class parameters determine the logical noise only when the eigenvalues on $\mathcal S$ determine those on all of $\mathcal C$. The learning equations of Sec.~\ref{sec:learning-equations} determine the syndrome class parameters $t_c$ from these eigenvalues. For the parameters $t_c$ to determine the eigenvalues on the whole centralizer, it suffices that the candidates of a syndrome class differ by a stabilizer~\cite{wagnerLearningLogicalPauli2023a,xiaoSituBenchmarkingFaultTolerant2026,zhengEfficientLearningLogical2026a}. Two such candidates act identically on the code space and have the same commutation relation with every $Q\in\mathcal C$. Requiring this for every syndrome class gives the condition on the candidate set
\begin{equation}
	a,b\in\mathcal K\cup\{I\},\quad \sigma(a)=\sigma(b)
	\quad\Longrightarrow\quad ab\in\mathcal S.
	\label{eq:uniqueness-condition}
\end{equation}
Under this condition, the eigenvalues of the noise on the centralizer are expressed through the eigenvalue factors $\theta_c$ and the representatives $E_c$ as
\begin{equation}
	\lambda(Q)=\prod_{c\in\mathcal V}\theta_c^{\langle Q,E_c\rangle},\qquad Q\in\mathcal C.
	\label{eq:centralizer-spectrum}
\end{equation}
Consequently, the syndrome class parameters determine $\overline P(E\mathcal S)=\sum_{g\in\mathcal S}P(Eg)$, and the decoder maps each coset to a logical class, so the parameters also determine $\rho_L$ and $p_L$. The reduced factor model of Sec.~\ref{sec:learning-equations} gives the same logical quantities. The uniqueness of the logical noise is restated as Proposition~\ref{prop:uniqueness} in Appendix~\ref{app:logical-uniqueness}.

We remark that condition~\eqref{eq:uniqueness-condition} can be checked from the supports alone. Let $a\in\mathcal P(\gamma_j)$ and $b\in\mathcal P(\gamma_{j'})$ be local Pauli operators of noise sources $j$ and $j'$ in Eq.~\eqref{eq:local-noise}. If $a$ and $b$ have the same syndrome, then $ab$ commutes with every stabilizer and is supported on $\gamma_j\cup\gamma_{j'}$. When $|\gamma_j\cup\gamma_{j'}|<d$, the definition of the code distance gives $ab\in\mathcal S$. Hence, condition~\eqref{eq:uniqueness-condition} holds whenever $|\gamma_j\cup\gamma_{j'}|<d$ for every pair of noise sources, and in particular whenever $2r_{\max} <d$. For the full candidate set, the condition is equivalent to $\mathcal P(\gamma_j\cup\gamma_{j'})\cap\mathcal C\subseteq\mathcal S$ for all $j,j'$~\cite{xiaoSituBenchmarkingFaultTolerant2026}.

\section{Syndrome-based estimation method}\label{sec:method}

Section~\ref{sec:background} showed how syndrome records determine the coefficients of a Pauli factor model. The logical error rate of the learned model is the total probability of the error configurations on which the decoder fails, and evaluating this probability is a separate problem from learning the coefficients. At low noise, logical failures are rare, so a direct Monte Carlo simulation makes almost all of its decoder calls on errors that the decoder corrects. This section addresses this problem by grouping errors into strata and discarding the strata that contain only errors that the decoder always corrects.

\subsection{Overview}\label{sec:method-overview}

\begin{figure*}[tbp]
\centering
\includegraphics[width=0.8\linewidth]{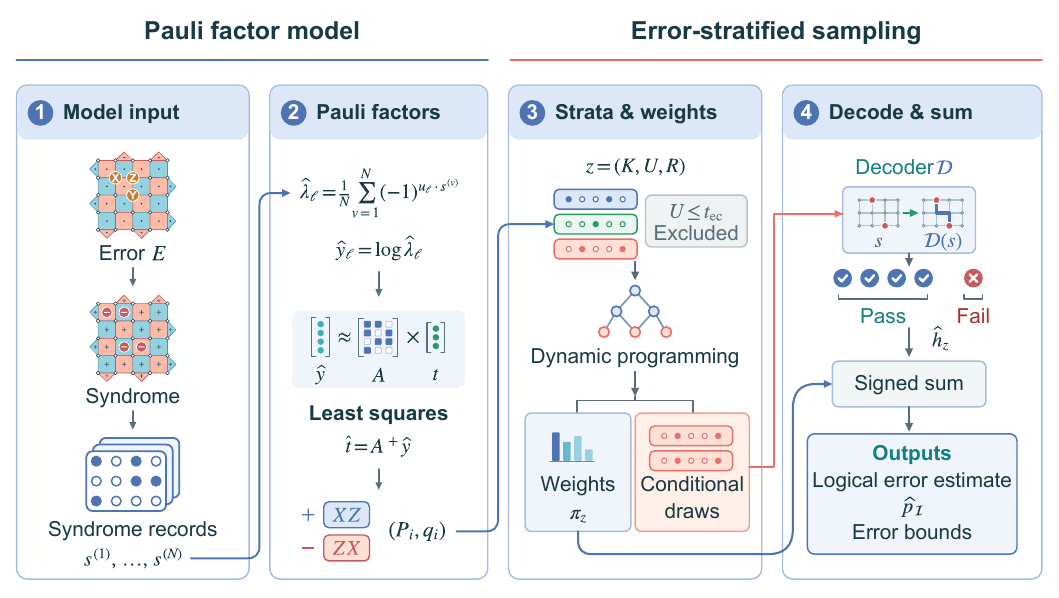}
\caption{Workflow of the syndrome-based method. For each $u_l$, averaging the parity outcomes $(-1)^{u_l\cdot s^{(v)}}$ over $N=N_{\rm syn}$ syndrome records gives $\widehat\lambda_l$. In step~2, the least-squares fit gives the estimates $\widehat t_c$ of the class parameters, and the sampler receives the factors $(P_i,q_i)=(E_{c_i},\widehat q_{c_i})$. In the examples, $+$ beside $X\otimes Z$ indicates $q_i>0$, and $-$ beside $Z\otimes X$ indicates $q_i<0$. For known noise, the workflow starts at step~2 by factorizing the local channels and merging factors with the same Pauli operator. The weights $\pi_z$ and decoded failure fractions $\widehat h_z$ enter the signed sum in Eq.~\eqref{eq:estimator}.}
\label{fig:workflow}
\end{figure*}

We now give an overview of the method. We assume knowledge of a stabilizer code, a decoder, and the supports $\gamma_j$ of the local noise sources in Eq.~\eqref{eq:local-noise}, whereas the local error probabilities $p_j$ are unknown. Using $N_{\mathrm{syn}}$ syndrome records as the sole experimental input, we estimate $p_L$ and bound the statistical and truncation errors. The method has two stages, summarized in Fig.~\ref{fig:workflow} and Algorithm~\ref{alg:method}.

Stage~1 estimates the syndrome class coefficients from the syndrome records, a step that we call syndrome learning. It estimates the eigenvalues of $N_{\mathrm{mes}}$ stabilizer products, solves the learning equations of Sec.~\ref{sec:learning-equations} by least squares, and returns one Pauli factor for each of the $m_{\mathrm{cls}}$ nonzero syndrome classes of Eq.~\eqref{eq:syndrome-class}. This stage works entirely at the physical level. Because its statistics involve only physical error rates, the number of syndrome records it needs scales with the inverse physical error rate and not with $1/p_L$.

Stage~2 estimates the logical error rate by error-stratified sampling, as specified in Algorithm~\ref{alg:stratified-sampling}. Its input is the list of factors $(E_{c_i},\widehat q_{c_i})_{i=1}^{m_{\mathrm{cls}}}$ returned by Stage~1. When the noise model is known, we skip Stage~1 and apply Algorithm~\ref{alg:stratified-sampling} directly to the merged physical factors $(P_i,q_i)_{i=1}^{m_{\mathrm{phy}}}$ of Eq.~\eqref{eq:global-factor-model}. For a list of $m$ input factors, the $2^m$ selections of factors are partitioned into strata, and the strata that the decoder always corrects are removed. Dynamic programming then computes the probability of every remaining stratum and generates conditional samples within each stratum, so that decoder calls are made only to estimate the failure rate of strata that can fail.

Under the uniqueness condition~\eqref{eq:uniqueness-condition}, the syndrome class factors with the true coefficients $q_c$ have the same logical error rate as the physical model. Stage~2 uses the estimates $\widehat q_c$ in their place and thus evaluates the logical error rate $p_L(\widehat q)$ of the learned model, which differs from $p_L$ only by the learning error.

\begin{algorithmwide}[!t]
 \caption{Syndrome-based estimation of the logical error rate}\label{alg:method}
 \begin{algorithmic}[1]
 \Require Stabilizer generators $(S_a)_{a=1}^{r}$, local supports
 $(\gamma_j)_{j=1}^{J}$, decoder $\mathcal D$ with correction radius $t_{\rm ec}$ of Eq.~\eqref{eq:correction-radius},
 syndrome records $(s^{(v)})_{v=1}^{N_{\rm syn}}$,
 learning settings $(N_{\mathrm{mes}},\kappa)$, and
 sampling settings $(\varepsilon_{\rm tr},N_{\rm MC},\delta_{\rm MC})$
 \Ensure Estimate $\widehat p_L$ of $p_L$, statistical bound $B_{\rm MC}$, truncation bound $B_{\rm tr}$
 \Statex \textbf{Stage 1, syndrome learning}
 \State Group the candidates in $\mathcal K$ by syndrome and choose a representative $E_{c_i}\in\mathcal K_{c_i}$ for $i=1,\ldots,m_{\mathrm{cls}}$
 \State Draw $u_1,\ldots,u_{N_{\mathrm{mes}}}\in\mathbb F_2^r$ uniformly at random and set $A_{lc}\gets[u_l\cdot c]_2$, redrawing if the check~\eqref{eq:observable-near-isometry} fails
 \State $\widehat y_l\gets\log\bigl[N_{\mathrm{syn}}^{-1}\sum_{v}(-1)^{u_l\cdot s^{(v)}}\bigr]$ for $l=1,\ldots,N_{\mathrm{mes}}$
 \State $\widehat t\gets A^+\widehat y$ and $\widehat q_c\gets(1-e^{\widehat t_c})/2$ for $c\in\mathcal V$
 \Statex \textbf{Stage 2, error-stratified sampling}
 \State \Return the output of Algorithm~\ref{alg:stratified-sampling} with $(E_{c_i},\widehat q_{c_i})_{i=1}^{m_{\mathrm{cls}}}$, $\mathcal D$, $t_{\rm ec}$, $\varepsilon_{\rm tr}$, $N_{\mathrm{MC}}$, and $\delta_{\rm MC}$ as inputs
 \end{algorithmic}
\end{algorithmwide}

\subsection{From syndrome records to a factor model (Stage 1)}\label{sec:method-learning}

Stage~1 applies the learning procedure reviewed in Secs.~\ref{sec:learning-equations}--\ref{sec:identifiability}.

\textbf{What is learned.} Stage~1 estimates the coefficient $q_c$ of each nonzero syndrome class $c\in\mathcal V$. This coefficient is defined in Eq.~\eqref{eq:class-parameter}. Syndromes cannot distinguish the candidates within a class. However, by Eq.~\eqref{eq:centralizer-spectrum} the logical noise does not depend on that distinction either, so nothing relevant to $p_L$ is lost.

\textbf{How it is learned.} Stage~1 is a linear regression on log eigenvalues and proceeds in three steps. First, before any data are taken, we draw $N_{\mathrm{mes}}$ row indices $u_l$, each from $r$ uniform bits, form the matrix $A$ of Eq.~\eqref{eq:class-design-matrix}, and check the near-isometry condition~\eqref{eq:observable-near-isometry}. The indices are redrawn if the check fails. This condition requires the selected rows of the full character matrix to preserve its orthogonality up to a distortion $\kappa$, and $\kappa$ bounds how strongly least squares amplifies the statistical errors. Second, we estimate the eigenvalue of each stabilizer product $M_{u_l}$ from the syndrome records by Eq.~\eqref{eq:syndrome-eigenvalue} and take logarithms to obtain the data $\widehat y$. Finally, the least-squares solution $\widehat t=A^+\widehat y$ estimates the syndrome class parameters $t_c$, and Eq.~\eqref{eq:class-parameter} gives the coefficient estimates $\widehat q_c=(1-e^{\widehat t_c})/2$. The regression is valid under three conditions, namely the identity dominance of every local channel in Eq.~\eqref{eq:identity-dominant}, the uniqueness condition~\eqref{eq:uniqueness-condition} that candidates with equal syndromes differ by a stabilizer, and the full column rank of $A$. 

\textbf{What is passed on.} Stage~1 passes the factors $(E_{c_i},\widehat q_{c_i})_{i=1}^{m_{\mathrm{cls}}}$ to Stage~2. Stage~2 then evaluates $p_L(\widehat q)$, the logical error rate of the learned model. Three features of these factors shape the design of Stage~2. First, the coefficients are nonuniform, because they are learned from the device. Second, some of them may be negative, both because factor coefficients can be negative at second order by Theorem~\ref{thm:factor-bounds} and because of statistical fluctuations in $\widehat t$. Finally, the number of factors can be large. For the surface codes simulated in this work, $m_{\mathrm{cls}}$ grows from $331$ at $d=5$ to $3811$ at $d=15$. To handle these features, the sampler is designed to accept arbitrary real coefficients below $1/2$, with a cost polynomial in the number $m$ of input factors.

\subsection{Error-stratified sampling (Stage 2)}\label{sec:method-ess}

We now consider a general list of $m$ Pauli factors $(P_i,q_i)_{i=1}^{m}$ with real coefficients $q_i<1/2$, and throughout this subsection $P_i$ and $q_i$ refer to this input list. For the learned model, the list is $(E_{c_i},\widehat q_{c_i})_{i=1}^{m_{\mathrm{cls}}}$. For a known noise model, it consists of the $m_{\mathrm{phy}}$ merged physical factors. We define a \emph{selection} as a vector $\boldsymbol a=(a_1,\ldots,a_m)\in\{0,1\}^m$ in which $a_i=1$ means that factor $i$ applies its Pauli operator. Expanding the product of the factors assigns to each selection an error and a quasiprobability,
\begin{equation}
 E(\boldsymbol a)=\prod_{i=1}^m P_i^{a_i},\qquad
 \omega(\boldsymbol a)=\prod_{i=1}^mq_i^{a_i}(1-q_i)^{1-a_i}.
 \label{eq:configuration-error}
\end{equation}
The Pauli product accounts for cancellations between factors with overlapping supports, and $\omega$ is a probability distribution over selections when all $q_i\ge0$ and a signed measure otherwise. In terms of $\omega$, the logical error rate of the input model is
\begin{equation}
 p_L=\sum_{\boldsymbol a\in\{0,1\}^m}\omega(\boldsymbol a)F(E(\boldsymbol a)).
 \label{eq:selection-sum}
\end{equation}
For the merged physical factors this equals the logical error rate of the physical noise model by Theorem~\ref{thm:equivalence}, and for the syndrome class factors with their true coefficients it equals the same rate by Proposition~\ref{prop:uniqueness}.
This sum has $2^m$ terms. At low noise, moreover, nearly all of its mass lies on selections that the decoder corrects.

Error-stratified sampling reorganizes the sum in three steps. First, the selections are grouped into strata labeled by the number $K$ of selected factors, their cumulative Pauli weight $U$, and the parity $R$ of the number of selected factors with negative coefficients. Second, we discard the strata that the decoder always corrects, since no selection in them can cause a logical failure. Third, the contribution of each remaining stratum is written as the product of a stratum probability and a stratum failure rate. A single dynamic program over the factors computes the stratum probabilities from the coefficients and draws the samples within each stratum that are decoded to estimate the failure rates.
\subsubsection{Strata and decoder screening}\label{sec:method-strata}

For a selection $\boldsymbol a$, we denote
\begin{equation}
 w_i=\wt(P_i),\qquad K(\boldsymbol a)=\sum_i a_i,\qquad U(\boldsymbol a)=\sum_i w_ia_i.
 \label{eq:composition}
\end{equation}
The count $K$ records how many factors a selection uses. When all coefficients are of the order of a common noise scale $\tau$, a selection with $K=k$ has a quasiprobability of order $\tau^{k}$, so $K$ measures the order of the selection in the noise scale. The count alone is too coarse when the factors have different supports. A weight-one factor and a weight-two factor contribute equally to $K$ but act on different numbers of qubits. The cumulative weight $U$ adds the weights of the selected factors without regard to overlaps. One further fact about the product makes $U$ useful here. The support of $E(\boldsymbol a)$ lies in the union of the supports of the selected operators, hence $\wt(E(\boldsymbol a))\le U(\boldsymbol a)$.

This bound connects the strata to the decoder. We define the \emph{correction radius} $t_{\rm ec}$ of the decoder by
\begin{equation}
	\begin{aligned}
	t_{\rm ec}=\max\bigl\{&t\in\{0,1,\ldots,n\}:\\
	&F(E)=0\ \text{for all}\ E\ \text{with}\ \wt(E)\le t\bigr\}.
	\end{aligned}
	\label{eq:correction-radius}
\end{equation}
A minimum-weight decoder has $t_{\rm ec}=\lfloor(d-1)/2\rfloor$. For other decoders, $t_{\rm ec}$ is the largest weight up to which correction has been verified. By the weight bound, every selection with $U\le t_{\rm ec}$ is corrected. These selections form the \emph{zero-failure region}, which is excluded before any decoder call.

\begin{figure}[tbp]
\centering
\includegraphics[scale=0.8]{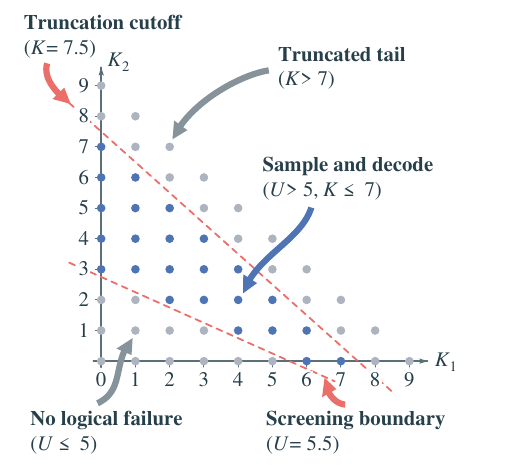}
\caption{Decoder screening and truncation at correction radius $t_{\mathrm{ec}}=5$ of Eq.~\eqref{eq:correction-radius} and cutoff $K_{\max}=7$. Each point has $K_1$ selected factors of weight one and $K_2$ of weight two, with $K=K_1+K_2\le9$ and $U=K_1+2K_2$. Only the blue strata between the dashed lines are sampled. Gray points mark the zero-failure region ($U\le5$) or truncation ($K>7$). With signed factors, each point splits further according to the sign parity $R$.}
\label{fig:composition}
\end{figure}

As an example, consider factors of weight one or two, and let $K_1$ and $K_2$ be the numbers of selected factors of each weight. The two counts satisfy
\begin{equation}
 K=K_1+K_2,\qquad
 U=K_1+2K_2.
 \label{eq:one-two-body-counts}
\end{equation}
For $t_{\mathrm{ec}}=5$ the strata that require decoding satisfy $K_1+2K_2>5$, as illustrated in Fig.~\ref{fig:composition}. Since $U=K+K_2$, this condition reads $K_2>5-K$, so every selection with $6\le K\le K_{\max}$ requires decoding, where $K_{\max}$ is a cutoff on the selected factor count chosen in Sec.~\ref{sec:method-estimator}.

\subsubsection{Signed factors and the stratified identity}\label{sec:method-signed}

When some coefficients are negative, $\omega$ is not a probability distribution and cannot be sampled. The remedy is the one used in quasiprobability methods~\cite{temmeErrorMitigationShortDepth2017}, in which selections are drawn from the normalized absolute values and the estimator accounts for the sign and the normalization. For real coefficients $q_i<1/2$, define
\begin{equation}
 g_i=|1-q_i|+|q_i|,\qquad
 \widetilde q_i=\frac{|q_i|}{g_i},\qquad
 \Gamma=\prod_{i=1}^m g_i,
 \label{eq:proposal}
\end{equation}
and let the auxiliary distribution $\widetilde{\mathbb P}$ be the law of a random selection $\boldsymbol A=(A_1,\ldots,A_m)$ with independent entries $A_i\sim\operatorname{Bernoulli}(\widetilde q_i)$. $A_i=1$ means that factor $i$ is selected. With
\begin{equation}
	b_i=\mathbf1_{\{q_i<0\}},\qquad
	R(\boldsymbol a)=\sum_i b_ia_i\pmod2,
	\label{eq:sign-parity}
\end{equation}
the quasiprobability of every selection factorizes as
\begin{equation}
	\omega(\boldsymbol a)
	=\Gamma(-1)^{R(\boldsymbol a)}\widetilde{\mathbb P}(\boldsymbol A=\boldsymbol a).
	\label{eq:signed-path}
\end{equation}
The constant $\Gamma=\sum_{\boldsymbol a}|\omega(\boldsymbol a)|\ge1$ is the \emph{sign overhead}. It equals $1$ if and only if no coefficient is negative, in which case $\widetilde{\mathbb P}$ is the factor model itself. Otherwise it multiplies the estimator and its statistical error. Section~\ref{sec:estimator-bounds} shows that, for coefficients derived from the local noise model, it remains close to $1$ at low noise.

The sign parity $R$ is part of the stratum label so that the sign $(-1)^R$ is constant within each stratum. The failure rate $h_z$ is then an ordinary probability that can be estimated from the observed failure frequency. Thus, the label of a selection is the triple
\begin{equation}
 Z=(K,U,R),
 \label{eq:stratum-label}
\end{equation}
and the stratum $z=(k,u,r)$ consists of the selections with $K=k$, $U=u$, and $R=r$, all of which have the sign $(-1)^r$. The strata are disjoint and cover all selections. Under the auxiliary distribution, the stratum probability and the stratum failure rate are
\begin{equation}
 \pi_z=\widetilde{\mathbb P}(Z=z),\qquad
 h_z=\widetilde{\mathbb E}[F(E(\boldsymbol A))\mid Z=z],
 \label{eq:layer-definition}
\end{equation}
the latter being defined whenever $\pi_z>0$. Summing Eq.~\eqref{eq:selection-sum} stratum by stratum with the help of Eq.~\eqref{eq:signed-path}, and dropping the zero-failure region, gives the stratified identity
\begin{equation}
	\begin{gathered}
	p_L=\Gamma\sum_{z\in\mathcal Z_+}(-1)^r\pi_z h_z,\\
	\mathcal Z_+=\{z=(k,u,r):\pi_z>0,\ u>t_{\rm ec}\}.
	\end{gathered}
	\label{eq:stratified-identity}
\end{equation}

The identity separates the quantities determined by the coefficients (i.e., $\pi_z$) from those that depend on the decoder (i.e., $h_z$). On the one hand, the stratum probabilities $\pi_z$ depend on the coefficients alone. When all coefficients are of the order of a common noise scale $\tau$, a stratum with $k$ selected factors has $\pi_z=O(\tau^k)$. On the other hand, the failure rates $h_z\in[0,1]$ are conditional probabilities, which are estimated by the fraction of failures among samples drawn from the stratum. Equation~\eqref{eq:stratified-identity} becomes useful only if both the stratum probabilities and the conditional samples can be obtained directly. Section~\ref{sec:method-dp} shows that a single dynamic program over the factors computes every $\pi_z$ exactly and draws these samples within each stratum.

\subsubsection{Dynamic programming for the stratum probabilities}\label{sec:method-dp}

If all the noise coefficients $q_i$ were equal, the probability of a stratum would reduce to a counting factor times a common power of the coefficient, and every selection in the stratum would be equally likely, which is the situation exploited by subset sampling~\cite{heussenDynamicalSubsetSampling2024a}. On a real device, however, the error rates differ from one location to another, so the coefficients $q_i$ vary from factor to factor. Our method is designed to handle such arbitrary coefficients. The probability $\pi_z$ is then a sum over all selections in the stratum, each with its own probability, and enumerating the $2^m$ selections is infeasible.

To avoid this enumeration, we propose a dynamic programming method to compute the stratum probabilities $\pi_z$. The idea starts from the observation that $\pi_z$ depends only on the labels of the selections, not on the Pauli errors they produce. Since the factors are selected independently under the auxiliary distribution of Sec.~\ref{sec:method-signed}, the first $i$ factors affect the rest of the computation only through the partial label they reach, so all partial selections with the same partial label can be merged into one total probability. At each step, we update the probabilities of the partial labels $(K,U,R)$ by adding the contributions from selecting and skipping the next factor. The final table gives the exact value of each $\pi_z$. We now define the partial labels that index the table entries.

Let the partial label of the random selection $\boldsymbol A$ of Sec.~\ref{sec:method-signed} after the first $i$ factors be
\begin{equation}
 \begin{aligned}
 K^{(i)}&=\sum_{j=1}^i A_j,\qquad
 U^{(i)}=\sum_{j=1}^i w_jA_j,\\
 R^{(i)}&=\sum_{j=1}^i b_jA_j\pmod2.
 \end{aligned}
 \label{eq:prefix-composition}
\end{equation}
The table $D_i$ stores the distribution of this partial label,
\begin{equation}
	D_i(k,u,r)=\widetilde{\mathbb P}(K^{(i)}=k,U^{(i)}=u,R^{(i)}=r).
	\label{eq:prefix-table}
\end{equation}
Before any factor is processed, the only state with positive probability is $(0,0,0)$,
\[
 \begin{gathered}
 D_0(0,0,0)=1,\\
 D_0(k,u,r)=0\quad\text{when }(k,u,r)\ne(0,0,0).
 \end{gathered}
\]
Factor $i$ is then either skipped or selected. Skipping has probability $1-\widetilde q_i$ and leaves the state unchanged. Selecting has probability $\widetilde q_i$, raises the count by one and the cumulative weight by $w_i$, and flips the parity if $b_i=1$. The two alternatives are disjoint, which gives the recursion
\begin{align}
 D_i(k,u,r)={}&(1-\widetilde q_i)D_{i-1}(k,u,r)\notag\\
 &+\widetilde q_iD_{i-1}(k-1,u-w_i,r\oplus b_i),
 \label{eq:dp}
\end{align}
where $\oplus$ is addition modulo two and entries with negative $k$ or $u$ are zero. After the last factor, the table contains every stratum probability, and the probability of stratum $z$ is the final entry $\pi_z=D_m(z)$.

\begin{figure*}[tbp]
 \centering
 \includegraphics[scale=0.8]{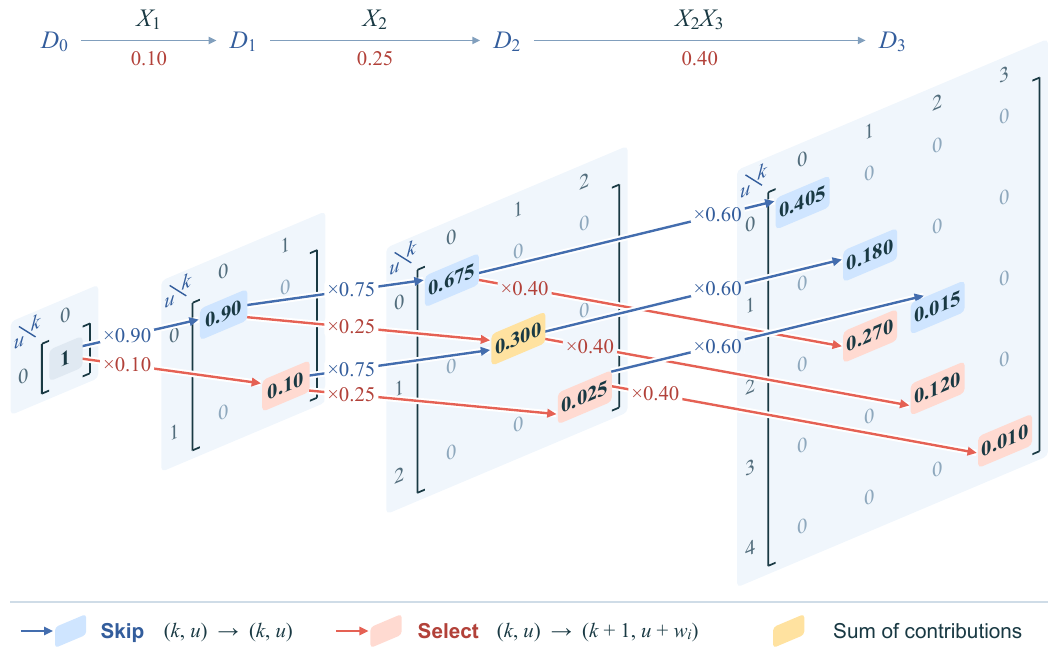}
 \caption{Forward recursion for a three-qubit repetition code. The factors $X_1$, $X_2$, and $X_2X_3$ are selected independently with probabilities $0.10$, $0.25$, and $0.40$, respectively. Since $R=0$ throughout, we write $D_i(k,u)=D_i(k,u,0)$. Rows index the cumulative weight $u$ and columns the number $k$ of selected factors. Blue arrows denote skips and red arrows denote selections. Each contribution is the source entry multiplied by the probability on the arrow. Two such contributions sum to the amber entry $D_2(1,1)=0.300$. Selecting all three factors gives $U=4$ even though their product is $X_1X_3$.}
 \label{fig:dp-matrix}
\end{figure*}

Figure~\ref{fig:dp-matrix} illustrates Eq.~\eqref{eq:dp} for $X_1$, $X_2$, and $X_2X_3$. Selecting exactly one of the first two factors gives $(k,u)=(1,1)$. The two contributions add to $D_2(1,1)=0.300$. Selecting $X_2X_3$ increases $k$ by one and $u$ by two, giving $D_3(2,3)=0.40\,D_2(1,1)=0.120$.

We compute the stratum probabilities $\pi_z$ by applying Eq.~\eqref{eq:dp} for $i=1,\ldots,m$. For the count $K$ alone, Eq.~\eqref{eq:dp} is the probability form of the convolution identity for conditional Bernoulli sampling when one of the two sets is a singleton. This identity is Proposition~1(c) of Ref.~\cite{chenWeightedFinitePopulation1994}. The cumulative weight $U$ links the recursion to the decoder, and the sign parity $R$ of Eq.~\eqref{eq:sign-parity} tracks the signs of the coefficients. We call this computation the forward pass. It uses only the triples $(\widetilde q_i,w_i,b_i)$.

\begin{figure*}[!t]
 \centering
 \includegraphics[scale=0.8]{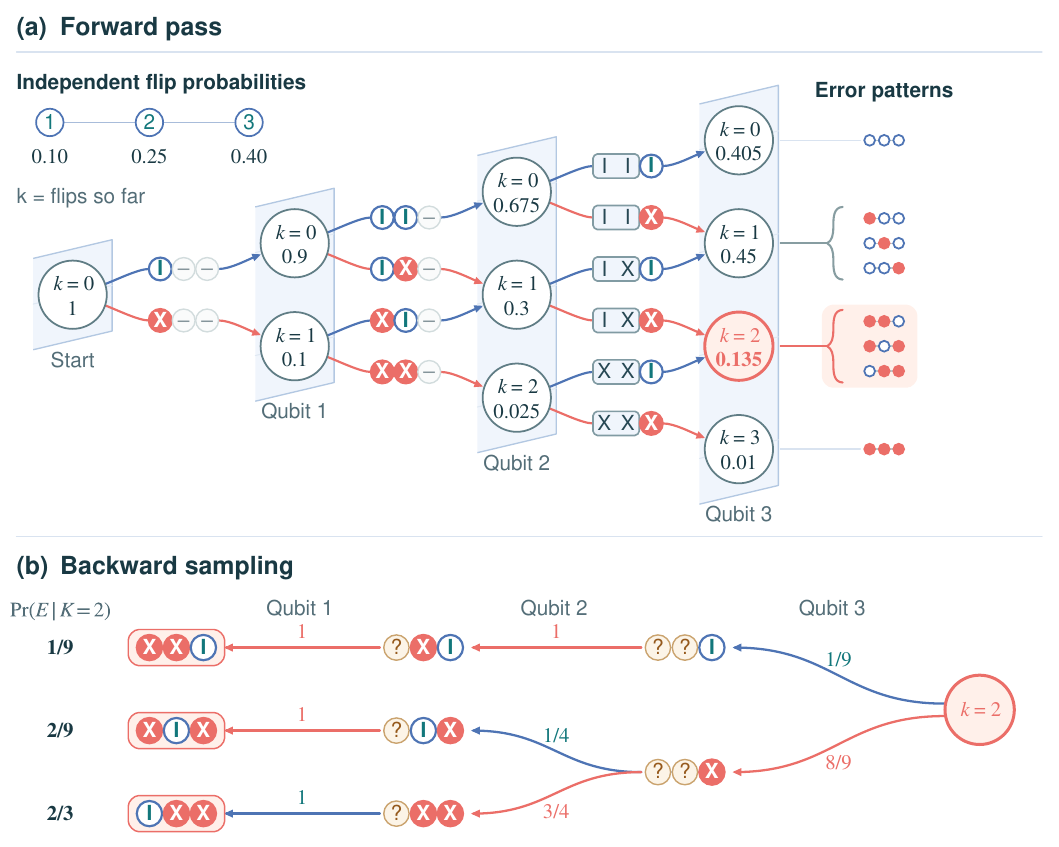}
\caption{Dynamic programming for a three-qubit repetition code with independent bit-flip probabilities $(p_1,p_2,p_3)=(0.10,0.25,0.40)$. (a) Each slice gives the probability of $k$ flips among the qubits processed. At the third step, the boxes $II$, $IX$, and $XX$ denote zero, one, and two flips on qubits 1 and 2, and the $IX$ box combines the probabilities of $IX$ and $XI$. Dashes denote qubits not yet processed, and open and filled circles at the right denote $I$ and $X$. (b) Starting from $K=2$, the tree shows every backward choice with positive probability, and the amber question marks denote qubits awaiting a draw. For example, the probability of choosing $X$ on qubit 3 is $p_3D_2(1)/D_3(2)=8/9$, and multiplying the conditional probabilities along a path gives the error probability at the left.}
 \label{fig:dp-schematic}
\end{figure*}

Figure~\ref{fig:dp-schematic}(a) illustrates the forward pass for a three-qubit repetition code with independent bit flips of probabilities $(p_1,p_2,p_3)=(0.10,0.25,0.40)$. Each factor is a single-qubit $X$ with a nonnegative coefficient, so $U=K$ and $R=0$, and we write $D_i(k)=D_i(k,k,0)$. Each column of the figure is one table $D_i$, and each circle gives the probability of $k$ flips among the first $i$ qubits. Processing a qubit either keeps $k$ or raises it by one, and edges that reach the same circle add their probabilities. The partial selections $IX$ and $XI$, for example, are merged into a single entry with $k=1$.

The forward pass does not need to store every count. Only entries with $k\le K_{\max}$ are stored, where the cutoff $K_{\max}$ is chosen in Sec.~\ref{sec:method-estimator} to bound the omitted probability. Because the count never decreases as factors are added, omitting the other entries leaves every stored entry exact.  Algorithm~\ref{alg:dp-build} lists the forward pass. It stores every table $D_0,\ldots,D_m$ because the backward sampler of Sec.~\ref{sec:method-backward} needs them all. 

\begin{algorithmwide}[!t]
 \caption{Forward pass of the dynamic program for the stratum probabilities}\label{alg:dp-build}
 \begin{algorithmic}[1]
 \Require $\{\widetilde q_i,w_i,b_i\}_{i=1}^m$, cutoff $0\le K_{\max}\le m$
 \Ensure Tables $D_0,\ldots,D_m$ for $k\le K_{\max}$
 \State Set $D_0(0,0,0)\gets1$ and all other entries of $D_0$ to $0$
 \For{$i=1,\ldots,m$}
   \State Set all entries of the new table $D_i$ to zero
   \For{each state $(k,u,r)$ with $D_{i-1}(k,u,r)>0$ in the preceding table}
     \State $D_i(k,u,r)\gets D_i(k,u,r)+(1-\widetilde q_i)D_{i-1}(k,u,r)$ \Comment{skip factor $i$}
     \If{$k<K_{\max}$}
       \State $z'\gets(k+1,u+w_i,r\oplus b_i)$
       \State $D_i(z')\gets D_i(z')+\widetilde q_iD_{i-1}(k,u,r)$ \Comment{select factor $i$}
     \EndIf
   \EndFor
 \EndFor
 \State \Return $D_0,\ldots,D_m$
 \end{algorithmic}
\end{algorithmwide}

\subsubsection{Backward sampling within a stratum}\label{sec:method-backward}

The forward pass gives the probability of every stratum. To estimate the failure rates $h_z$, we also need samples from each stratum, and we obtain them by passing through the stored tables in the reverse direction. We choose a target stratum $z=(k,u,r)$ with $D_m(z)>0$, start from its entry in the final table, and process the factors from $i=m$ down to $i=1$. At step $i$ the current state $(k,u,r)$ is the partial label of the first $i$ factors. This state can be reached from the table $D_{i-1}$ in two ways. If factor $i$ was skipped, the previous state is the same. If factor $i$ was selected, the previous state is $(k-1,u-w_i,r\oplus b_i)$. By Bayes' rule, the probability that factor $i$ was selected equals the share of the second branch in the recursion~\eqref{eq:dp}. With the selection indicators $A_i$ of Sec.~\ref{sec:method-signed}, this probability is
\begin{align}
 \alpha_i(k,u,r)
 &:=\widetilde{\mathbb P}(A_i=1\mid K^{(i)}=k,U^{(i)}=u,R^{(i)}=r)\notag\\
 &=\frac{\widetilde q_iD_{i-1}(k-1,u-w_i,r\oplus b_i)}{D_i(k,u,r)},
 \label{eq:backward}
\end{align}
and the probability that it was skipped is the complementary share,
\begin{equation}
 1-\alpha_i(k,u,r)
 =\frac{(1-\widetilde q_i)D_{i-1}(k,u,r)}{D_i(k,u,r)}.
 \label{eq:backward-skip}
\end{equation}
As for the forward pass, these shares rely on the independence of the factors under $\widetilde{\mathbb P}$. Because $A_i$ is independent of $A_1,\ldots,A_{i-1}$, the probability of selecting factor $i$ and reaching the previous state $(k-1,u-w_i,r\oplus b_i)$ is the product $\widetilde q_iD_{i-1}(k-1,u-w_i,r\oplus b_i)$, which is the numerator of Eq.~\eqref{eq:backward}.

The sampler draws $A_i$ with these probabilities, moves to the corresponding previous state, and continues with factor $i-1$, following Algorithm~\ref{alg:backward} and Fig.~\ref{fig:dp-schematic}(b). After step $i=1$, every factor has been either selected or skipped. Multiplying the step probabilities cancels the intermediate table entries, so the selection follows exactly the conditional law
\begin{equation}
	\widetilde{\mathbb P}(\boldsymbol A=\boldsymbol a\mid Z=z)
	=\frac{\mathbf1_{\{Z(\boldsymbol a)=z\}}}{\pi_z}
	\prod_{i=1}^m\widetilde q_i^{a_i}(1-\widetilde q_i)^{1-a_i}.
	\label{eq:conditional-configuration-law}
\end{equation}

\begin{algorithmwide}[!t]
 \caption{Backward pass for one conditional sample from a stratum}\label{alg:backward}
 \begin{algorithmic}[1]
 \Require Tables $D_0,\ldots,D_m$, parameters $\{\widetilde q_i,w_i,b_i\}_{i=1}^m$, target stratum $z$ with $D_m(z)>0$
 \Ensure Selection $\boldsymbol A$ distributed as $\widetilde{\mathbb P}(\,\cdot\mid Z=z)$
 \State $(k,u,r)\gets z$
 \For{$i=m,m-1,\ldots,1$}
   \State $\alpha\gets\widetilde q_iD_{i-1}(k-1,u-w_i,r\oplus b_i)/D_i(k,u,r)$
   \State Draw $A_i\sim\operatorname{Bernoulli}(\alpha)$
   \If{$A_i=1$}
     \State $(k,u,r)\gets(k-1,u-w_i,r\oplus b_i)$
   \EndIf
 \EndFor
 \State \Return $\boldsymbol A=(A_1,\ldots,A_m)$
 \end{algorithmic}
\end{algorithmwide}

Sections~\ref{sec:method-strata}--\ref{sec:method-backward} establish three facts on which the estimator relies. Firstly, every stratum in the zero-failure region has $h_z=0$, so the logical error rate obeys the stratified identity~\eqref{eq:stratified-identity}. Secondly, the forward pass gives every stratum probability exactly, and the cutoff $K_{\max}$ leaves the stored entries unchanged. Lastly, the backward sampler generates independent selections with the conditional law~\eqref{eq:conditional-configuration-law}. Appendix~\ref{app:stratification} verifies all three facts. Section~\ref{sec:method-estimator} combines the three facts into an estimator of the logical error rate and then chooses the sample allocation and the cutoff $K_{\max}$.

\subsubsection{Estimator, sample allocation, and truncation}\label{sec:method-estimator}

We now turn the stratified identity~\eqref{eq:stratified-identity} into an estimator. Because only entries with $k\le K_{\max}$ are stored, the estimator runs over the set of sampled strata $\mathcal Z_{\rm s}=\{z\in\mathcal Z_+:k\le K_{\max}\}$. Each stratum $z\in\mathcal Z_{\rm s}$ receives $N_z\ge1$ samples from the backward sampler, and the numbers $N_z$ are fixed before sampling. We decode every sample and set $F_{z,v}=1$ if sample $v$ of stratum $z$ ends in a logical failure and $F_{z,v}=0$ otherwise. Replacing each $h_z$ in Eq.~\eqref{eq:stratified-identity} by the observed failure fraction gives the estimator
\begin{equation}
 \widehat h_z=\frac1{N_z}\sum_{v=1}^{N_z}F_{z,v},\qquad
 \widehat p_L=\Gamma\sum_{z\in\mathcal Z_{\rm s}}(-1)^r\pi_z\widehat h_z.
 \label{eq:estimator}
\end{equation}
The total number of decoder calls is $N_{\mathrm{MC}}=\sum_{z\in\mathcal Z_{\rm s}}N_z$. The allocation of these calls does not bias the estimator, because each $\widehat h_z$ is weighted by the exact probability $\pi_z$. As a result, a rare stratum can receive many samples without distorting its contribution. The allocation does affect the variance. Section~\ref{sec:estimator-bounds} shows that the variance is minimized by $N_z\propto\pi_z\sqrt{h_z(1-h_z)}$, which requires the unknown failure rates. In practice, the allocation can be set from the known $\pi_z$ alone or from failure rates estimated. Appendix~\ref{app:numerics-classical} gives the allocation used in our simulations.

To reduce the storage cost, the forward pass omits the selections with more than $K_{\max}$ factors. Every failure indicator lies in $\{0,1\}$ and every sign has modulus one, so the omitted selections change $p_L$ by at most the truncation bound $B_{\rm tr}=\Gamma\widetilde{\mathbb P}(K>K_{\max})$. This bound does not involve the failure rates, and we choose $K_{\max}$ before any decoding so that $B_{\rm tr}\le\varepsilon_{\rm tr}$ for a prescribed tolerance $0<\varepsilon_{\rm tr}<1$. Under $\widetilde{\mathbb P}$ the count $K$ is a sum of independent Bernoulli variables with mean $\mu_K=\sum_i\widetilde q_i$. For $\mu_K>0$, Bernstein's inequality gives the sufficient choice
\begin{equation}
 \begin{gathered}
 K_{\max}
 =\min\!\left\{m,
 \left\lceil\mu_K+\frac H3+
       \sqrt{2\mu_KH+\frac{H^2}{9}}\right\rceil-1\right\},\\
 H=\log\frac{\Gamma}{\varepsilon_{\rm tr}}.
 \end{gathered}
 \label{eq:cutoff-bernstein-explicit}
\end{equation}
Appendix~\ref{app:cutoff} derives this choice. With the cutoff fixed, every ingredient of Stage~2 is in place, and Section~\ref{sec:method-cost} assembles them into a complete algorithm.

\subsubsection{Complete algorithm and computational cost}\label{sec:method-cost}

Algorithm~\ref{alg:stratified-sampling} assembles Stage~2 from the steps above, and it runs in two phases. The first phase uses only the Pauli factors. It computes $\widetilde q_i$, $w_i$, $b_i$, $\Gamma$, and the cutoff $K_{\max}$, builds the tables by the forward pass, and screens out the zero-failure region. At the end of this phase, the stratum probabilities $\pi_z$ and the truncation bound $B_{\rm tr}$ are known exactly, and the allocation $N_z$ is set from them as specified in Sec.~\ref{sec:method-estimator}. The second phase is the only one that calls the decoder. For each stratum in $\mathcal Z_{\rm s}$, it draws $N_z$ selections by the backward pass, decodes the corresponding errors, and records the failure fraction $\widehat h_z$. The algorithm returns the estimate $\widehat p_L$ together with the statistical bound $B_{\rm MC}$ of Proposition~\ref{prop:error} and the truncation bound $B_{\rm tr}$.

\begin{algorithmwide}[!t]
 \caption{Error-stratified sampling (Stage 2)}\label{alg:stratified-sampling}
 \begin{algorithmic}[1]
 \Require Factors $(P_i,q_i)_{i=1}^m$ with $q_i<1/2$, decoder $\mathcal D$ with correction radius $t_{\rm ec}$ of Eq.~\eqref{eq:correction-radius}, truncation tolerance $\varepsilon_{\rm tr}$, number of classical samples $N_{\mathrm{MC}}$, confidence parameter $0<\delta_{\rm MC}<1$
 \Ensure $\widehat p_L$, statistical bound $B_{\rm MC}$, and truncation bound $B_{\rm tr}$
 \State Compute $w_i,\widetilde q_i,b_i,\Gamma$ from Eqs.~\eqref{eq:composition}, \eqref{eq:proposal}, and \eqref{eq:sign-parity}, and $K_{\max}$ from Eq.~\eqref{eq:cutoff-bernstein-explicit}
 \State $D_0,\ldots,D_m\gets$ Algorithm~\ref{alg:dp-build} with $\{\widetilde q_i,w_i,b_i\}_{i=1}^m$ and $K_{\max}$ \Comment{forward pass}
 \State $\pi_z\gets D_m(z)$ and $\mathcal Z_{\rm s}\gets\{z=(k,u,r):\pi_z>0,\ k\le K_{\max},\ u>t_{\rm ec}\}$ \Comment{screening}
 \State $B_{\rm tr}\gets\Gamma\bigl[1-\sum_{k=0}^{K_{\max}}\sum_{u,r}D_m(k,u,r)\bigr]$
 \State Fix the allocations $N_z\ge1$ for $z\in\mathcal Z_{\rm s}$ with $\sum_zN_z=N_{\mathrm{MC}}$, as in Sec.~\ref{sec:method-estimator}
 \For{each $z=(k,u,r)\in\mathcal Z_{\rm s}$}
   \State $N_z^{\rm fail}\gets0$
   \For{$v=1,\ldots,N_z$}
     \State $\boldsymbol A\gets$ Algorithm~\ref{alg:backward} with target $z$ \Comment{backward pass}
     \State $E\gets\prod_{i=1}^m P_i^{A_i}$ and $s\gets\sigma(E)$
     \State $N_z^{\rm fail}\gets N_z^{\rm fail}+\mathbf1_{\{\mathcal D(s)E\notin\mathcal S\}}$ \Comment{decoder call}
   \EndFor
   \State $\widehat h_z\gets N_z^{\rm fail}/N_z$
 \EndFor
 \State $\widehat p_L\gets\Gamma\sum_{z\in\mathcal Z_{\rm s}}(-1)^r\pi_z\widehat h_z$
 \State $B_{\rm MC}\gets\Gamma\sqrt{\tfrac12\log(2/\delta_{\rm MC})\sum_{z\in\mathcal Z_{\rm s}}\pi_z^2/N_z}$
 \State \Return $\widehat p_L,B_{\rm MC},B_{\rm tr}$
 \end{algorithmic}
\end{algorithmwide}

The cost of the first phase is governed by the number of states stored. Let $w_{\max}=\max_iw_i$. Retaining $k\le K_{\max}$ implies $u\le w_{\max}K_{\max}$, so each table has at most $2(K_{\max}+1)(w_{\max}K_{\max}+1)$ entries, where the factor $2$ accounts for the sign parity, and each entry is updated from only two branches. Therefore, the forward pass takes time and memory
\begin{equation}
 O\bigl(m(K_{\max}+1)(w_{\max}K_{\max}+1)\bigr),
 \label{eq:method-dp-cost}
\end{equation}
that is, $O(mw_{\max}K_{\max}^2)$ when $K_{\max}\ge1$, in place of the $2^m$ terms of Eq.~\eqref{eq:selection-sum}. In the second phase, each conditional sample costs $m$ backward steps and one decoder call. Because the tables depend only on the Pauli factors, they can be reused when several decoders are compared on the same noise model.

\section{Performance guarantees}\label{sec:theory}

The method of Sec.~\ref{sec:method} estimates $p_L$ from the $N_{\mathrm{syn}}$ syndrome records collected in Stage~1 and the $N_{\mathrm{MC}}$ classical samples drawn in Stage~2. Its practical value depends on how many of each are needed to reach a given accuracy, especially at low noise where $p_L$ is small. In this section we derive bounds on both numbers. Section~\ref{sec:estimator-bounds} gives the bounds on the stage-2 estimator that the subsequent analysis uses. Sections~\ref{sec:classical-sampling} and~\ref{sec:quantum-sampling} then show that in the low-noise limit $N_{\mathrm{MC}}$ stays bounded at fixed relative accuracy and $N_{\mathrm{syn}}$ grows only as the inverse noise scale, whereas direct sampling and direct logical counting require counts of order $1/p_L$. Section~\ref{sec:total-error} combines these results into an end-to-end error bound.

Before stating these results, we specify the low-noise limit and state the assumption on the physical error probabilities. In this limit a single noise scale $\tau$ tends to zero while the code, the decoder, and the Pauli operators $P_i$ remain unchanged.
For the physical error probabilities in Eq.~\eqref{eq:local-noise}, assume that for every source $j$ and every $a\in\mathcal P(\gamma_j)\setminus\{I\}$,
\begin{equation}
	0<\alpha_-\tau<p_j(a)\le\tau,\qquad \tau:=\max_j\max_{a\ne I}p_j(a),
	\label{eq:comparable-physical}
\end{equation}
where $0<\alpha_-<1$ is independent of $\tau$. Lemma~\ref{lem:physical-to-factor} in Appendix~\ref{app:learning} gives an explicit $\tau_0>0$ such that for $0<\tau\le\tau_0$ the factor coefficients satisfy
\begin{equation}
	0<c_-\tau\le q_i(\tau)\le c_+\tau,\qquad i=1,\ldots,m,
	\label{eq:comparable-positive}
\end{equation}
with constants $c_\pm$ independent of $\tau$ and $c_+\tau<1/2$, the latter following from Sec.~\ref{sec:factor-representation}. Equation~\eqref{eq:comparable-positive} applies to both the merged physical factors ($m=m_{\mathrm{phy}}$) and the syndrome class factors ($m=m_{\mathrm{cls}}$). Under this assumption a selection of $k$ factors has probability $\Theta(\tau^k)$, so $p_L=\Theta(\tau^{d_\star})$, where $d_\star$ is the smallest number of factors whose selection causes a logical failure,
\begin{equation}
	d_\star=\min\{K(\boldsymbol a):F(E(\boldsymbol a))=1\}.
	\label{eq:minimum-failure-order}
\end{equation}
This order depends on the decoder and the Pauli operators $P_i$, and it need not equal the code distance. We assume throughout that $1\le d_\star<\infty$.

\subsection{Accuracy and variance of the stratified estimator}\label{sec:estimator-bounds}

Section~\ref{sec:method} specifies the estimator~\eqref{eq:estimator} and its truncation bound but leaves the statistical error of the sampled strata unbounded. A bound on this error is needed because at small $p_L$ the estimate cannot be checked against direct sampling, so its accuracy has to follow from a bound rather than from a comparison. In this subsection we combine the statistical error and the truncation error into a bound on $|\widehat p_L-p_L|$ that holds for any allocation chosen before sampling, and we give the variance of the estimator. Proposition~\ref{prop:error} states the bound and the variance. Minimizing this variance then gives the optimal allocation. Since both errors are multiplied by the sign overhead $\Gamma$, we finally bound $\Gamma$ for coefficients derived from the local noise model.

\begin{proposition}[Finite-sample accuracy]\label{prop:error}
Suppose that we fix the Pauli factors and the set $\mathcal Z_{\rm s}$ of sampled strata, assign to each stratum $z$ a count $N_z\ge1$ before any sample is drawn, and draw all samples independently within and across strata. Then the estimator in Eq.~\eqref{eq:estimator} satisfies
\begin{align}
 \mathbb E\widehat p_L&=\Gamma\sum_{z\in\mathcal Z_{\rm s}}(-1)^r\pi_zh_z,\label{eq:unbiased-retained}\\
 \operatorname{Var}(\widehat p_L)
 &=\Gamma^2\sum_{z\in\mathcal Z_{\rm s}}\frac{\pi_z^2h_z(1-h_z)}{N_z}.
 \label{eq:variance}
\end{align}
If $\mathcal Z_{\rm s}$ contains every stratum of $\mathcal Z_+$ with $k\le K_{\max}$, then for any $0<\delta_{\rm MC}<1$, with probability at least $1-\delta_{\rm MC}$,
\begin{equation}
 \begin{gathered}
 |\widehat p_L-p_L|
 \le B_{\rm MC}+B_{\rm tr},\\
 B_{\rm MC}=
 \Gamma\sqrt{\frac12\log\frac2{\delta_{\rm MC}}
                  \sum_{z\in\mathcal Z_{\rm s}}\frac{\pi_z^2}{N_z}},
 \end{gathered}
 \label{eq:confidence}
\end{equation}
where $B_{\rm tr}$ is the truncation bound of Sec.~\ref{sec:method-estimator}. 
\end{proposition}

Appendix~\ref{app:sampling-error} gives the proof. Both bounds in Eq.~\eqref{eq:confidence} can be evaluated before the first decoder call. The statistical bound $B_{\rm MC}$ follows from Hoeffding's inequality~\cite{hoeffdingProbabilityInequalitiesSums2026} and depends on the allocation but not on the unknown failure rates, and the truncation bound depends only on the cutoff.

Now we choose the allocation that minimizes the variance in Eq.~\eqref{eq:variance}. For a total of $N_{\mathrm{MC}}=\sum_zN_z$ samples, the Cauchy--Schwarz inequality shows that the variance is minimized by the allocation
\begin{equation}
 \begin{gathered}
 N_z^{\rm opt}=\frac{\pi_z\sqrt{h_z(1-h_z)}}{S}N_{\mathrm{MC}},\\
 S=\sum_{z\in\mathcal Z_{\rm s}}\pi_z\sqrt{h_z(1-h_z)},
 \end{gathered}
 \label{eq:optimal-allocation-main}
\end{equation}
which gives the minimum variance $\Gamma^2S^2/N_{\mathrm{MC}}$. We call $S$ the stratified standard deviation. For a relative standard error $\varepsilon$, the total number of samples under the optimal allocation is
\begin{equation}
 N_{\mathrm{MC}}^{\rm opt}=\frac{\Gamma^2S^2}{\varepsilon^2p_L^2}.
 \label{eq:optimal-required-samples-main}
\end{equation}
Appendix~\ref{app:optimal-allocation} proves this allocation and extends it to integer counts. The optimal allocation requires the unknown failure rates, but the bound of Proposition~\ref{prop:error} remains valid when the allocation is set from failure rates estimated from an independent set of preliminary samples.

The sign overhead multiplies all of these bounds, and it remains close to $1$ at low noise. For Pauli factors derived from the local model of Sec.~\ref{sec:background} with $\eta_j\le\eta<1/2$, the sign overhead satisfies
\begin{equation}
 \begin{gathered}
 \log\Gamma\le
 \sum_j\frac{4^{r_j}-2}{1-2\eta}\eta_j^2
 \le\frac{4^{r_{\max}}-2}{1-2\eta}\sum_j\eta_j^2,\\
 \end{gathered}
 \label{eq:gamma-bound}
\end{equation}
and the bound is preserved when factors are merged by physical Pauli operator or by syndrome class, as Appendix~\ref{app:sign-overhead} shows. Thus, the overhead is of second order in the local error rates, as expected from Theorem~\ref{thm:factor-bounds}, which confines negative coefficients to second-order corrections. If the support sizes are uniformly bounded and $\eta$ stays bounded away from $1/2$, then $\Gamma$ remains bounded whenever $\sum_j\eta_j^2=O(1)$. Since $\sum_j\eta_j^2\le J\eta^2$, this condition holds when $\eta=O(J^{-1/2})$. 

\subsection{Classical sample complexity}\label{sec:classical-sampling}

We first consider the case of known Pauli factors, where Stage~1 is not needed and the quantity of interest is the number of classical samples in Stage~2. The comparison is with direct Monte Carlo sampling under the same noise model, decoder, and failure event. A direct sample is a Bernoulli variable with mean $p_L$, so direct sampling needs $N_{\mathrm{dir}}=(1-p_L)/(\varepsilon^2p_L)$ samples for a relative standard error $\varepsilon$. We measure the advantage of error-stratified sampling by the sample gain $G_{\rm opt}=N_{\mathrm{dir}}/N_{\mathrm{MC}}^{\rm opt}$, where $N_{\mathrm{MC}}^{\rm opt}$ is given by Eq.~\eqref{eq:optimal-required-samples-main}.

\begin{theorem}[Classical sample complexity]\label{thm:efficiency}
Suppose that Eq.~\eqref{eq:comparable-positive} holds. With no truncation and the optimal allocation of Eq.~\eqref{eq:optimal-allocation-main}, the number of samples for a relative standard error $0<\varepsilon\le1$ satisfies
\begin{equation}
 N_{\mathrm{MC}}^{\rm opt}=O\!\left(\frac{C_{\mathrm{MC}}(n,d)}{\varepsilon^2}\right),\qquad \tau\to0,
 \label{eq:sample-advantage}
\end{equation}
where $C_{\mathrm{MC}}(n,d)$ is independent of $\tau$ and $\varepsilon$. If $x=m_{\mathrm{phy}}c_+\tau/d_\star<1$, the ratio to direct sampling satisfies
\begin{equation}
 \frac{N_{\mathrm{MC}}^{\rm opt}}{N_{\mathrm{dir}}}
 \le (xe^{1-x})^{d_\star},
 \label{eq:mc-ratio-bound}
\end{equation}
where $m_{\mathrm{phy}}$ is the number of physical Pauli factors.
\end{theorem}

Appendix~\ref{app:efficiency} proves the first part of Theorem~\ref{thm:efficiency}. Theorem~\ref{thm:efficiency} shows that the optimally allocated estimator reaches a given relative accuracy with a number of samples bounded \emph{independently of $p_L$}, whereas direct sampling needs a number of order $\varepsilon^{-2}\tau^{-d_\star}$. Here $d_\star$ is the smallest number of Pauli factors whose selection causes a logical failure, as defined in Eq.~\eqref{eq:minimum-failure-order}. The difference comes from where the samples are drawn. Appendix~\ref{app:efficiency} shows $p_L=\Theta(\tau^{d_\star})$ and $S=O(p_L)$. A direct sample is a failure with probability $p_L$, so its standard deviation $\sqrt{p_L(1-p_L)}$ greatly exceeds its mean. Under the optimal allocation, stratified samples are drawn only in strata that can fail, which have $K\ge d_\star$, and each outcome is weighted by the exactly known probability of its stratum, so the relative fluctuation of the estimate stays bounded as $p_L\to0$.

Appendix~\ref{app:scdist-geometry} proves the second part of Theorem~\ref{thm:efficiency}, namely Eq.~\eqref{eq:mc-ratio-bound}, and bounds $C_{\mathrm{MC}}(n,d)$ under Eq.~\eqref{eq:comparable-physical}. If $x\le\rho$ for some $\rho<1$, the ratio is at most $(\rho e^{1-\rho})^{d_\star}$, which decays exponentially in $d_\star$. For example, if the decoder corrects all errors of weight below $d/2$ and each factor has weight at most two, then $d_\star\ge\lceil d/4\rceil$. Section~\ref{sec:numerics-classical} shows that the stratified sample count itself still grows with the distance, although more slowly than the direct sample count.

\subsection{Syndrome record complexity}\label{sec:quantum-sampling}

We next consider the case of unknown noise, where Stage~1 is also needed and the experimental cost is the number of syndrome records. The method learns the $m_{\mathrm{cls}}$ syndrome class coefficients of Eq.~\eqref{eq:class-parameter} from these records, whereas direct logical counting repeats an experiment that reads out the logical outcome and counts the failures. We compare the two approaches at equal relative accuracy on $p_L$ and treat the classical sample count of Stage~2 separately, since Sec.~\ref{sec:classical-sampling} already covers it.

The comparison depends on the accuracy required of the coefficients. Zheng \emph{et al.}~\cite{zhengEfficientLearningLogical2026a} gave only a heuristic treatment, restricted to coefficients that all take nearly the same value. Xiao \emph{et al.}~\cite{xiaoSituBenchmarkingFaultTolerant2026} derived a sample complexity bound for Clifford circuits with quantum low-density parity-check (qLDPC) spacetime codes. Here we consider stabilizer memories without the qLDPC assumption. Consider first a single parameter with $p_L(q)=q^{d_\star}$. A small error $\widehat q-q$ changes $p_L$ by a relative amount of about $d_\star|\widehat q-q|/q$, so a given relative accuracy on $p_L$ requires the same relative accuracy on $q$. When $q$ is of order $\tau$, this is an absolute accuracy of order $\tau$, no matter how small $p_L=q^{d_\star}$ itself is. Therefore, syndrome learning has to resolve the physical error rate, not the logical one. The heuristic treats all coefficients as one common parameter, whereas a learned model has many coefficients with different values, and their errors add up in $p_L$. In the analysis below, we bound the combined effect of all coefficient errors and obtain a rigorous version of this step.

In general, let $q$ denote the vector of syndrome class coefficients and $p_L(q)$ the logical error rate of the given decoder as a function of them, which is well defined under the conditions of Sec.~\ref{sec:identifiability}. Stage~1 returns an estimate $\widehat q$ of these coefficients, and Stage~2 evaluates $p_L(\widehat q)$. The comparison is at a given relative accuracy on $p_L$, and the coefficient errors are bounded by a common size $\varepsilon_q$. The sensitivity of $p_L$ to these errors is measured by $\|\nabla\log p_L\|_1$. Suppose that $p_L$ is positive on a neighborhood of the true coefficients whose radius is proportional to $\tau$, and that this sensitivity obeys
\begin{equation}
	\|\nabla\log p_L(w)\|_1
	=\frac{\|\nabla p_L(w)\|_1}{p_L(w)}
	\le\frac{C_{\rm sens}}{\tau}
	\label{eq:logical-gradient-bound}
\end{equation}
for all $w$ in the neighborhood $\|w-q\|_\infty\le\Delta\tau$, with $C_{\rm sens}\ge\max\{1,\Delta^{-1}\}$ independent of $\tau$. For positive coefficients satisfying Eq.~\eqref{eq:comparable-positive}, Appendix~\ref{app:positive-gradient} gives $C_{\rm sens}=O(d_\star)$. For more general signed coefficients, the bound is an assumption, and Appendix~\ref{app:quantum-sampling} gives the precise conditions.

From the sensitivity bound we obtain the coefficient accuracy that a given relative tolerance on $p_L$ requires. Integrating $\nabla\log p_L$ along the segment between $q$ and $\widehat q$ shows that the relative error of $p_L(\widehat q)$ is at most $\exp(C_{\rm sens}\|\widehat q-q\|_\infty/\tau)-1$. A relative tolerance $0<\varepsilon_{\rm lr}\le1$ on the learning error is then met by the coefficient accuracy
\begin{equation}
	\varepsilon_q=\frac{\tau\log(1+\varepsilon_{\rm lr})}{C_{\rm sens}}.
	\label{eq:logical-noise-tolerance}
\end{equation}
Since $\varepsilon_{\rm lr}/2\le\log(1+\varepsilon_{\rm lr})\le\varepsilon_{\rm lr}$ in this range, $\varepsilon_q=\Theta(\varepsilon_{\rm lr}\tau/C_{\rm sens})$.

The coefficient accuracy of Eq.~\eqref{eq:logical-noise-tolerance} then determines the number of syndrome records. For observables satisfying Eq.~\eqref{eq:observable-near-isometry}, Proposition~\ref{prop:parameter-inversion}, which follows Zheng \emph{et al.}~\cite{zhengEfficientLearningLogical2026a}, propagates the statistical error of each empirical eigenvalue through the logarithm and the least-squares solution. With Bernstein's inequality this gives an explicit syndrome record count $N_{\mathrm{syn}}^{\mathrm{Bern}}(\varepsilon_q)$, whose expression appears in Eq.~\eqref{eq:learning-bernstein-count}. This count ensures that
\begin{equation}
	\begin{gathered}
	N_{\mathrm{syn}}\ge N_{\mathrm{syn}}^{\mathrm{Bern}}(\varepsilon_q)
	\quad\Longrightarrow\quad
	\|\widehat q-q\|_\infty\le\varepsilon_q\\
	\text{with probability at least }1-\delta_{\rm s}.
	\end{gathered}
	\label{eq:learning-guarantee}
\end{equation}
For a given confidence level, this count can be computed before data collection from the code, the selected observables, the local supports, $\eta$, $\kappa$, and $\varepsilon_q$. If $J\eta$ remains bounded and $\eta$ stays away from $1/2$, where $J$ is the number of noise sources in Eq.~\eqref{eq:global-noise} and $\eta$ is the uniform bound on $\eta_j=1-p_j(I)$ in Eq.~\eqref{eq:identity-dominant}, then for a given $\kappa$ and $0<\varepsilon_q\le1$,
	\begin{equation}
		N_{\mathrm{syn}}^{\mathrm{Bern}}(\varepsilon_q)
		=O\!\left(\varepsilon_q^{-2}\log\frac{2N_{\mathrm{mes}}}{\delta_{\rm s}}\right).
		\label{eq:learning-size-count}
\end{equation}
Since all observables share the same syndrome records, the number $N_{\mathrm{mes}}$ of observables appears only in the logarithm.
\begin{theorem}[Syndrome record complexity]\label{thm:records}
	Assume the uniqueness condition~\eqref{eq:uniqueness-condition}, local error rates $\eta_j\le\eta=O(\tau)$, the sensitivity bound~\eqref{eq:logical-gradient-bound}, and $N_{\mathrm{mes}}$ observables satisfying the near-isometry condition~\eqref{eq:observable-near-isometry}. For $0<\varepsilon_{\rm lr}\le1$, let $\varepsilon_q$ be given by Eq.~\eqref{eq:logical-noise-tolerance}. If $N_{\mathrm{syn}}\ge N_{\mathrm{syn}}^{\mathrm{Bern}}(\varepsilon_q)$, then with probability at least $1-\delta_{\rm s}$ the learned coefficients satisfy
	\begin{equation}
		|p_L(\widehat q)-p_L(q)|\le\varepsilon_{\rm lr}\,p_L(q),
		\label{eq:learning-relative-guarantee}
	\end{equation}
	and as $\tau\to0$ the sufficient syndrome record count satisfies
	\begin{equation}
		N_{\mathrm{syn}}^{\rm suf}:=N_{\mathrm{syn}}^{\mathrm{Bern}}(\varepsilon_q)
		=O\!\left(\frac{C_{\mathrm{syn}}(n,d)}{\tau\varepsilon_{\rm lr}^2}\right).
		\label{eq:learning-low-noise-count}
	\end{equation}
	Moreover, if Eq.~\eqref{eq:comparable-physical} holds and $\tau_0\le1$ is chosen in Eq.~\eqref{eq:physical-noise-threshold} so that $J\tau_0=O(1)$ and $J\tau_0^{1-1/\nu}=O(d_\star)$ for some fixed $\nu>1$, then for code families on $n$ physical qubits with $J=O(n)$ local noise sources and $d_\star=\Theta(d)$, the constant in Eq.~\eqref{eq:learning-low-noise-count} satisfies
	\begin{equation}
		C_{\mathrm{syn}}(n,d)=O(nd^2\log n)
		\label{eq:syn-constant-bound}
	\end{equation}
	for the observable count of Proposition~\ref{prop:random-observables}.
\end{theorem}
		
Appendix~\ref{app:quantum-sampling} proves the first part of Theorem~\ref{thm:records} and Appendix~\ref{app:scdist-records} proves the second part. The constant in Eq.~\eqref{eq:learning-low-noise-count} is
\begin{equation}
	C_{\mathrm{syn}}(n,d)=J C_{\rm sens}^2\log\frac{2N_{\mathrm{mes}}}{\delta_{\rm s}}.
	\label{eq:syn-constant-definition}
\end{equation}
For each observable, the indicator of a $-1$ outcome has variance at most $J\eta$. For a given code and relative accuracy, the record count therefore grows only as $\tau^{-1}$ even though the required coefficient accuracy is of order $\tau$. Under Eq.~\eqref{eq:comparable-physical} and the condition on $\tau_0$ in Theorem~\ref{thm:records}, Appendix~\ref{app:positive-gradient} gives $C_{\rm sens}=O(d_\star)$ uniformly across codes. Substituting this bound and the observable count of Proposition~\ref{prop:random-observables} into Eq.~\eqref{eq:syn-constant-definition} gives Eq.~\eqref{eq:syn-constant-bound} for $J=O(n)$ and $d_\star=\Theta(d)$.

In the proof of $C_{\rm sens}=O(d_\star)$, an exponential moment inequality is applied with a free parameter $s$, chosen as $s=\nu^{-1}\log(1/(\Delta\tau))$. The resulting bound is a sum of $\nu d_\star$ and a remainder of order $\tau_0^{1-1/\nu}$, which vanishes as $\tau_0\to0$ for any fixed $\nu>1$, so the choice of $\nu>1$ affects the constants but not the $O(d_\star)$ bound.

We now compare the method with direct logical counting. Direct logical counting applies the Bernoulli estimator of Sec.~\ref{sec:classical-sampling} to experimental records. Since Appendix~\ref{app:efficiency} shows that $p_L=\Theta(\tau^{d_\star})$, it needs $O(\tau^{-d_\star}\varepsilon^{-2})$ shots at a given confidence level, whereas Theorem~\ref{thm:records} with $\varepsilon_{\rm lr}\propto\varepsilon$ gives $O(\tau^{-1}\varepsilon^{-2})$ syndrome records. Thus, for a given code with $d_\star>1$, the syndrome record count is smaller than the direct shot count by a factor of order $\tau^{d_\star-1}$, which vanishes as $\tau\to0$.

\subsection{End-to-end error bound}\label{sec:total-error}

The output $\widehat p_L$ of the method is a numerical estimate of $p_L(\widehat q)$, the logical error rate of the learned model. Its error with respect to the true value has two parts,
\begin{equation}
 |\widehat p_L-p_L(q)|
 \le |p_L(\widehat q)-p_L(q)|
     +|\widehat p_L-p_L(\widehat q)|.
 \label{eq:total-error}
\end{equation}
The first is the learning error bounded by Theorem~\ref{thm:records}. The second is the computational error of Stage~2, which Proposition~\ref{prop:error} bounds by the statistical and truncation terms, with $\Gamma$, the stratum probabilities, and the truncation bound all evaluated for the learned coefficients. Choosing $\varepsilon_{\rm lr}=\varepsilon/3$ and bounding the second term by $(\varepsilon/3)p_L(\widehat q)$ makes the final relative error at most $\varepsilon$, with the same scaling of the syndrome record count. When the confidence parameters of observable selection, learning, and classical sampling are combined, this relative error bound holds with probability at least $1-\delta_{\rm d}-\delta_{\rm s}-\delta_{\rm MC}$, as Appendix~\ref{app:quantum-sampling} shows. Therefore, the required number of syndrome records scales as $\tau^{-1}\varepsilon^{-2}$, as in Theorem~\ref{thm:records}.

\section{Numerical experiments}\label{sec:numerics}

The results of Sec.~\ref{sec:theory} establish how the classical sample count and the syndrome record count scale in the low-noise limit for a code held constant. In this section we measure both counts at finite noise rates and examine how their reduction relative to direct estimation varies with the code distance. We simulate a memory experiment on the rotated planar surface code $[[d^2,1,d]]$ with one round of ideal syndrome measurement, as assumed in Sec.~\ref{sec:background}. Circuit-level noise can be treated in the same way by replacing the code with the spacetime code of the circuit~\cite{xiaoSituBenchmarkingFaultTolerant2026}. The first experiment assumes a known noise model and tests Theorem~\ref{thm:efficiency} by comparing the classical cost of error-stratified sampling with that of direct sampling. The second experiment treats the noise as unknown and tests Theorem~\ref{thm:records}. It learns the noise from simulated syndrome records and compares the number of these records with the number of shots that direct logical counting requires.

\subsection{Setup}\label{sec:numerics-setup}

We first specify the noise model and the parameter sweeps used in both experiments. The noise model is a local Pauli model with nonuniform error probabilities, because the dynamic program of Sec.~\ref{sec:method-dp} is designed for this setting. The noise model includes Pauli errors on individual qubits and on neighboring qubit pairs. At each location, the probabilities of all nonidentity Pauli errors are drawn independently from a lognormal distribution, as assumed in the noise model of Hockings \emph{et al.}~\cite{hockingsScalableNoiseCharacterization2025a}. The noise level is specified by the mean local error rate $\bar\eta$, defined as the mean total error rate averaged over the $J$ noise sources of Eq.~\eqref{eq:global-noise}. The mean rate of a single-qubit noise source is set to $0.15$ times that of a two-qubit noise source. Two sweeps are performed. The first varies $10^{-5}\le\bar\eta\le10^{-3}$ at $d=7$ and probes the low-noise limit of the theorems for a code held constant. The second varies $d=5,7,\ldots,15$ at $\bar\eta=3.5\times10^{-4}$ and probes the dependence on the code size, which the theorems leave open. One noise instance is drawn at each parameter point, and the decoder is minimum-weight perfect matching throughout.

The two experiments allocate the classical samples of Stage~2 in the same way. The optimal allocation of Eq.~\eqref{eq:optimal-allocation-main} requires the failure rates $h_z$, which are unknown before sampling. Instead, we first give each stratum in $\mathcal Z_{\rm s}$ a minimum number of samples and then distribute the remaining samples over the same strata in proportion to $\sqrt{\pi_z}$. The reason is that strata with more selected factors have smaller probabilities but typically higher failure rates, so their optimal share decreases more slowly than $\pi_z$. The allocation in proportion to $\sqrt{\pi_z}$ also decreases more slowly than $\pi_z$ and so follows this trend. In the low-noise limit, both this allocation and the optimal one assign almost all samples to the stratum in $\mathcal Z_{\rm s}$ with the fewest selected factors, so the two sample counts agree to leading order, as Appendix~\ref{app:scdist-geometry} shows for the surface-code model.

All computations were performed on a server with two Intel Xeon Platinum 8476C processors with $96$ physical cores in total and 512~GiB of memory, running Ubuntu~22.04. Stim~\cite{gidneyStimFastStabilizer2021} samples the error-correction circuits, and PyMatching~\cite{higgottSparseBlossomCorrecting2025a} performs the minimum-weight perfect-matching decoding. The timed runs use $30$ worker processes for each method, and the accuracy checks use $96$. Appendix~\ref{app:numerics} gives further details on the software, noise generation, and statistical procedures.

\subsection{Classical cost with a known noise model}\label{sec:numerics-classical}

In the first experiment the noise model is known, so only Stage~2 of the method is run. We compare its classical sample count and runtime with those of direct sampling and thereby test Theorem~\ref{thm:efficiency}. Direct sampling draws errors from the local channels with Stim and Sinter, whereas error-stratified sampling uses the equivalent product of merged physical factors, as Theorem~\ref{thm:equivalence} states. At each parameter point, we time one run of each method with the same decoder and the same stopping rule. At successive checkpoints each computes confidence intervals for $p_L$ that hold simultaneously with probability at least $95\%$, and a run stops once the lower endpoint is positive and the interval radius is at most $10\%$ of the lower endpoint. Appendix~\ref{app:numerics-classical} gives the details.

\begin{figure*}[tbp]
	\centering
	\includegraphics[scale=0.8]{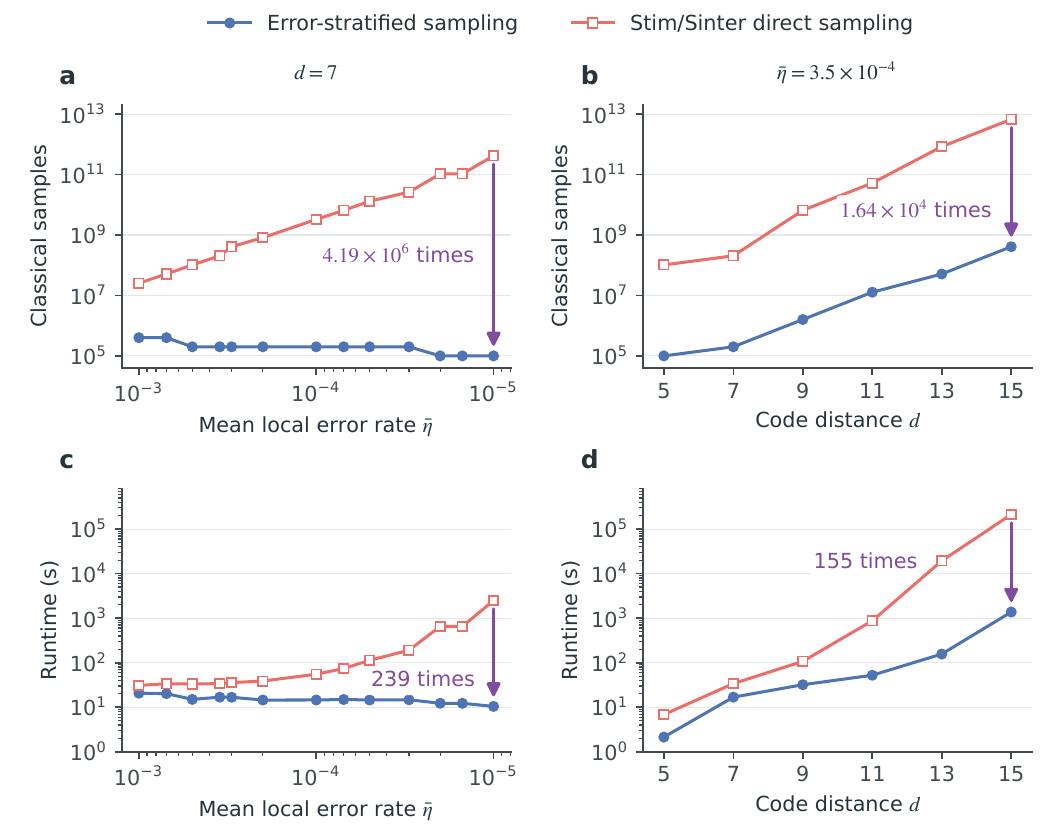}
	\caption{Classical cost with a known noise model. (a,b) Number of classical samples at stopping and (c,d) total runtime, including model construction, dynamic programming, sampling, and decoding. Panels (a,c) use $d=7$, with the noise decreasing to the right, and panels (b,d) use $\bar\eta=3.5\times10^{-4}$. The arrows mark the ratio of direct to stratified cost at the lowest $\bar\eta$ and at $d=15$. Each point is one complete run, and the lines guide the eye. The stratified count in (a) decreases slightly as $\bar\eta$ decreases, because fewer strata are sampled and each of them receives a minimum number of samples.}
	\label{fig:results-cost}
\end{figure*}

Fig.~\ref{fig:results-cost}(a) shows the sweep over $\bar\eta$ at $d=7$, which follows the behavior that Theorem~\ref{thm:efficiency} predicts. As $\bar\eta$ decreases from $10^{-3}$ to $10^{-5}$, the number of direct samples rises from $2.56\times10^7$ to $4.19\times10^{11}$, following the $1/p_L$ scaling, whereas the number of stratified samples falls from $4\times10^5$ to $10^5$. At the lowest $\bar\eta$ the ratio of the two counts is $4.19\times10^6$. The stratified count does not grow because sampling only estimates the failure rates $h_z$, which stay nearly constant as the noise decreases. In the dominant stratum $(K,U,R)=(2,4,0)$, the failure rate stays near $2.6\%$. The slight decrease in the count comes from the number of sampled strata, which falls from $85$ to $15$ and reduces the samples taken by the minimum allocations.

At the lowest $\bar\eta$, error-stratified sampling reduces the runtime from $2495\,\mathrm{s}$ to $10.45\,\mathrm{s}$, a factor of $239$. Fig.~\ref{fig:results-cost}(c) gives these runtimes. This factor is smaller than the ratio of the sample counts, because Stim draws direct samples in batches at a low cost per sample, whereas each stratified sample requires a backward pass through the dynamic-programming tables in addition to its decoder call, and the tables are built first. Thus, the runtime ratio shows that the gain remains after this overhead is included.

The sweep over the distance complements Theorem~\ref{thm:efficiency}, which concerns a given code, and tests the distance dependence discussed after it. Fig.~\ref{fig:results-cost}(b,d) shows the results. Both methods need more samples and more time as $d$ increases, and error-stratified sampling uses fewer of both at every distance. At $d=15$, where $p_L\approx2.9\times10^{-10}$, it uses $4.096\times10^8$ samples against $6.711\times10^{12}$ for direct sampling, a ratio of $1.64\times10^4$, and reduces the runtime from $59.1$ hours to $22.9$ minutes, a factor of $155$.

From $d=5$ to $d=15$, this sample ratio grows by a factor of $16$, much less than in the noise sweep. The ratio is close to the sample gain $G_{\rm opt}$ of Sec.~\ref{sec:classical-sampling}. When a single stratum with a small failure rate dominates both $p_L$ and the stratified standard deviation $S$ of Eq.~\eqref{eq:optimal-allocation-main}, Eq.~\eqref{eq:optimal-required-samples-main} gives $G_{\rm opt}\approx1/\pi_z$, so the gain is set by the probability of this stratum. As the code grows, the dominant stratum moves to a higher factor count, but the number of ways to select these factors also grows, so its probability falls only by a factor of about eight between the two endpoints. An estimate of $G_{\rm opt}$ from the measured failure rates of all sampled strata reproduces the observed increase.

\begin{figure*}[tbp]
	\centering
	\includegraphics[scale=0.8]{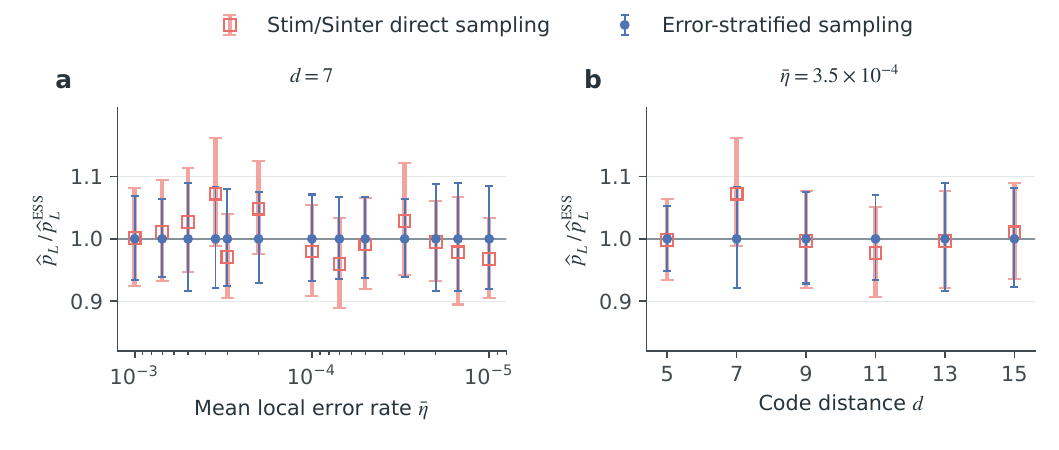}
	\caption{Agreement between the two classical estimates of the logical error rate. Point estimates and confidence intervals are divided by the error-stratified estimate $\widehat p_L^{\rm ESS}$, and the error bars are the intervals used in the stopping rule. The intervals of the two methods overlap at all $18$ parameter points.}
	\label{fig:results-accuracy}
\end{figure*}

As Fig.~\ref{fig:results-accuracy} shows, the two methods agree at every parameter point, in that their confidence intervals for the logical error rate overlap in all $18$ cases. We also validate each stopping count in $10$ independent trials against an independent reference value $p_{\rm ref}$, as detailed in Appendix~\ref{app:numerics-classical}. For both methods, all $180$ estimates at the $18$ parameter points are within $10\%$ of $p_{\rm ref}$.

\Needspace{11\baselineskip}
\subsection{Record counts with unknown noise}\label{sec:numerics-quantum}

In the second experiment, the noise model of the quantum memory in Eq.~\eqref{eq:global-noise} is unknown, so the full method is run, and we compare the syndrome record count with the direct shot count, as in Theorem~\ref{thm:records}. In each trial, a batch of $N_{\rm syn}$ syndrome records is simulated, the $m_{\mathrm{cls}}$ syndrome class coefficients of Eq.~\eqref{eq:class-parameter} are learned from it with negative estimates retained, and error-stratified sampling evaluates the logical error rate of the learned model. The result is compared with the reference value $p_{\rm ref}$ of Sec.~\ref{sec:numerics-classical}, which is computed independently from the known model.

\begin{figure*}[tbp]
	\centering
	\includegraphics[scale=0.8]{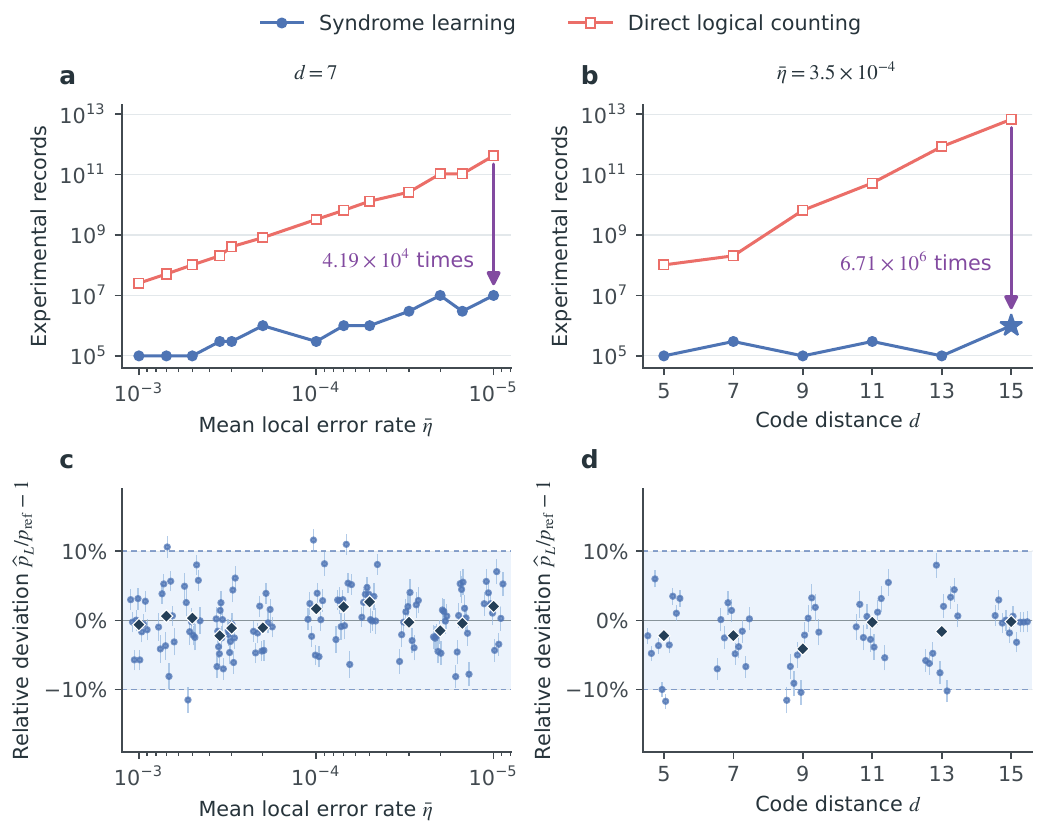}
	\caption{Record counts with unknown noise. (a,b) Circles show the number of syndrome records used to learn the model for error-stratified sampling. Squares show the direct Stim/Sinter shot counts from Fig.~\ref{fig:results-cost}(a,b). The arrows give the ratio of direct shots to syndrome records at the lowest $\bar\eta$ and at $d=15$. The star marks the record count quoted in the text for $d=15$. (c,d) Relative deviations of the $10$ trials at the reported syndrome record counts (circles) and their mean (diamonds). The bars give the classical sampling radius $R_{{\rm MC},b}/p_{\rm ref}$ of each fitted model. The shading marks $\pm10\%$. The circles and their error bars in (c,d) are offset horizontally for clarity.}
	\label{fig:results-quantum}
\end{figure*}

Two parts of our implementation differ from the procedure analyzed in Sec.~\ref{sec:quantum-sampling}. First, to reduce the classical cost of the inversion, we draw only $N_{\mathrm{mes}}=\max\{\lceil1.35m_{\mathrm{cls}}\rceil,m_{\mathrm{cls}}+64\}$ observables uniformly at random. This number is far smaller than Eq.~\eqref{eq:random-observable-count} requires, and we check only that $A$ has full column rank rather than the near-isometry condition~\eqref{eq:observable-near-isometry}. Second, to estimate the parameters more accurately, we use least squares weighted by the inverse estimated variances of the log eigenvalues instead of the ordinary least squares of Eq.~\eqref{eq:least-squares}. The weighted estimator is given in Eq.~\eqref{eq:numerical-wls}.

At each parameter point, we choose $N_{\rm syn}$ from pilot simulations and apply the accuracy check of Appendix~\ref{app:numerics-quantum} to $10$ new trials. For direct logical counting, we use the shot counts and validation trials of the classical comparison, since each direct shot gives one logical outcome. Appendix~\ref{app:numerics-quantum} gives the details, including the treatment of the uncertainty of $p_{\rm ref}$.

Fig.~\ref{fig:results-quantum}(a) shows that the advantage of syndrome learning over direct logical counting grows as the noise decreases. At $d=7$, as $\bar\eta$ decreases from $10^{-3}$ to $10^{-5}$, the syndrome record count rises from $10^5$ to $10^7$, by the same factor as the decrease in $\bar\eta$, consistent with the $\tau^{-1}$ scaling of Theorem~\ref{thm:records}. Over the same sweep the direct shot count rises by a factor of $1.6\times10^4$, so the ratio of direct shots to syndrome records grows from $256$ to $4.19\times10^4$. At $d=15$ and $\bar\eta=3.5\times10^{-4}$, Fig.~\ref{fig:results-quantum}(b) shows that syndrome learning and direct logical counting pass the accuracy check with $10^6$ records and $6.71\times10^{12}$ shots per trial, respectively, a ratio of $6.71\times10^6$.

The learned estimates are also accurate, with a mean absolute relative deviation between $1.04\%$ and $5.30\%$ across the parameter points, as Fig.~\ref{fig:results-quantum}(c,d) shows. Negative values among the learned coefficients are retained by the signed estimator, and the sign overhead is negligible, with $\Gamma<1.008$ in all trials shown.

In the noise sweep at $d=7$, the classical sample count remains bounded and the syndrome record count grows approximately as $1/\bar\eta$, consistent with Theorems~\ref{thm:efficiency} and~\ref{thm:records}. In the distance sweep at $\bar\eta=3.5\times10^{-4}$, the reductions in both classical samples and syndrome records increase overall from $d=5$ to $d=15$, in line with the distance dependence analyzed in Appendix~\ref{app:scdist}.
\section{Discussion and conclusion}\label{sec:conclusion}

We have proposed a method that estimates very low logical error rates from syndrome records alone, without any logical measurement. For the Pauli factor model learned by the procedure of Zheng \emph{et al.}~\cite{zhengEfficientLearningLogical2026a}, we developed error-stratified sampling to evaluate the logical error rate. Its dynamic program computes the stratum probabilities and draws exact conditional samples within each stratum for nonuniform and possibly negative coefficients. By Theorem~\ref{thm:records}, the number of syndrome records needed for a given code, decoder, and relative accuracy grows as $1/\tau$ with the physical noise scale $\tau$, whereas direct logical counting needs a number of shots of order $1/p_L$. The record bound puts the heuristic estimate of Zheng \emph{et al.} on a rigorous footing. For positive coefficients of order $\tau$, Theorem~\ref{thm:efficiency} shows that the number of classical samples needed for a given relative standard error stays bounded as $p_L\to0$.

We tested the method on a distance-15 surface-code memory with a mean local error rate of $3.5\times10^{-4}$ and $p_L\approx2.9\times10^{-10}$. The full method used $10^6$ syndrome records per trial and direct logical counting used $6.71\times10^{12}$ shots, a ratio of $6.71\times10^6$. In all $10$ trials, the estimates of both approaches were within $10\%$ of the reference value. With a known noise model and the same stopping rule, error-stratified sampling used $1.64\times10^{4}$ times fewer classical samples than direct Monte Carlo sampling and ran $155$ times faster.

We can extend the method in three directions. First, the analysis and the simulations in this work use sparse local Pauli noise. Extending the noise model to coherent errors, leakage, and other non-Pauli errors would make the method applicable to a wider range of experiments. Second, circuit-level noise with measurement errors can be treated by applying the method to the spacetime code of repeated syndrome extraction. The spacetime code contains many more fault locations than the code itself, so the growth of the sample count with the code distance becomes more important in this setting. The strata labeled by $(K,U,R)$ do not resolve where the errors act, and refining the strata by the location of the errors would slow this growth. Finally, several rare-event and extrapolation methods have been developed to estimate low logical error rates. These methods target the same regime of small $p_L$ as our method, so a comparison of their accuracy and computational cost with ours would show where each approach is preferable.

\begin{acknowledgments}
We thank Min-Hsiu Hsieh and Chen Zhao for helpful discussions.
We used GPT-6 Astra to assist with some of the mathematical derivations and to edit the manuscript for clarity and style.
\end{acknowledgments}

\bibliography{references}

\clearpage
\onecolumngrid
\appendix
\numberwithin{equation}{section}
\numberwithin{proposition}{section}
\numberwithin{lemma}{section}
\section{Main notation}\label{app:notation}

Tables~\ref{tab:notation-learning} and \ref{tab:notation-sampling} collect the symbols that recur across sections. Symbols that are used only near their definition are omitted.

\begin{notationtable}
\centering
\caption{Notation for the noise model and for syndrome learning. The learning matrix $A$ is distinct from the selection indicators $A_i$ of Sec.~\ref{sec:method-ess}.}
\label{tab:notation-learning}
\begin{tabular}{@{}p{0.24\linewidth}p{\dimexpr0.76\linewidth-2\tabcolsep\relax}@{}}
\toprule
Notation & Meaning\\
\midrule
$\sigma(E),\ \mathcal D(s)$ & Syndrome of an error and recovery returned by the decoder\\
$F(E),\ p_L$ & Failure indicator and logical error rate\\
$J,\ \gamma_j$ & Number of local noise sources and support of noise source $j$\\
$\eta_j,\ \eta$ & Total error rate of noise source $j$ and uniform bound, $\eta_j\le\eta<1/2$\\
$\lambda(Q)$ & Pauli eigenvalue of the noise on $Q$\\
$\mathcal K,\ m_{\mathrm{phy}}$ & Candidate set and number of merged physical factors, $m_{\mathrm{phy}}=|\mathcal K|$\\
$P_i,\ q_i$ & Pauli operator and coefficient of merged physical factor $i$ \\
$\mathcal V,\ m_{\mathrm{cls}}$ & Nonzero syndrome class labels and their number, $m_{\mathrm{cls}}=|\mathcal V|$\\
$t_c,\ q_c,\ E_c$ & Log parameter, coefficient, and representative of syndrome class $c$\\
$N_{\mathrm{mes}},\ A,\ \kappa$ & Number of observables, learning matrix, and distortion in the near-isometry condition\\
$N_{\mathrm{syn}}$ & Number of syndrome records, shared by all observables\\
\bottomrule
\end{tabular}
\end{notationtable}

\begin{notationtable}
\centering
\caption{Notation for error-stratified sampling and its analysis.}
\label{tab:notation-sampling}
\begin{tabular}{@{}p{0.24\linewidth}p{\dimexpr0.76\linewidth-2\tabcolsep\relax}@{}}
\toprule
Notation & Meaning\\
\midrule
$m,\ (P_i,q_i)$ & Number of input factors and the $i$th factor supplied to Stage~2\\
$\boldsymbol a,\ \omega(\boldsymbol a)$ & Selection of factors and its quasiprobability\\
$\widetilde{\mathbb P},\ \Gamma$ & Auxiliary distribution and sign overhead\\
$\boldsymbol A=(A_1,\ldots,A_{m})$ & Random selection under $\widetilde{\mathbb P}$, with $A_i=1$ if factor $i$ is selected\\
$K,\ U,\ R$ & Selected factor count, cumulative Pauli weight, and sign parity\\
$z=(k,u,r),\ \pi_z,\ h_z$ & Stratum, its probability, and its failure rate\\
$D_i$ & Table of partial-label probabilities after $i$ factors\\
$t_{\rm ec},\ K_{\max}$ & Correction radius and cutoff on $K$\\
$N_z,\ N_{\mathrm{MC}}$ & Classical samples per stratum and in total\\
$B_{\rm MC},\ B_{\rm tr}$ & Statistical bound and truncation bound\\
$\delta_{\rm d},\ \delta_{\rm s},\ \delta_{\rm MC}$ & Confidence parameters for observable selection, syndrome statistics, and classical sampling\\
$\varepsilon_q,\ \varepsilon_{\rm lr},\ \varepsilon_{\rm tr}$ & Coefficient accuracy, relative logical tolerance for learning, and truncation tolerance\\
$\tau,\ d_\star$ & Noise scale $\max_j\max_{a\ne I}p_j(a)$ and smallest number of factors that causes a logical failure\\
$C_{\rm sens}$ & Sensitivity constant, $\|\nabla\log p_L\|_1\le C_{\rm sens}/\tau$\\
\bottomrule
\end{tabular}
\end{notationtable}

The remaining appendices follow the order of the main text. Appendix~\ref{app:model} proves the results on the noise model and its identifiability in Sec.~\ref{sec:background} and restates the two learning results used in Secs.~\ref{sec:method-learning} and~\ref{sec:quantum-sampling} with proofs and explicit constants. Appendix~\ref{app:stratification} verifies the properties of error-stratified sampling stated in Sec.~\ref{sec:method} and proves the truncation bound. Appendix~\ref{app:learning} proves the estimator bounds of Sec.~\ref{sec:estimator-bounds} and Theorems~\ref{thm:efficiency} and \ref{thm:records}, and it makes their dependence on the code distance explicit for the surface code. Appendix~\ref{app:numerics} gives the details of the numerical experiments in Sec.~\ref{sec:numerics}.

\section{Factor model, identifiability, and learning guarantees}
\label{app:model}

This appendix proves Theorems~\ref{thm:equivalence} and \ref{thm:factor-bounds} and derives the properties of the learning matrix used in Sec.~\ref{sec:identifiability}. The appendix then restates the uniqueness of the logical noise as Proposition~\ref{prop:uniqueness} and proves it. This proposition shows that merging the syndrome classes of Eq.~\eqref{eq:syndrome-class} preserves the logical distribution for a given decoder. Appendices~\ref{app:random-observables} and \ref{app:syndrome-learning} concern prior results. They restate the two learning results of Zheng \emph{et al.}~\cite{zhengEfficientLearningLogical2026a} that Secs.~\ref{sec:method-learning} and~\ref{sec:quantum-sampling} use and prove them with explicit constants. Throughout this appendix, Pauli products are taken modulo overall phase. Commutation between Pauli operators is determined by the binary symplectic inner product. 

\subsection{Local factorization}\label{app:factorization}

On the support $\gamma_j$ of noise source $j$ in Eq.~\eqref{eq:local-noise}, let $\mathcal A_j=\mathcal P(\gamma_j)$, a group of order $N_{\mathrm{loc},j}=4^{r_j}$ with $r_j=|\gamma_j|$, and write
\[
 \chi_Q(a)=(-1)^{\langle Q,a\rangle},\qquad
 \lambda_j(Q)=\sum_{a\in\mathcal A_j}p_j(a)\chi_Q(a).
\]
Character orthogonality gives
\begin{equation}
 \sum_{Q\in\mathcal A_j}\chi_Q(a)\chi_Q(b)
 =N_{\mathrm{loc},j}\mathbf 1_{\{a=b\}},\qquad
 p_j(a)=\frac1{N_{\mathrm{loc},j}}\sum_{Q\in\mathcal A_j}\lambda_j(Q)\chi_Q(a).
 \label{eq:app-local-fourier}
\end{equation}
The first identity follows by translation in the group. If $a\ne b$, exactly half of the Pauli operators in $\mathcal A_j$ anticommute with the nonidentity operator $ab$, so the terms $\chi_Q(ab)=\pm1$ cancel in pairs and the first sum vanishes. If $a=b$, each summand is $1$. Interchanging the finite sums in the first identity gives the second. Since $\eta_j=1-p_j(I)<1/2$, we have
\begin{equation}
 \lambda_j(Q)
 =1-2\sum_{a:\langle Q,a\rangle=1}p_j(a)
 \ge 1-2\eta_j>0,
 \label{eq:app-positive-eigenvalues}
\end{equation}
so every local eigenvalue has a real logarithm.

To find the factor coefficients, suppress the subscript $j$ and write $N_{\mathrm{loc}}=|\mathcal A|$ for the number of local Pauli operators. Let $W$ be the matrix $W[Q,a]=\chi_Q(a)$ with rows and columns indexed by $\mathcal A$, with the identity placed first, and let $W'$ be the submatrix obtained by removing the identity row and column. Character orthogonality and the symmetry of the symplectic inner product give $W^2=N_{\mathrm{loc}}I$. Let $\mathbf e$ be the all-ones vector of length $N_{\mathrm{loc}}-1$. Block multiplication then gives
\[
 (\mathbf e\mathbf e^{\mathsf T})W'=-\mathbf e\mathbf e^{\mathsf T},\qquad (W')^2+\mathbf e\mathbf e^{\mathsf T}=N_{\mathrm{loc}}I.
\]
Consequently, the real matrix with rows and columns indexed by the nonidentity elements,
\begin{equation}
 H[Q,a]=\langle Q,a\rangle=\frac{1-\chi_Q(a)}2,
 \qquad Q,a\ne I,
 \label{eq:app-local-commutation-matrix}
\end{equation}
satisfies
\begin{equation}
 H^{-1}=-\frac2{N_{\mathrm{loc}}} W',
 \qquad
 H\left(-\frac2{N_{\mathrm{loc}}} W'\right)
 =-\frac1{N_{\mathrm{loc}}}\bigl(\mathbf e\mathbf e^{\mathsf T}W'-(W')^2\bigr)=I.
 \label{eq:app-local-matrix-inverse}
\end{equation}

\begin{proof}[Proof of Theorem~\ref{thm:equivalence}]
Fix one local channel. The Pauli factor
\[
 \mathcal B_a(q)=(1-q)[I]+q[a]
\]
has the eigenvalue
\[
 (1-q)+q\chi_Q(a)=(1-2q)^{\langle Q,a\rangle}
\]
on the Pauli operator $Q$. Keep one factor for each nonidentity $a$, suppose all $q_a<1/2$, and set $\xi_a=\log(1-2q_a)$. Each factor maps every Pauli operator $Q$ to a multiple of itself, so the product of the factors multiplies $Q$ by $\prod_{a\ne I}(1-2q_a)^{\langle Q,a\rangle}$. By Eq.~\eqref{eq:app-local-fourier}, two Pauli channels are equal if and only if they have the same eigenvalue on every Pauli operator. Both eigenvalues are positive by Eq.~\eqref{eq:app-positive-eigenvalues} and $q_a<1/2$, and both equal $1$ at $Q=I$. Taking logarithms, we find that the product of the factors equals the local channel if and only if
\begin{equation}
 \log\lambda(Q)=\sum_{a\ne I}H[Q,a]\xi_a,
 \qquad Q\ne I.
 \label{eq:app-local-log-system}
\end{equation}
By Eq.~\eqref{eq:app-local-matrix-inverse} this equation has a unique real solution. Restoring the local subscript, it takes the form
\begin{equation}
 \xi_{j,a}
 =-\frac2{N_{\mathrm{loc},j}}\sum_{Q\in\mathcal A_j\setminus\{I\}}
       \chi_Q(a)\log\lambda_j(Q),\qquad
 q_{j,a}=\frac{1-\exp(\xi_{j,a})}{2}<\frac12.
 \label{eq:app-local-factor-inverse}
\end{equation}
The resulting product has the same eigenvalues as the local channel on every Pauli operator, so the two channels are equal by Eq.~\eqref{eq:app-local-fourier}. Any other coefficients satisfying $q_{j,a}<1/2$ would give a real solution of Eq.~\eqref{eq:app-local-log-system} and hence coincide with the coefficients above. Thus, uniqueness holds on this parameter domain for the chosen nonidentity local Pauli operators.
\end{proof}

We now derive the global composition and the merging rule in Eq.~\eqref{eq:merge}. Let $\iota_j$ be the embedding of a local operator in the full system, and draw $a_j\sim p_j$ independently for each noise source, so that the total physical error is $E=\prod_j\iota_j(a_j)$. Multiplicativity of the characters gives
\begin{equation}
 \lambda(Q)
 =\mathbb E\chi_Q(E)
 =\prod_j\mathbb E\chi_Q(\iota_j(a_j))
 =\prod_j\lambda_j(Q|_{\gamma_j}).
 \label{eq:app-global-eigenvalues}
\end{equation}
The second equality follows from the independence of the noise sources and holds even when their supports overlap. Let $P_1,\ldots,P_{m_{\mathrm{phy}}}$ be the distinct global Pauli operators obtained by embedding the nonidentity Pauli operators of the local factors. Two factors for the same Pauli operator satisfy
\[
 \mathcal B_P(q)\circ\mathcal B_P(q')
 =\mathcal B_P(q+q'-2qq'),\qquad
 1-2(q+q'-2qq')=(1-2q)(1-2q').
\]
Since all Pauli conjugation maps commute, the factors with the same $P_i$ merge into one factor $\mathcal B_{P_i}(q_i)$ with the parameters of Eq.~\eqref{eq:merge}. Each product in Eq.~\eqref{eq:merge} is positive, so $q_i<1/2$, and the total channel takes the form of Eq.~\eqref{eq:global-factor-model}.

\subsection{Factor coefficients and local probabilities}\label{app:factor-bounds}

\begin{proof}[Proof of Theorem~\ref{thm:factor-bounds}]
Consider the local channel in the theorem and write $\mathcal A=\mathcal P(\gamma)$, $N_{\mathrm{loc}}=4^{|\gamma|}$, $\eta=1-p(I)$, and $\lambda_0=1-2\eta>0$. Applying Eq.~\eqref{eq:app-positive-eigenvalues} to this channel bounds all local eigenvalues by $\lambda_0\le\lambda(Q)\le1$. For $a\ne I$, among the elements $Q\in\mathcal A\setminus\{I\}$ there are $N_{\mathrm{loc}}/2-1$ with $\chi_Q(a)=1$ and $N_{\mathrm{loc}}/2$ with $\chi_Q(a)=-1$. Splitting the sum in the inversion formula~\eqref{eq:app-local-factor-inverse} into these two groups gives
\begin{equation}
 \log\lambda_0\le\xi_a
 \le-\left(1-\frac2{N_{\mathrm{loc}}}\right)\log\lambda_0.
 \label{eq:appa-local-log-range}
\end{equation}
Exponentiating gives
\[
 \lambda_0\le1-2q_a
 \le\lambda_0^{-(1-2/N_{\mathrm{loc}})},
\]
which is the two-sided bound in Eq.~\eqref{eq:factor-coefficient-bounds}. Since $\lambda_0^{-(1-2/N_{\mathrm{loc}})}\le\lambda_0^{-1}$, the magnitude of the negative endpoint is at most $(\lambda_0^{-1}-1)/2=\eta/\lambda_0$, while the positive endpoint satisfies $q_a\le\eta\le\eta/\lambda_0$. This gives the absolute bound.

To compare the factor coefficients with the original probabilities, set
\begin{equation}
 \zeta_Q=\sum_{b:\langle Q,b\rangle=1}p(b),
 \qquad
 \rho_Q=-\log(1-2\zeta_Q)-2\zeta_Q.
 \label{eq:appa-local-log-remainder}
\end{equation}
Here $0\le\zeta_Q\le\eta$ and $\zeta_I=\rho_I=0$. The logarithmic remainder satisfies
\begin{equation}
 0\le\rho_Q
 =\int_0^{\zeta_Q}\frac{4t}{1-2t}\,\mathrm dt
 \le\frac{2\zeta_Q^2}{\lambda_0}.
 \label{eq:appa-local-log-remainder-bound}
\end{equation}
From
\[
 \zeta_Q
 =\frac12\sum_{b\in\mathcal A\setminus\{I\}}
       p(b)\bigl(1-\chi_Q(b)\bigr)
\]
and character orthogonality, we obtain for each $a\ne I$
\[
 \sum_{Q\in\mathcal A}\chi_Q(a)\zeta_Q
 =-\frac{N_{\mathrm{loc}}}{2}p(a).
\]
Substituting $\log\lambda(Q)=-2\zeta_Q-\rho_Q$ into Eq.~\eqref{eq:app-local-factor-inverse} separates the first-order term from the remainder,
\begin{equation}
 \xi_a=-2p(a)+\nu_a,\qquad
 \nu_a
 =\frac2{N_{\mathrm{loc}}}\sum_{Q\in\mathcal A\setminus\{I\}}
       \chi_Q(a)\rho_Q.
 \label{eq:appa-factor-remainder}
\end{equation}
The same orthogonality relation also gives
\begin{equation}
 \sum_{Q\in\mathcal A}\zeta_Q^2
 =\frac{N_{\mathrm{loc}}}{4}
   \left(\eta^2+\sum_{b\in\mathcal A\setminus\{I\}}p(b)^2\right).
 \label{eq:appa-local-square-sum}
\end{equation}
Combining this with Eq.~\eqref{eq:appa-local-log-remainder-bound} gives
\begin{align}
 |\nu_a|
 &\le\frac2{N_{\mathrm{loc}}}\sum_{Q\in\mathcal A}\rho_Q
 \le\frac4{N_{\mathrm{loc}}\lambda_0}\sum_{Q\in\mathcal A}\zeta_Q^2\notag\\
 &=\frac{\eta^2+\sum_{b\ne I}p(b)^2}{\lambda_0}
 \le\frac{2\eta^2}{\lambda_0},
 \label{eq:appa-remainder-bound}
\end{align}
where the last step uses $\sum_{b\ne I}p(b)^2\le\eta^2$. Dividing the remainder bound by $2$ gives Eq.~\eqref{eq:factor-log-probability-bound}.

Finally, Eq.~\eqref{eq:appa-local-log-range} gives
\[
 |\xi_a|\le-\log\lambda_0
 \le\frac{2\eta}{\lambda_0}.
\]
The exponential remainder bound $|1-e^u+u|\le u^2e^{|u|}/2$ then yields
\begin{equation}
 \left|q_a+\frac{\xi_a}2\right|
 =\frac{|1-e^{\xi_a}+\xi_a|}{2}
 \le\frac{\eta^2}{\lambda_0^2}
       \exp\!\left(\frac{2\eta}{\lambda_0}\right).
 \label{eq:appa-factor-exponential-remainder}
\end{equation}
Adding this bound to Eq.~\eqref{eq:factor-log-probability-bound} gives Eq.~\eqref{eq:factor-probability-bound}. As $\eta\to0$, we have $\lambda_0\to1$, and both remainder bounds are $O(\eta^2)$, which gives Eq.~\eqref{eq:factor-low-noise}.
\end{proof}

\subsection{Syndrome classes and the matrix \texorpdfstring{$A$}{A}}\label{app:learning-matrix}

Choose independent generators $S_1,\ldots,S_r$ of the stabilizer group $\mathcal S$, where $r=n-k$, and let
\[
 \sigma(E)=(\langle S_1,E\rangle,\ldots,\langle S_r,E\rangle),
 \qquad M_u=\prod_{b=1}^{r}S_b^{u_b},\quad u\in\mathbb F_2^r.
\]
Choose the stabilizer phases so that the code space has eigenvalue $+1$. After a physical error $E$ acts on an initial code state, ideal generator measurements give $(-1)^{\sigma(E)_b}$, and multiplying these outcomes gives
\begin{equation}
 Z_u=(-1)^{u\cdot\sigma(E)}=\chi_{M_u}(E),\qquad
 \mathbb E Z_u=\lambda(M_u).
 \label{eq:app-syndrome-parity}
\end{equation}
Therefore, the full syndrome distribution determines all $\lambda(M_u)$. With the syndrome classes of Eq.~\eqref{eq:syndrome-class} and the parameters $t_c$, $\theta_c$, and $q_c$ of Eq.~\eqref{eq:class-parameter}, Eq.~\eqref{eq:global-factor-model} gives
\begin{equation}
 \log\lambda(M_u)=\sum_{c\in\mathcal V}[u\cdot c]_2\,t_c,
 \qquad u\in\mathbb F_2^r.
 \label{eq:app-class-linear-system}
\end{equation}

\begin{lemma}[Identifiability of parameters for syndrome classes with nonzero syndrome {\cite{xiaoSituBenchmarkingFaultTolerant2026,zhengEfficientLearningLogical2026a}}]
\label{lem:app-class-uniqueness}
In the Pauli factor representation~\eqref{eq:global-factor-model}, the full syndrome distribution uniquely determines $t_c$, $\theta_c$, and $q_c$ for every $c\in\mathcal V$.
\end{lemma}
\begin{proof}
Let $m_{\mathrm{cls}}=|\mathcal V|$. The matrix $A_{\rm all}$ of all nonidentity observables has rows indexed by the nonzero $u\in\mathbb F_2^r$ and columns indexed by $c\in\mathcal V$,
\[
 A_{\rm all}[u,c]=[u\cdot c]_2
 =\frac{1-(-1)^{u\cdot c}}2.
\]
In computing $A_{\rm all}^{\mathsf T}A_{\rm all}$, the row $u=0$ may be included, since it is zero and contributes nothing to the sum. By character orthogonality, for nonzero $c,c'\in\mathcal V$ we have
\begin{align}
 (A_{\rm all}^{\mathsf T}A_{\rm all})_{cc'}
 &=\frac14\sum_{u\in\mathbb F_2^r}
 \left(1-(-1)^{u\cdot c}-(-1)^{u\cdot c'}
                   +(-1)^{u\cdot(c+c')}\right)\notag\\
 &=
 \begin{cases}
  2^{r-1},&c=c',\\
  2^{r-2},&c\ne c'.
 \end{cases}
 \label{eq:app-design-gram}
\end{align}
This proves Eq.~\eqref{eq:full-design-gram}. For any nonzero $v\in\mathbb R^{m_{\mathrm{cls}}}$,
\[
 \|A_{\rm all}v\|_2^2
 =2^{r-2}\left(\|v\|_2^2+
             (\boldsymbol1_{m_{\mathrm{cls}}}^{\mathsf T}v)^2\right)>0.
\]
Thus, the matrix has full column rank over the reals, and the syndrome class parameters $t$ are unique. Equation~\eqref{eq:class-parameter} then uniquely determines $\theta_c$ and $q_c$.
\end{proof}

When rows of $A_{\rm all}$ are selected to form $A$, the condition $\operatorname{rank}_{\mathbb R}A=m_{\mathrm{cls}}$ is necessary and sufficient for unique recovery of all syndrome class parameters. If the matrix is rank deficient, there is a $v\ne0$ with $Av=0$, so $t$ and $t+v$ give the same selected log eigenvalues. With full column rank, $A^{\mathsf T}A$ is positive definite and a left inverse exists. Appendix~\ref{app:syndrome-learning} treats the finite-sample stability.

\subsection{Stabilizer cosets and uniqueness}\label{app:logical-uniqueness}

Let $\mathcal C=\mathcal S^\perp$. For the total physical distribution $P(E)$, define the distribution over stabilizer cosets by
\begin{equation}
 \overline P(E\mathcal S)=\sum_{g\in\mathcal S}P(Eg).
 \label{eq:app-coset-distribution}
\end{equation}
Nondegeneracy of the symplectic inner product gives $\mathcal C^\perp=\mathcal S$ and $|\mathcal C|=4^n/|\mathcal S|=|\mathcal P_n/\mathcal S|$. When $Q\in\mathcal C$, the relation $\chi_Q(Eg)=\chi_Q(E)$ holds for every $g\in\mathcal S$, so $\chi_Q$ is a character on the quotient group $\mathcal P_n/\mathcal S$.

\begin{lemma}[Fourier inversion on cosets]
\label{lem:app-coset-fourier}
The eigenvalues on the centralizer and the stabilizer coset distribution satisfy
\begin{align}
 \lambda(Q)
 &=\sum_{E\mathcal S\in\mathcal P_n/\mathcal S}
      \overline P(E\mathcal S)\chi_Q(E),\qquad Q\in\mathcal C,
 \label{eq:app-coset-transform}\\
 \overline P(E\mathcal S)
 &=\frac1{|\mathcal C|}\sum_{Q\in\mathcal C}\lambda(Q)\chi_Q(E).
 \label{eq:app-coset-inverse}
\end{align}
\end{lemma}
\begin{proof}
Grouping the sum for the physical eigenvalues by stabilizer coset gives the first identity. For any $G\in\mathcal P_n$,
\begin{equation}
 \frac1{|\mathcal C|}\sum_{Q\in\mathcal C}\chi_Q(G)
 =\mathbf1_{\{G\in\mathcal S\}}.
 \label{eq:app-coset-orthogonality}
\end{equation}
Indeed, if $G\in\mathcal S$, each character has the value $1$. If $G\notin\mathcal S=\mathcal C^\perp$, the map $Q\mapsto\langle Q,G\rangle$ is a nonzero homomorphism from $\mathcal C$ to $\mathbb F_2$, so exactly half of the elements of $\mathcal C$ anticommute with $G$ and the sum vanishes. Substituting Eq.~\eqref{eq:app-coset-transform} into Eq.~\eqref{eq:app-coset-inverse} and using Eq.~\eqref{eq:app-coset-orthogonality} gives the inversion.
\end{proof}

The following proposition restates the uniqueness results of Refs.~\cite{wagnerLearningLogicalPauli2023a,xiaoSituBenchmarkingFaultTolerant2026,zhengEfficientLearningLogical2026a} in the Pauli factor coordinates used in this paper.

\begin{proposition}[Uniqueness of the logical noise]\label{prop:uniqueness}
In the local Pauli model of Sec.~\ref{sec:background}, suppose the full syndrome is measured and the candidate factors satisfy Eq.~\eqref{eq:uniqueness-condition}. The full syndrome distribution uniquely determines the stabilizer coset distribution $\overline P$, hence the logical distribution $\rho_L(\ell)$ induced by any given Pauli decoder and the logical error rate $p_L$. These logical quantities are preserved when each nonzero syndrome class of Eq.~\eqref{eq:syndrome-class} is represented by one Pauli factor $\mathcal B_{E_c}(q_c)$.
\end{proposition}

\begin{proof}[Proof of Proposition~\ref{prop:uniqueness}]
The reverse implication in Eq.~\eqref{eq:uniqueness-condition} follows from $\mathcal S\subseteq\mathcal C=\ker\sigma$. For each $c\in\mathcal V$, choose a representative $E_c$ of the syndrome class. If $\sigma(P_i)=c$, then $P_iE_c\in\mathcal S$, so $\langle Q,P_i\rangle=\langle Q,E_c\rangle$ for every $Q\in\mathcal C$. If $\sigma(P_i)=0$, setting $b=I$ in Eq.~\eqref{eq:uniqueness-condition} gives $P_i\in\mathcal S$, so the factors in this syndrome class commute with every $Q\in\mathcal C$. Substituting these two relations into Eq.~\eqref{eq:global-factor-model} gives Eq.~\eqref{eq:centralizer-spectrum}. By Lemma~\ref{lem:app-class-uniqueness}, the syndrome distribution determines all $\theta_c$ in Eq.~\eqref{eq:centralizer-spectrum}, and the known candidate set determines the representatives $E_c$ and their commutation relations. Thus, the syndrome statistics determine all eigenvalues on the centralizer, and Lemma~\ref{lem:app-coset-fourier} uniquely determines $\overline P$.

Let $\mathcal D(s)$ be any Pauli recovery with $\sigma(\mathcal D(s))=s$. The residual logical Pauli class is
\begin{equation}
 \ell_{\mathcal D}(E)=\mathcal D(\sigma(E))E\mathcal S\in\mathcal C/\mathcal S.
 \label{eq:app-logical-map}
\end{equation}
If $E'=Eg$ with $g\in\mathcal S$, then $\sigma(E')=\sigma(E)$ and $\ell_{\mathcal D}(E')=\ell_{\mathcal D}(E)$, so the map is constant on each stabilizer coset. The logical distribution and the logical error rate are
\begin{align}
 \rho_L(\ell)
 &=\sum_{E\mathcal S}\overline P(E\mathcal S)
       \mathbf1_{\{\ell_{\mathcal D}(E)=\ell\}},
 \label{eq:app-logical-distribution}\\
 p_L&=1-\rho_L(\mathcal S)
 =\sum_EP(E)F(E),\qquad
 F(E)=\mathbf1_{\{\ell_{\mathcal D}(E)\ne\mathcal S\}},
 \label{eq:app-logical-failure}
\end{align}
and both are uniquely determined by $\overline P$.

It remains to show that the reduced model with one factor for each nonzero syndrome class gives the same logical quantities. With $q_c=(1-\theta_c)/2$, the reduced model and its expansion in Pauli conjugation maps are
\begin{equation}
 \mathcal N_{\rm rep}
 =\mathop{\circ}_{c\in\mathcal V}\mathcal B_{E_c}(q_c)
 =\sum_E\omega_{\rm rep}(E)[E].
 \label{eq:app-representative-model}
\end{equation}
The factor $\mathcal B_{E_c}(q_c)$ has the eigenvalue $\theta_c^{\langle Q,E_c\rangle}$ on $Q$, so $\mathcal N_{\rm rep}$ has the eigenvalues of Eq.~\eqref{eq:centralizer-spectrum} on $\mathcal C$. The coefficients $\omega_{\rm rep}(E)$ may be negative, because $q_c$ can be negative. The proof of Lemma~\ref{lem:app-coset-fourier} does not use the positivity of the coefficients, so the lemma also applies to $\omega_{\rm rep}$. Because $F$ is constant on each stabilizer coset, we obtain
\begin{equation}
 \sum_{g\in\mathcal S}\omega_{\rm rep}(Eg)=\overline P(E\mathcal S),\qquad
 \sum_E\omega_{\rm rep}(E)F(E)=p_L.
 \label{eq:app-representative-failure}
\end{equation}
These relations hold for any choice of representatives, because two representatives $E_c$ and $E'_c$ of the same syndrome class satisfy $E_cE'_c\in\mathcal S$ and thus have the same symplectic inner product with every $Q\in\mathcal C$. As a result, the signed stratified estimator can use the representative factors to compute the logical error rate of the original physical model, with the auxiliary distribution and signs of Eqs.~\eqref{eq:proposal} and \eqref{eq:sign-parity}.
\end{proof}

\subsection[Least-squares inversion and observable selection]{Least-squares inversion and observable selection}\label{app:random-observables}

For the observables selected in Stage~1, let $\widehat y_l=\log\widehat\lambda(M_{u_l})$, where the empirical eigenvalues in Eq.~\eqref{eq:syndrome-eigenvalue} are assumed positive. Under the rank condition $\operatorname{rank}_{\mathbb R}A=m_{\mathrm{cls}}$, the learning equations~\eqref{eq:class-design-matrix} have a unique ordinary least-squares solution for these data~\cite{xiaoSituBenchmarkingFaultTolerant2026,zhengEfficientLearningLogical2026a},
\begin{equation}
	\widehat t=\mathop{\arg\min}_{z\in\mathbb R^{m_{\mathrm{cls}}}}\|Az-\widehat y\|_2^2
	=A^+\widehat y,\qquad
	A^+=(A^{\mathsf T}A)^{-1}A^{\mathsf T}.
	\label{eq:least-squares}
\end{equation}
The class parameters in Eq.~\eqref{eq:class-parameter} are then estimated as
\begin{equation}
	\widehat\theta_c=e^{\widehat t_c},\qquad
	\widehat q_c=\frac{1-e^{\widehat t_c}}2.
	\label{eq:least-squares-factor}
\end{equation}

Full column rank ensures that the solution is unique, but the choice of observables also determines how strongly the inversion amplifies errors in $\widehat y$. To control this amplification, we use the near-isometry property of randomly sampled rows of the character matrix studied by Zheng \emph{et al.}~\cite{zhengEfficientLearningLogical2026a}, and we derive an explicit sufficient number of rows from the matrix Chernoff inequality~\cite{troppUserFriendlyTailBounds2012}.

Fix the label set $\mathcal V\subseteq\mathbb F_2^r\setminus\{0\}$ of the nonzero syndrome classes of Eq.~\eqref{eq:syndrome-class} and let $m_{\mathrm{cls}}=|\mathcal V|\ge1$. The labels are distinct. With rows indexed by all $u\in\mathbb F_2^r$ and columns by $c\in\mathcal V\cup\{0\}$, define
\[
 \Phi_{u,c}=(-1)^{u\cdot c},
\]
and place the constant column $c=0$ last. Character orthogonality gives
\begin{equation}
 \frac{1}{2^r}(\Phi^{\mathsf T}\Phi)_{cc'}
 =\frac{1}{2^r}\sum_{u\in\mathbb F_2^r}(-1)^{u\cdot(c+c')}
 =\mathbf1_{\{c=c'\}},\qquad
 \frac{\Phi^{\mathsf T}\Phi}{2^r}=I_{m_{\mathrm{cls}}+1},
 \label{eq:appc-design-orthogonality}
\end{equation}
where the dot product and $c+c'$ are computed over the binary field, whereas the matrix and its norms are over the reals. Hence, characters of distinct syndromes are orthogonal, and the normalized full matrix preserves vector lengths. Draw $u_1,\ldots,u_{N_{\mathrm{mes}}}$ independently and uniformly from $\mathbb F_2^r$ with replacement, retaining repeated rows with their multiplicities. The selected rows of $\Phi$ form the augmented matrix
\begin{equation}
 A_{lc}=[u_l\cdot c]_2,\qquad
 B=\bigl(\boldsymbol1_{N_{\mathrm{mes}}}\boldsymbol1_{m_{\mathrm{cls}}}^{\mathsf T}-2A
          \mid\boldsymbol1_{N_{\mathrm{mes}}}\bigr).
 \label{eq:observable-augmentation}
\end{equation}
To quantify how closely the selected rows preserve the orthogonality in Eq.~\eqref{eq:appc-design-orthogonality}, we impose the near-isometry condition
\begin{equation}
	\Bigl\|\frac{B^{\mathsf T}B}{N_{\mathrm{mes}}}-I_{m_{\mathrm{cls}}+1}\Bigr\|_2\le\kappa,
	\qquad 0<\kappa<1.
	\label{eq:observable-near-isometry}
\end{equation}
This condition can be checked before collecting any syndrome records. It bounds the singular values of $B$ and hence those of $A$ through Eq.~\eqref{eq:observable-augmentation}.

\begin{proposition}[Stability of observable selection]\label{prop:random-observables}
Let $\mathcal V$ contain $m_{\mathrm{cls}}\ge1$ distinct nonzero syndromes. Given $0<\kappa<1$ and $0<\delta_{\rm d}<1$, draw $N_{\mathrm{mes}}$ observables independently and uniformly with replacement as above. If
\begin{equation}
	N_{\mathrm{mes}}\ge
	\left\lceil\frac{3(m_{\mathrm{cls}}+1)}{\kappa^2}
	\log\frac{2(m_{\mathrm{cls}}+1)}{\delta_{\rm d}}\right\rceil,
	\label{eq:random-observable-count}
\end{equation}
then the near-isometry condition~\eqref{eq:observable-near-isometry} holds with probability at least $1-\delta_{\rm d}$. Under this condition, $A$ has full column rank and
\begin{equation}
 \begin{aligned}
 \operatorname{cond}(B)
 &\le\sqrt{\frac{1+\kappa}{1-\kappa}},\\
 \sigma_{\min}(A)
 &\ge\frac{\sqrt{N_{\mathrm{mes}}(1-\kappa)}}2,\qquad
 \operatorname{cond}(A)
 \le\sqrt{\frac{(m_{\mathrm{cls}}+1)(1+\kappa)}{1-\kappa}},
 \end{aligned}
 \label{eq:observable-spectral-bounds}
\end{equation}
where $\operatorname{cond}$ denotes the condition number.
\end{proposition}

For a given $0<\kappa<1$, Eq.~\eqref{eq:random-observable-count} gives a sufficient row count of order $m_{\mathrm{cls}}\log(m_{\mathrm{cls}}/\delta_{\rm d})$. The lower bound on the smallest singular value is what limits the error amplification of least squares in Eq.~\eqref{eq:random-design-inversion-bound}.

\begin{lemma}[Matrix Chernoff inequality {\cite[Corollary~5.2]{troppUserFriendlyTailBounds2012}}]
\label{lem:matrix-chernoff}
Let $Y_1,\ldots,Y_n$ be independent random real symmetric matrices of order $D$, with $0\preceq Y_i\preceq L I_D$ almost surely and $\sum_i\mathbb E Y_i=\mu I_D$, where $L,\mu>0$. For any $0<\kappa<1$,
\[
\begin{aligned}
 \mathbb P\!\left\{\lambda_{\min}\!\left(\sum_iY_i\right)<(1-\kappa)\mu\right\}
 &\le D\exp\!\left(-\frac{\mu\kappa^2}{2L}\right),\\
 \mathbb P\!\left\{\lambda_{\max}\!\left(\sum_iY_i\right)>(1+\kappa)\mu\right\}
 &\le D\exp\!\left(-\frac{\mu\kappa^2}{3L}\right).
\end{aligned}
\]
\end{lemma}

\begin{proof}[Proof of Proposition~\ref{prop:random-observables}]
Let $\Phi_u$ denote row $u$ of $\Phi$, a row vector of length $m_{\mathrm{cls}}+1$, and set $X_l=\Phi_{u_l}^{\mathsf T}\Phi_{u_l}$. Equation~\eqref{eq:appc-design-orthogonality} and $\|\Phi_u\|_2^2=m_{\mathrm{cls}}+1$ give
\begin{equation}
 \mathbb E X_l=I_{m_{\mathrm{cls}}+1},\qquad
 0\preceq X_l\preceq(m_{\mathrm{cls}}+1)I_{m_{\mathrm{cls}}+1},\qquad
 B^{\mathsf T}B=\sum_{l=1}^{N_{\mathrm{mes}}}X_l.
 \label{eq:appc-design-row-bounds}
\end{equation}
The $X_l$ are independent. Applying Lemma~\ref{lem:matrix-chernoff} to the $N_{\mathrm{mes}}$ matrices $X_l$, with $D=L=m_{\mathrm{cls}}+1$ and $\mu=N_{\mathrm{mes}}$, gives
\begin{align}
 \mathbb P\!\left\{
  \lambda_{\min}(B^{\mathsf T}B)<N_{\mathrm{mes}}(1-\kappa)
 \right\}
 &\le(m_{\mathrm{cls}}+1)\exp\!\left[-\frac{N_{\mathrm{mes}}\kappa^2}{2(m_{\mathrm{cls}}+1)}\right],\notag\\
 \mathbb P\!\left\{
  \lambda_{\max}(B^{\mathsf T}B)>N_{\mathrm{mes}}(1+\kappa)
 \right\}
 &\le(m_{\mathrm{cls}}+1)\exp\!\left[-\frac{N_{\mathrm{mes}}\kappa^2}{3(m_{\mathrm{cls}}+1)}\right].
 \label{eq:appc-design-chernoff}
\end{align}
Combining the two failure events gives
\begin{equation}
 \mathbb P\!\left\{
  \left\|\frac{B^{\mathsf T}B}{N_{\mathrm{mes}}}-I_{m_{\mathrm{cls}}+1}\right\|_2>\kappa
 \right\}
 \le2(m_{\mathrm{cls}}+1)\exp\!\left[-\frac{N_{\mathrm{mes}}\kappa^2}{3(m_{\mathrm{cls}}+1)}\right].
 \label{eq:appc-design-gram-tail}
\end{equation}
For a given $0<\delta_{\rm d}<1$, the right-hand side is at most $\delta_{\rm d}$ whenever $N_{\mathrm{mes}}$ satisfies Eq.~\eqref{eq:random-observable-count}. On the success event, which has probability at least $1-\delta_{\rm d}$,
\[
 N_{\mathrm{mes}}(1-\kappa)I_{m_{\mathrm{cls}}+1}
 \preceq B^{\mathsf T}B
 \preceq N_{\mathrm{mes}}(1+\kappa)I_{m_{\mathrm{cls}}+1},
\]
which is Eq.~\eqref{eq:observable-near-isometry} and implies $\operatorname{cond}(B)\le\sqrt{(1+\kappa)/(1-\kappa)}$. To bound the singular values of $A$, define for any $z\in\mathbb R^{m_{\mathrm{cls}}}$
\begin{equation}
 v(z)=\begin{pmatrix}-z\\\boldsymbol1_{m_{\mathrm{cls}}}^{\mathsf T}z\end{pmatrix},
 \qquad Bv(z)=2Az,\qquad
 \|v(z)\|_2^2=z^{\mathsf T}Sz,
 \qquad S=I_{m_{\mathrm{cls}}}+\boldsymbol1_{m_{\mathrm{cls}}}\boldsymbol1_{m_{\mathrm{cls}}}^{\mathsf T}.
 \label{eq:appc-design-lift}
\end{equation}
Substituting $v(z)$ into the near-isometry condition gives
\begin{equation}
 \frac{N_{\mathrm{mes}}}4(1-\kappa)S
 \preceq A^{\mathsf T}A
 \preceq\frac{N_{\mathrm{mes}}}4(1+\kappa)S.
 \label{eq:appc-design-a-gram}
\end{equation}
Since $I_{m_{\mathrm{cls}}}\preceq S\preceq(m_{\mathrm{cls}}+1)I_{m_{\mathrm{cls}}}$, we obtain
\begin{equation}
 \sigma_{\min}(A)\ge\frac{\sqrt{N_{\mathrm{mes}}(1-\kappa)}}2,
 \qquad
 \sigma_{\max}(A)\le\frac{\sqrt{N_{\mathrm{mes}}(1+\kappa)(m_{\mathrm{cls}}+1)}}2.
 \label{eq:appc-design-a-spectrum}
\end{equation}
Thus $A$ has full column rank, and
\[
 \operatorname{cond}(A)
 \le\sqrt{\frac{(m_{\mathrm{cls}}+1)(1+\kappa)}{1-\kappa}},
\]
which gives Eq.~\eqref{eq:observable-spectral-bounds}.
\end{proof}

We now apply these spectral bounds to the ordinary least-squares estimator in Eq.~\eqref{eq:least-squares}. Let $y=At$ be the true data and $\widehat y$ the observed log data. Under the near-isometry condition, $A^+A=I_{m_{\mathrm{cls}}}$, so
\begin{equation}
 \widehat t-t=A^+(\widehat y-y),\qquad
 \|\widehat t-t\|_2
 \le\frac{2\|\widehat y-y\|_2}{\sqrt{N_{\mathrm{mes}}(1-\kappa)}}
 \le\frac{2}{\sqrt{1-\kappa}}\|\widehat y-y\|_\infty,
 \label{eq:appc-design-ols-stability}
\end{equation}
where we used $\|A^+\|_2=1/\sigma_{\min}(A)$ and $\|\widehat y-y\|_2\le\sqrt{N_{\mathrm{mes}}}\|\widehat y-y\|_\infty$. Applying the Cauchy--Schwarz inequality to each row of the pseudoinverse also gives
\begin{equation}
 C_{\rm inv}=\|A^+\|_{\infty\to\infty}
 =\max_c\sum_{l=1}^{N_{\mathrm{mes}}}|(A^+)_{cl}|
 \le\sqrt{N_{\mathrm{mes}}}\|A^+\|_2
 \le\frac2{\sqrt{1-\kappa}}.
 \label{eq:appc-design-infinity-constant}
\end{equation}
Combining this with $\|\widehat t-t\|_\infty\le C_{\rm inv}\|\widehat y-y\|_\infty$ gives
\begin{equation}
	\|\widehat t-t\|_\infty
	\le\frac2{\sqrt{1-\kappa}}\|\widehat y-y\|_\infty.
	\label{eq:random-design-inversion-bound}
\end{equation}
Thus, the distortion $\kappa$ controls how strongly $A^+$ amplifies errors in the log data. Because the error bound holds for a given $A$ and any error vector, it applies to correlated statistics computed from the same syndrome records.

In Algorithm~\ref{alg:method}, each $u_l$ is generated from $r$ independent uniform bits, and the matrix entries follow from Eq.~\eqref{eq:class-design-matrix}. The near-isometry condition is checked after sampling, and the rows are redrawn if the target $\kappa$ is missed. The number $N_{\mathrm{mes}}$ of observables sets the number of rows of $A$, whereas the number $N_{\mathrm{syn}}$ of independent syndrome records sets the accuracy of the statistics for those rows. Appendix~\ref{app:syndrome-learning} uses the stability bound~\eqref{eq:random-design-inversion-bound} to determine how many records are needed for a given accuracy of the coefficients in Eq.~\eqref{eq:least-squares-factor}.

\subsection{Finite-sample inversion}
\label{app:syndrome-learning}

This subsection restates and proves the syndrome record-count bound that is quoted in Sec.~\ref{sec:quantum-sampling}. The error analysis follows Zheng \emph{et al.}~\cite{zhengEfficientLearningLogical2026a} and tracks the statistical error of the empirical eigenvalues through the logarithm, the least-squares solution, and the inverse factor transform. The local noise bound controls both the fluctuations of the parity measurements and the amplification by the logarithm, so that the required syndrome record count is known before any data are collected.

\subsubsection{Setup and statement}\label{app:learning-statement}

Fix the observables $M_{u_l}$, $l=1,\ldots,N_{\mathrm{mes}}$, selected before data collection, and their matrix $A$, and suppose the total error rates of the local noise sources in Eq.~\eqref{eq:local-noise} satisfy a known uniform bound $\eta_j\le\eta<1/2$. The syndrome class parameters $t_c$ and $q_c$ are those of the main text. On the noiseless code state, the observable $M_{u_l}$ gives the outcome $+1$. Let $\phi_l$ be the probability of the outcome $-1$ after the noise has acted. The eigenvalue $\lambda_l=\lambda(M_{u_l})$ is the expectation value of the noisy observable, that is, the difference between the probabilities of $+1$ and $-1$. Thus
\begin{equation}
 \phi_l
 =\frac{1-\lambda_l}{2},\qquad
 \widehat\phi_l
 =\frac{1-\widehat\lambda_l}{2},
 \label{eq:learning-parity-spectrum}
\end{equation}
where $\widehat\phi_l$ is the observed frequency of the outcome $-1$ among the $N_{\mathrm{syn}}$ syndrome records. This binomial count is used to bound the statistical error of the eigenvalue.

To control the error in the logarithm, we use a common lower bound on the eigenvalues of all selected observables. For each observable we count the noise sources that overlap its support. The largest such count is
\begin{equation}
 J_{\mathrm{obs}}:=\max_{1\le l\le N_{\mathrm{mes}}}
 \bigl|\{j:M_{u_l}|_{\gamma_j}\ne I\}\bigr|\le J.
 \label{eq:learning-active-sources}
\end{equation}
Each overlapping source contributes a local eigenvalue of at least $1-2\eta$, and every other source contributes $1$. Equation~\eqref{eq:lambda-product} therefore gives, for all $l$,
\begin{equation}
 \lambda_l\ge\lambda^-:=(1-2\eta)^{J_{\mathrm{obs}}}>0,
 \qquad
 0\le\phi_l\le\phi:=\frac{1-\lambda^-}{2}.
 \label{eq:learning-spectrum-bounds}
\end{equation}
Let $L$ be the maximum number of local factors merged into a single nonzero syndrome class. The precise definition of $L$ is given in Eq.~\eqref{eq:beta-structure}. Proposition~\ref{prop:beta-bound} bounds $1-2q_c$ by $\beta=(1-2\eta)^{-L}$ for every such class. For a target coefficient accuracy $\varepsilon_q>0$, set the log tolerance and the parity tolerance to
\begin{equation}
 \rho_q=\frac{\sqrt{1-\kappa}}2
          \log\!\left(1+\frac{2\varepsilon_q}{\beta}\right),
 \qquad
 \psi=\frac{\lambda^-}{2}(1-e^{-\rho_q}).
 \label{eq:learning-parameter-tolerance}
\end{equation}

\begin{proposition}[Finite-sample inversion]\label{prop:parameter-inversion}
Suppose the preselected matrix $B$ satisfies the near-isometry condition~\eqref{eq:observable-near-isometry}. Given $0<\delta_{\rm s}<1$, if the number of independent syndrome records satisfies
\begin{equation}
 N_{\mathrm{syn}}\ge N_{\mathrm{syn}}^{\mathrm{Bern}}(\varepsilon_q):=
 \left\lceil
 \frac{2(\phi+\psi/3)}{\psi^2}
       \log\frac{2N_{\mathrm{mes}}}{\delta_{\rm s}}
 \right\rceil,
 \label{eq:learning-bernstein-count}
\end{equation}
then with probability at least $1-\delta_{\rm s}$ all empirical eigenvalues are positive, the least-squares solution of Eq.~\eqref{eq:least-squares} is unique, $\widehat q_c<1/2$, and
\begin{equation}
 \|\widehat t-t\|_\infty
 \le\frac{2\rho_q}{\sqrt{1-\kappa}},
 \qquad
 \|\widehat q-q\|_\infty\le\varepsilon_q.
 \label{eq:learning-finite-sample-inversion}
\end{equation}
\end{proposition}

The proof of Proposition~\ref{prop:parameter-inversion} is given in Appendix~\ref{app:learning-proof}. The bound $\phi$ controls the statistical fluctuations, and $\lambda^-$ limits the amplification of errors by the logarithm. Both bounds apply to all selected observables, so a single tolerance $\psi$ suffices. All observables use the same $N_{\mathrm{syn}}$ syndrome records. If the observables are drawn as in Proposition~\ref{prop:random-observables}, the proposition applies conditional on every observable set that satisfies the near-isometry condition, with a syndrome record count chosen for that set before data collection. Including the failure probability $\delta_{\rm d}$ of the selection, both the selection and the inversion meet their targets with probability at least $1-\delta_{\rm d}-\delta_{\rm s}$.

\subsubsection{Eigenvalue lower bound and scaling of the syndrome record count}\label{app:learning-spectrum}

By Eq.~\eqref{eq:learning-spectrum-bounds} and Bernoulli's inequality, $\phi_l\le\phi\le J_{\mathrm{obs}}\eta\le J\eta$. Using $-\log(1-2\eta)\le 2\eta/(1-2\eta)$ gives
\begin{equation}
 \lambda^-\ge\exp\!\left(-\frac{2J_{\mathrm{obs}}\eta}{1-2\eta}\right),
 \qquad
 \beta\le\exp\!\left(\frac{2L\eta}{1-2\eta}\right).
 \label{eq:learning-spectrum-scale}
\end{equation}
Each source in Sec.~\ref{sec:background-noise} acts on at most $r_{\max}$ qubits and contributes at most $4^{r_{\max}}-1$ local factors, so $L\le(4^{r_{\max}}-1)J$.

We compare the number $m_{\mathrm{phy}}$ of merged physical factors with the number $m_{\mathrm{cls}}$ of nonzero syndrome classes. Under condition~\eqref{eq:uniqueness-condition}, including stabilizer elements among the candidates does not change the nonzero syndrome classes. The normal form of graph states under local Clifford operations~\cite{vandennestGraphicalDescriptionAction2004} then allows candidate Pauli operators with distinct nonzero syndromes to be selected for all nonempty actual supports. Each such support is the exact support of at most $3^{\max_j r_j}$ candidate Pauli operators, so
\[
 m_{\mathrm{phy}}\le 3^{\max_j r_j}m_{\mathrm{cls}}.
\]
For supports of size one or two, $m_{\mathrm{phy}}\le 9m_{\mathrm{cls}}$.

Thus, if $J\eta=O(1)$ and $\eta$ stays bounded away from $1/2$, Eq.~\eqref{eq:learning-spectrum-scale} bounds $\lambda^-$ away from zero and $\beta$ from above. For fixed $\kappa$ and $0<\varepsilon_q\le1$, Eq.~\eqref{eq:learning-parameter-tolerance} gives $\rho_q=\Theta(\varepsilon_q)$ and $\psi=\Theta(\varepsilon_q)$ with constants independent of $m_{\mathrm{cls}}$. Using $0\le\phi\le1/2$, we find
\[
 \frac{\phi+\psi/3}{\psi^2}
 =O(\varepsilon_q^{-2}+\varepsilon_q^{-1})
 =O(\varepsilon_q^{-2}),
\]
and substitution into Eq.~\eqref{eq:learning-bernstein-count} yields Eq.~\eqref{eq:learning-size-count}.

Three consequences follow. At a given absolute coefficient accuracy, the required syndrome record count depends only logarithmically on the number $N_{\mathrm{mes}}$ of observables. At a given confidence level, Proposition~\ref{prop:random-observables} allows $N_{\mathrm{mes}}=O(m_{\mathrm{cls}}\log m_{\mathrm{cls}})$, so $\log N_{\mathrm{mes}}=O(\log m_{\mathrm{cls}})$ and the syndrome record count is $O(\log m_{\mathrm{cls}})$. If, in addition, $\varepsilon_q=\Theta(m_{\mathrm{cls}}^{-1})$ is required, a sufficient count is $O(m_{\mathrm{cls}}^2\log(2N_{\mathrm{mes}}/\delta_{\rm s}))$. Therefore, the scaling of the syndrome record count depends on the coefficient accuracy that is required, a point taken up in Sec.~\ref{sec:quantum-sampling}.

\subsubsection{Bound on the inverse factor transform}\label{app:beta-bound}

A local factor is indexed by its source $j$ and its Pauli operator $a$. The maximum number of local factors in a nonzero syndrome class is
\begin{equation}
 L:=\max_{c\in\mathcal V}
       \bigl|\{(j,a):a\in\mathcal P(\gamma_j),\ \sigma(a)=c\}\bigr|.
 \label{eq:beta-structure}
\end{equation}
A single source can contribute several factors to the same class. Factors from different sources are counted separately even when they have the same Pauli operator.

\begin{proposition}[Bound on the inverse factor transform]\label{prop:beta-bound}
In the local noise model above, the parameter of each syndrome class with nonzero syndrome satisfies
\begin{equation}
 0<1-2q_c\le{\beta=(1-2\eta)^{-L}}.
 \label{eq:beta-eta-bound}
\end{equation}
\end{proposition}

\begin{proof}[Proof of Proposition~\ref{prop:beta-bound}]
For each local factor $(j,a)$, Eq.~\eqref{eq:appa-local-log-range} and $\eta_j\le\eta$ give
\begin{equation}
 \xi_{j,a}=\log(1-2q_{j,a})
 \le-\left(1-\frac{2}{4^{r_j}}\right)\log(1-2\eta_j)
 \le-\log(1-2\eta).
 \label{eq:appc-beta-local}
\end{equation}
Merging first by physical Pauli operator and then by syndrome class adds the local log parameters, as Eqs.~\eqref{eq:merge} and~\eqref{eq:class-parameter} show. Thus for each $c\in\mathcal V$,
\begin{equation}
 t_c=\sum_{(j,a):\,\sigma(a)=c}\xi_{j,a}
 \le -L\log(1-2\eta),
 \label{eq:appc-source-class-inverse}
\end{equation}
since the sum has at most $L$ terms. Exponentiating yields
\begin{equation}
 0<1-2q_c=e^{t_c}\le(1-2\eta)^{-L}=\beta.
 \label{eq:appc-beta-class}
 \qedhere
\end{equation}
\end{proof}

For a code and noise source structure held constant, $\beta=1+2L\eta+O(\eta^2)$.

\subsubsection{Proof of the finite-sample inversion}\label{app:learning-proof}

\begin{proof}[Proof of Proposition~\ref{prop:parameter-inversion}]
The near-isometry condition gives full column rank of $A$. We bound the errors from the syndrome statistics, the logarithm, least squares, and the inverse factor transform in this order, all on one success event.

We first bound the statistical error of the empirical parities. For a given observable, let
\[
 Z_l^{(v)}=\mathbf1_{\{u_l\cdot s^{(v)}=1\}},
 \qquad
 \widehat\phi_l
 =\frac1{N_{\mathrm{syn}}}\sum_v Z_l^{(v)}.
\]
These variables are independent across the syndrome records $v$ and have the Bernoulli parameter $\phi_l$. Bernstein's inequality~\cite[Theorem~1.4]{troppUserFriendlyTailBounds2012}, applied to positive and negative deviations, gives the two-sided bound
\begin{equation}
 \mathbb P\bigl\{|\widehat\phi_l-\phi_l|>\psi\bigr\}
 \le2\exp\!\left[-\frac{N_{\mathrm{syn}}\psi^2}
                         {2(\phi_l+\psi/3)}\right].
 \label{eq:learning-bernoulli-bernstein}
\end{equation}
When $\phi_l=0$, the estimate is always zero and the bound still holds. Since $\phi_l\le\phi$ for every $l$, replacing $\phi_l$ by $\phi$ in Eq.~\eqref{eq:learning-bernoulli-bernstein} gives a common upper bound. Thus, Eq.~\eqref{eq:learning-bernstein-count} bounds the failure probability of each row by $\delta_{\rm s}/N_{\mathrm{mes}}$, and a union bound gives, with probability at least $1-\delta_{\rm s}$,
\[
 |\widehat\phi_l-\phi_l|\le{\psi}
 \quad\text{for all }l.
\]
The rows share the same syndrome records, but the union bound does not require their estimates to be independent.

On this event, $\lambda_l\ge\lambda^->0$ and the choice of $\psi$ in Eq.~\eqref{eq:learning-parameter-tolerance} give
\begin{equation}
 \frac{|\widehat\lambda_l-\lambda_l|}{\lambda_l}
 \le\frac{2\psi}{\lambda_l}
 \le\frac{2\psi}{\lambda^-}
 =1-e^{-\rho_q}<1.
 \label{eq:learning-rowwise-log-control}
\end{equation}
Thus $\widehat\lambda_l>0$, and
\[
 e^{-\rho_q}
 \le\frac{\widehat\lambda_l}{\lambda_l}
 \le2-e^{-\rho_q}\le e^{\rho_q}.
\]
Taking logarithms gives
\begin{equation}
 \|\widehat y-y\|_\infty\le\rho_q.
 \label{eq:learning-log-stability}
\end{equation}

The least-squares step transfers this bound to the syndrome class parameters. From $y=At$, $\widehat t=A^+\widehat y$, and $A^+A=I_{m_{\mathrm{cls}}}$,
\[
 \widehat t-t=A^+(\widehat y-y).
\]
The least-squares solution is unique, and Eq.~\eqref{eq:random-design-inversion-bound} gives the error bound
\begin{equation}
 \|\widehat t-t\|_\infty
 \le\frac{2}{\sqrt{1-\kappa}}\|\widehat y-y\|_\infty
 \le\frac{2\rho_q}{\sqrt{1-\kappa}}.
 \label{eq:learning-linear-error}
\end{equation}

Finally, the inverse factor transform converts the parameter error into a coefficient error. Let $\widehat q_c=(1-e^{\widehat t_c})/2$. Proposition~\ref{prop:beta-bound} gives
\begin{equation}
 \begin{aligned}
 |\widehat q_c-q_c|
 &=\frac{1-2q_c}{2}|e^{\widehat t_c-t_c}-1|\\
 &\le\frac{\beta}{2}
       \left(e^{|\widehat t_c-t_c|}-1\right).
 \end{aligned}
 \label{eq:learning-signed-inverse}
\end{equation}
Substituting Eqs.~\eqref{eq:learning-linear-error} and \eqref{eq:learning-parameter-tolerance} gives
\begin{equation}
 \|\widehat q-q\|_\infty
 \le\frac{\beta}{2}
      \left[\exp\!\left(\frac{2\rho_q}{\sqrt{1-\kappa}}\right)-1\right]
 =\varepsilon_q.
 \label{eq:learning-parameter-error}
\end{equation}
The value $\widehat t_c$ is finite and real, so $\widehat q_c<1/2$. All four bounds hold on the same success event, which proves the proposition.
\end{proof}

\section{Proofs and error bounds for error-stratified sampling}\label{app:stratification}

This appendix verifies the three facts stated at the end of Sec.~\ref{sec:method-backward} and proves Proposition~\ref{prop:cutoff}, the bound on the truncation error used in Sec.~\ref{sec:estimator-bounds}. Unless stated otherwise, the factor coefficients are known, and the Pauli representatives, the decoder, and the failure event are held constant. All Pauli products are taken modulo overall phase.

\subsection{Signed representation and stratified identity}\label{app:signed}

We first verify the factorization in Eq.~\eqref{eq:signed-path} factor by factor. Since $q_i<1/2$, we have $1-q_i>0$ and $g_i=1-q_i+|q_i|$. A skipped factor contributes $1-q_i$ to $\omega(\boldsymbol a)$ and $g_i(1-\widetilde q_i)=1-q_i$ to the right-hand side. A selected factor contributes $q_i$ to $\omega(\boldsymbol a)$ and $(-1)^{b_i}g_i\widetilde q_i=(-1)^{b_i}|q_i|=q_i$ to the right-hand side. Taking the product over $i$ gives Eq.~\eqref{eq:signed-path}, including factors with $q_i=0$. Summing the absolute values of both sides over all selections gives $\Gamma=\sum_{\boldsymbol a}|\omega(\boldsymbol a)|$. Substituting Eq.~\eqref{eq:signed-path} into Eq.~\eqref{eq:selection-sum} gives
\begin{equation}
 p_L=\Gamma\widetilde{\mathbb E}
       \left[(-1)^{R(\boldsymbol A)} F(E(\boldsymbol A))\right].
 \label{eq:appb-signed-expectation}
\end{equation}
By the weight bound $\wt(E(\boldsymbol A))\le U(\boldsymbol A)$ and the correction radius of the decoder in Eq.~\eqref{eq:correction-radius}, every selection with $U\le t_{\rm ec}$ has $F(E(\boldsymbol A))=0$ for either value of $R$. Within each stratum, $(-1)^R=(-1)^r$ is constant. Applying the law of total expectation over the strata to Eq.~\eqref{eq:appb-signed-expectation} and omitting the zero-failure region gives the stratified identity~\eqref{eq:stratified-identity}, which is the first fact.

\subsection{Dynamic programming and conditional sampling}\label{app:dp}

The recursion~\eqref{eq:dp} follows by splitting the event $\{(K^{(i)},U^{(i)},R^{(i)})=(k,u,r)\}$ according to $A_i=0,1$, since $A_i$ is independent of the preceding $i-1$ selections. By induction the entries are nonnegative. Summing Eq.~\eqref{eq:dp} over all states and shifting the indices in the second term gives
\begin{equation}
 \sum_{k,u,r}D_i(k,u,r)
 =\bigl[(1-\widetilde q_i)+\widetilde q_i\bigr]
   \sum_{k,u,r}D_{i-1}(k,u,r)=1,
 \label{eq:appb-dp-normalization}
\end{equation}
so the final table gives the stratum probabilities $\pi_z=D_{m}(z)$. For each $k\le K_{\max}$, the recursion uses only entries of the preceding table with factor count $k$ or $k-1$. Induction from $D_0$ then shows that omitting the states with $k>K_{\max}$ leaves every stored entry unchanged, and the final table gives $B_{\rm tr}$ exactly. This is the second fact.

For the third fact, take a final state $z$ with $D_{m}(z)>0$. By Eq.~\eqref{eq:dp}, the numerators of Eqs.~\eqref{eq:backward} and \eqref{eq:backward-skip} sum to $D_i(k,u,r)$, so both step probabilities lie in $[0,1]$, and a step with positive probability reaches only a state with $D_{i-1}>0$. In each backward step the count stays the same or decreases by one, so the stored tables suffice under truncation as well. For a selection $\boldsymbol a$ with $Z(\boldsymbol a)=z$, let $z_i$ be its partial label after the first $i$ factors. Multiplying the step probabilities along the backward pass cancels the intermediate entries $D_i$, and since $D_0(z_0)=1$,
\begin{equation}
 \prod_{i=1}^{m}
 \frac{\widetilde q_i^{a_i}(1-\widetilde q_i)^{1-a_i}D_{i-1}(z_{i-1})}
      {D_i(z_i)}
 =\frac{1}{\pi_z}\prod_{i=1}^{m}\widetilde q_i^{a_i}(1-\widetilde q_i)^{1-a_i}.
 \label{eq:appb-telescoping}
\end{equation}
The backward pass terminates at $z_0=(0,0,0)$ and visits only selections of positive probability. By Eq.~\eqref{eq:appb-telescoping}, backward sampling gives the conditional law~\eqref{eq:conditional-configuration-law}.

\subsection{Truncation bound and cutoff}\label{app:cutoff}

This subsection proves the Bernstein bound on the truncation error and derives the cutoff of Eq.~\eqref{eq:cutoff-bernstein-explicit}. Under the auxiliary distribution, $K=\sum_iA_i$ is a sum of independent Bernoulli variables with mean $\mu_K=\sum_i\widetilde q_i$, and its upper tail is controlled by Bernstein's inequality.

\begin{proposition}[Bernstein truncation bound]\label{prop:cutoff}
For any $t>0$,
\begin{equation}
 \Gamma\widetilde{\mathbb P}(K\ge\mu_K+t)
 \le\Gamma\exp\!\left[-\frac{t^2}{2(\mu_K+t/3)}\right].
 \label{eq:cutoff-bernstein}
\end{equation}
If $\mu_K=0$, the choice $K_{\max}=0$ eliminates the truncation error.
\end{proposition}

\begin{proof}[Proof of Proposition~\ref{prop:cutoff} and of the cutoff rule]
When $\mu_K=0$, all selection probabilities vanish and $K=0$ almost surely, which proves the last statement. Now suppose $\mu_K>0$. For $0<u<3$, the centered exponential moment satisfies
\begin{align}
 \log\widetilde{\mathbb E}e^{u(K-\mu_K)}
 &=\sum_i\{\log[1+\widetilde q_i(e^u-1)]-u\widetilde q_i\}\notag\\
 &\le\mu_K(e^u-1-u)
 \le\frac{\mu_Ku^2}{2(1-u/3)}.
 \label{eq:appb-tail-mgf}
\end{align}
The first inequality uses $\log(1+x)\le x$, and the second follows from the exponential series and $j!\ge2\cdot3^{j-2}$ for $j\ge2$. For $t>0$, Markov's inequality converts this moment bound into a tail bound. Taking $u=t/(\mu_K+t/3)\in(0,3)$ gives
\begin{equation}
 \widetilde{\mathbb P}(K-\mu_K\ge t)
 \le\exp\!\left[-\frac{t^2}{2(\mu_K+t/3)}\right],
 \label{eq:appb-bernstein-tail}
\end{equation}
and multiplying by $\Gamma$ gives Eq.~\eqref{eq:cutoff-bernstein}.

We next convert the tail bound into an integer cutoff. Set $H=\log(\Gamma/\varepsilon_{\rm tr})$, which is positive because $\Gamma\ge1$ and $\varepsilon_{\rm tr}<1$. By Eq.~\eqref{eq:cutoff-bernstein}, a sufficient condition for $\Gamma\widetilde{\mathbb P}(K\ge\mu_K+t)\le\varepsilon_{\rm tr}$ is $t^2\ge2H(\mu_K+t/3)$. Solving this quadratic inequality gives
\begin{equation}
 t\ge\frac H3+\sqrt{2\mu_KH+\frac{H^2}{9}}.
 \label{eq:appb-bernstein-threshold}
\end{equation}
Rounding the real threshold $\mu_K+t$ up can only shrink the omitted event. Since all selections with $K\le K_{\max}$ are stored, the first omitted integer is $K_{\max}+1$, and subtracting $1$ after rounding gives Eq.~\eqref{eq:cutoff-bernstein-explicit}. If the result exceeds $m$, taking $K_{\max}=m$ keeps all selections, and the truncation error is zero.
\end{proof}

The mean $\mu_K$ stays bounded when $J\eta$ remains bounded. Suppose $\eta_j\le\eta<1/2$ and write $b_\eta=-\log(1-2\eta)$. Each factor satisfies $\widetilde q_i=(1-e^{-|x_i|})/2\le|x_i|/2$ with $x_i=\log(1-2q_i)$, and $x_i$ is the sum of the local log parameters $\xi_{j,a}$ merged into factor $i$. By Eq.~\eqref{eq:appa-local-log-range}, every local log parameter satisfies $|\xi_{j,a}|\le b_\eta$, so
\begin{equation}
 \mu_K\le\frac{b_\eta}{2}m_{\mathrm{tag}}\le\frac{\eta}{1-2\eta}m_{\mathrm{tag}},
 \qquad m_{\mathrm{tag}}=\sum_j(4^{|\gamma_j|}-1),
 \label{eq:appb-local-q-bound}
\end{equation}
where $m_{\mathrm{tag}}$ is the number of local factors before merging. If the support sizes are uniformly bounded, then $m_{\mathrm{tag}}=O(J)$, so $J\eta=O(1)$ and $\eta$ bounded away from $1/2$ give $\mu_K=O(1)$. Under the same conditions Eq.~\eqref{eq:gamma-bound} gives $\Gamma=O(1)$. For a tolerance $\varepsilon_{\rm tr}$ independent of the number of factors, Eq.~\eqref{eq:cutoff-bernstein-explicit} then gives $K_{\max}=O(1)$, so the size of each table in the forward pass does not grow with the number of factors.

\section{Estimator accuracy and sample complexity}\label{app:learning}

This appendix contains the supporting results for Sec.~\ref{sec:theory}. Appendix~\ref{app:estimator-accuracy} proves the results on the estimator in Sec.~\ref{sec:estimator-bounds}, and Appendices~\ref{app:efficiency} and \ref{app:quantum-sampling} prove Theorems~\ref{thm:efficiency} and \ref{thm:records}.

We first show that the bounds on the physical error probabilities in Eq.~\eqref{eq:comparable-physical} imply the bounds on the factor coefficients in Eq.~\eqref{eq:comparable-positive}, which the low-noise analysis uses.

\begin{lemma}[Factor coefficients from physical error probabilities]
\label{lem:physical-to-factor}
Suppose that the physical error probabilities satisfy Eq.~\eqref{eq:comparable-physical}. Let $r_{\max}=\max_jr_j$ and $b=4^{r_{\max}}-1$, so that $\eta_j\le b\tau$ for every noise source. Let $L$ be defined by Eq.~\eqref{eq:beta-structure}. If
\begin{equation}
	0<\tau\le\tau_0\le\frac12\min\left\{\frac{\alpha_-}{2b(b+\alpha_-)},\,\frac{1}{3L}\right\},
	\label{eq:physical-noise-threshold}
\end{equation}
then every resulting factor coefficient satisfies
\begin{equation}
	\frac{\alpha_-}{4}\tau\le q_i\le\frac{3L}{2}\tau<\frac12.
	\label{eq:physical-factor-comparison}
\end{equation}
\end{lemma}

\begin{proof}
For each local factor, Eq.~\eqref{eq:factor-log-probability-bound} of Theorem~\ref{thm:factor-bounds} gives
\begin{align}
	\left|-\frac{\xi_{j,a}}{2}-p_j(a)\right|
	&\le\frac{\eta_j^2}{1-2\eta_j}
	\le\frac{b^2\tau^2}{1-2b\tau}
	\notag\\
	&\le\frac{\alpha_-\tau}{2}
	\le\frac{p_j(a)}{2},
\end{align}
where the third inequality follows from Eq.~\eqref{eq:physical-noise-threshold}. Consequently,
\begin{equation}
	\frac{\alpha_-\tau}{2}
	\le-\frac{\xi_{j,a}}{2}
	\le\frac{3\tau}{2}.
\end{equation}
Let $C_i$ be the set of local factors merged into factor $i$. By Eqs.~\eqref{eq:merge} and~\eqref{eq:class-parameter}, the corresponding log parameter is the sum of the local log parameters. Writing
\[
	u_i=-\frac12\sum_{(j,a)\in C_i}\xi_{j,a},
\]
we have
\[
	\frac{\alpha_-\tau}{2}
	\le u_i\le\frac{3L\tau}{2},
	\qquad
	q_i=\frac{1-e^{-2u_i}}{2}.
\]
Since $\alpha_-\tau<p_j(a)\le\eta_j<1/2$, we have $\alpha_-\tau\le1$. Using $1-e^{-x}\le x$ for $x\ge0$ and $1-e^{-x}\ge x/2$ for $0\le x\le1$ gives
\[
	\frac{\alpha_-\tau}{4}
	\le\frac{1-e^{-\alpha_-\tau}}{2}
	\le q_i
	\le u_i
	\le\frac{3L\tau}{2},
\]
and the upper bound is at most $1/4$ by the choice of $\tau_0$. We will also use
\[
 \sum_i q_i\le\sum_i u_i\le \tfrac32 b J\tau,
\]
since the sets $C_i$ are disjoint and each source supplies at most $4^{r_{\max}}-1$ local factors.
\end{proof}

\subsection{Accuracy of the estimator}\label{app:estimator-accuracy}

This subsection proves the results of Sec.~\ref{sec:estimator-bounds} in the order in which they appear there, namely the finite-sample accuracy of Proposition~\ref{prop:error}, the optimal allocation, and the bound on the sign overhead in Eq.~\eqref{eq:gamma-bound}.

\subsubsection{Finite-sample error}\label{app:sampling-error}

\begin{proof}[Proof of Proposition~\ref{prop:error}]
Let $Y_{z,j}$ be the failure indicators of the $N_z$ conditional samples drawn from stratum $z\in\mathcal Z_{\rm s}$. They are independent within and across strata, and $Y_{z,j}\sim\operatorname{Bernoulli}(h_z)$, so each $\widehat h_z$ in Eq.~\eqref{eq:estimator} is unbiased and has variance $h_z(1-h_z)/N_z$. The estimator $\widehat p_L$ is a linear combination of the $\widehat h_z$ with known coefficients $\Gamma(-1)^r\pi_z$, which gives Eqs.~\eqref{eq:unbiased-retained} and \eqref{eq:variance}. The signs disappear from the variance because the coefficients of independent terms enter squared. Each sample contributes $X_{z,j}=\Gamma(-1)^r\pi_zY_{z,j}/N_z$ to $\widehat p_L$, and for either value of $r$ the range of $X_{z,j}$ has length $\Gamma\pi_z/N_z$. Therefore, Hoeffding's inequality gives, for any $t>0$,
\begin{equation}
 \mathbb P\bigl(|\widehat p_L-\mathbb E[\widehat p_L]|\geq t\bigr)
 \leq2\exp\left(
 -\frac{2t^2}{\Gamma^2\sum_{z\in\mathcal Z_{\rm s}}\pi_z^2/N_z}\right).
 \label{eq:appb-hoeffding-tail}
\end{equation}
Setting the right-hand side to $\delta_{\rm MC}$ gives the statistical bound $B_{\rm MC}$ of Eq.~\eqref{eq:confidence}. If $\mathcal Z_{\rm s}$ is empty, the estimator and its mean are both zero, and we take $B_{\rm MC}=0$. Now let $\mathcal Z_{\rm s}=\{z\in\mathcal Z_+:k\leq K_{\max}\}$. By $0\leq h_z\leq1$ and Eq.~\eqref{eq:stratified-identity},
\begin{align}
 |p_L-\mathbb E[\widehat p_L]|
 &\leq\Gamma\sum_{z\in\mathcal Z_+:k>K_{\max}}\pi_zh_z\notag\\
 &\leq\Gamma\widetilde{\mathbb P}(K>K_{\max},U>t_{\rm ec})
 \leq\Gamma\widetilde{\mathbb P}(K>K_{\max})=B_{\rm tr}.
 \label{eq:appb-tail-bias}
\end{align}
Adding the statistical bound and Eq.~\eqref{eq:appb-tail-bias} gives Eq.~\eqref{eq:confidence} with probability at least $1-\delta_{\rm MC}$.
\end{proof}

Proposition~\ref{prop:error} also applies when the allocation is set from preliminary samples. The counts $N_z$ are set from the failure rates estimated from these preliminary samples, new samples are then drawn independently of them, and only the new samples are used in Eq.~\eqref{eq:estimator}. Conditional on any outcome of the preliminary samples, the counts $N_z$ are determined, so the proof above bounds the probability of exceeding the error bound by $\delta_{\rm MC}$, and averaging over these outcomes keeps the overall probability at most $\delta_{\rm MC}$.

\subsubsection{Optimal allocation}\label{app:optimal-allocation}

We now prove that the allocation of Eq.~\eqref{eq:optimal-allocation-main} minimizes the variance. Without truncation, the sums below run over the strata in $\mathcal Z_+$. If the failure rate $h_z$ of a stratum is known exactly to be $0$ or $1$, its contribution is included directly and the stratum is left out of the random allocation. For the remaining strata, the Cauchy--Schwarz inequality gives
\begin{equation}
 \Bigl(\sum_z\pi_z\sqrt{h_z(1-h_z)}\Bigr)^2
 \leq\Bigl(\sum_z\frac{\pi_z^2h_z(1-h_z)}{N_z}\Bigr)
       \Bigl(\sum_zN_z\Bigr).
 \label{eq:appc-cauchy}
\end{equation}
Multiplying both sides by $\Gamma^2/N_{\mathrm{MC}}$ and using Eq.~\eqref{eq:variance} gives $\operatorname{Var}(\widehat p_L)\geq\Gamma^2S^2/N_{\mathrm{MC}}$, where $S$ is the stratified standard deviation of Eq.~\eqref{eq:optimal-allocation-main}. Equality holds if and only if $N_z$ is proportional to $\pi_z\sqrt{h_z(1-h_z)}$, which is Eq.~\eqref{eq:optimal-allocation-main}. Setting the standard error $\Gamma S/\sqrt{N_{\mathrm{MC}}}$ equal to $\varepsilon p_L$ gives Eq.~\eqref{eq:optimal-required-samples-main}. A direct sample has variance $p_L(1-p_L)$, and the same condition gives the direct sample count $N_{\mathrm{dir}}=(1-p_L)/(\varepsilon^2p_L)$ of Sec.~\ref{sec:classical-sampling}. These counts refer to the standard error, whereas Proposition~\ref{prop:error} bounds the error at a given confidence level.

For integer allocations, first find the total count $N_{\mathrm{MC}}$ under the optimal continuous allocation, and then assign $N_z=\lceil N_z^{\rm opt}\rceil$ samples to each stratum that requires random samples. Every count is at least its continuous allocation, so the variance cannot increase, and the total sample count increases by at most $|\mathcal Z_+|$. In the low-noise limit with the code held constant, this is a constant independent of $\tau$ and leaves the order unchanged.

\subsubsection{Sign overhead}\label{app:sign-overhead}

We prove Eq.~\eqref{eq:gamma-bound} and show that it is preserved under further merging by physical Pauli operator or by syndrome class.

\begin{proof}[Proof of Eq.~\eqref{eq:gamma-bound}]
First compute the normalization. Write $x_i=\log(1-2q_i)$. Then
\begin{equation}
 g_i=
 \begin{cases}
  1,&q_i\geq0\quad(x_i\leq0),\\
  1-2q_i=e^{x_i},&q_i<0\quad(x_i>0),
 \end{cases}
 \label{eq:appb-factor-norm}
\end{equation}
so $\log\Gamma=\sum_i[x_i]_+$, where $[x]_+=\max\{x,0\}$.

We now prove the uniform bound from the physical model. Apply the local estimates of Appendix~\ref{app:factor-bounds} to each noise source in Eq.~\eqref{eq:local-noise}, with $j$ marking its parameters and remainders. Let $N_{\mathrm{loc},j}=4^{r_j}$ and assume $0\leq\eta_j\leq\eta<1/2$. Equation~\eqref{eq:appa-factor-remainder} writes the local log parameter as $\xi_{j,a}=-2p_j(a)+\nu_{j,a}$. Since $p_j(a)\geq0$ and the logarithmic remainder satisfies $\rho_{j,Q}\geq0$, we have
\begin{equation}
 [\xi_{j,a}]_+\leq[\nu_{j,a}]_+
 \leq\frac2{N_{\mathrm{loc},j}}
        \sum_{Q\ne I:\chi_Q(a)=1}\rho_{j,Q}.
 \label{eq:appb-positive-part}
\end{equation}
Sum over $a\ne I$. For any nonidentity $Q$, exactly $N_{\mathrm{loc},j}/2$ local Pauli operators commute with $Q$, and after the identity is excluded, exactly $N_{\mathrm{loc},j}/2-1$ values of $a$ contribute. Interchanging the sums gives
\begin{equation}
 \sum_{a\ne I}[\xi_{j,a}]_+
 \leq\frac2{N_{\mathrm{loc},j}}\left(\frac{N_{\mathrm{loc},j}}{2}-1\right)
      \sum_{Q\ne I}\rho_{j,Q}
 =\frac{N_{\mathrm{loc},j}-2}{N_{\mathrm{loc},j}}\sum_{Q\ne I}\rho_{j,Q}.
 \label{eq:appb-positive-count}
\end{equation}
By Eqs.~\eqref{eq:appa-local-log-remainder-bound} and \eqref{eq:appa-local-square-sum} and the relation $\eta_j\leq\eta$,
\[
 \sum_{Q\ne I}\rho_{j,Q}
 \leq\frac{2}{1-2\eta}\sum_{Q\ne I}\zeta_{j,Q}^2
 \leq\frac{N_{\mathrm{loc},j}\eta_j^2}{1-2\eta}.
\]
Substitution into Eq.~\eqref{eq:appb-positive-count} gives
\begin{equation}
 \sum_{a\ne I}[\xi_{j,a}]_+
 \leq\frac{(N_{\mathrm{loc},j}-2)\eta_j^2}{1-2\eta}.
 \label{eq:appb-local-gamma}
\end{equation}
For each retained syndrome class, the aggregate parameter satisfies $x_i=\sum_{(j,a)\in C_i}\xi_{j,a}$, where $C_i$ is the set of local factors merged into factor $i$. The positive part satisfies $[\sum_{\ell}y_\ell]_+\leq\sum_{\ell}[y_\ell]_+$, and the syndrome classes are disjoint, so
\begin{align}
 \log\Gamma=\sum_i[x_i]_+
 &\leq\sum_j\sum_{a\ne I}[\xi_{j,a}]_+\notag\\
 &\leq\sum_j\frac{(4^{|\gamma_j|}-2)\eta_j^2}{1-2\eta}
 \leq\frac{4^{r_{\max}}-2}{1-2\eta}\sum_j\eta_j^2.
 \label{eq:appb-global-gamma}
\end{align}
The last step uses $|\gamma_j|\leq r_{\max}$, and the result is Eq.~\eqref{eq:gamma-bound}. Removing trivial syndrome classes that do not affect the target can only decrease the sum of positive parts on the left, so the bound still holds. This completes the proof.
\end{proof}

\subsection{Classical sample complexity}
\label{app:efficiency}

\begin{proof}[Proof of the first part of Theorem~\ref{thm:efficiency}]
Under the assumptions of Theorem~\ref{thm:efficiency}, we have $\Gamma=1$ and $R=0$, and the auxiliary distribution is the product distribution of the nonnegative factors, denoted by $\mathbb P_\tau$. Take $\tau_0$ small enough that $c_+\tau_0\le1/2$. For $0<\tau\le\tau_0$, any selection with $K(\boldsymbol a)=k$ satisfies
\begin{equation}
 2^{-m}\prod_{i:a_i=1}q_i(\tau)
 \leq\mathbb P_\tau(\boldsymbol A=\boldsymbol a)
 =\prod_{i:a_i=1}q_i(\tau)\prod_{i:a_i=0}(1-q_i(\tau))
 \leq c_+^k\tau^k.
 \label{eq:appc-path-order}
\end{equation}
By the definition of $d_\star$, there is a failing selection of $d_\star$ factors. Applying Eqs.~\eqref{eq:comparable-positive} and~\eqref{eq:appc-path-order} to this selection gives $p_L\ge 2^{-m}(c_-\tau)^{d_\star}$. Failures are confined to $K\geq d_\star$, so
\begin{equation}
 p_L\leq\mathbb P_\tau(K\geq d_\star)
 \leq\sum_{k=d_\star}^{m}\binom{m}{k} c_+^k\tau^k
 =O(\tau^{d_\star}).
 \label{eq:appc-failure-upper}
\end{equation}
Consequently, $p_L=\Theta(\tau^{d_\star})$. The asymptotic constants may depend on the code, the number of factors, and $c_\pm$, but they are independent of $\tau$.

For a stratum with $k<d_\star$, we have $h_z=0$. Using $\sqrt{h_z(1-h_z)}\leq1/2$ and the disjointness of the strata gives
\begin{equation}
 S(\tau)=\sum_{z\in\mathcal Z_+}\pi_z\sqrt{h_z(1-h_z)}
 \leq\frac12\mathbb P_\tau(K\geq d_\star)
 =O(\tau^{d_\star}),
 \label{eq:appc-s-order}
\end{equation}
so $S(\tau)=O(p_L)$. Hence $C_{\mathrm{MC}}(n,d):=\sup_{0<\tau\le\tau_0} S(\tau)^2/p_L(\tau)^2<\infty$. Since $\Gamma=1$, Eq.~\eqref{eq:optimal-required-samples-main} gives
\[
 N_{\mathrm{MC}}^{\rm opt}
 =\frac{S(\tau)^2}{\varepsilon^2p_L(\tau)^2}
 \le\frac{C_{\mathrm{MC}}(n,d)}{\varepsilon^2}
 =O(\varepsilon^{-2})
\]
for a fixed code, which proves Eq.~\eqref{eq:sample-advantage}.
\end{proof}

For direct sampling, $p_L=\Theta(\tau^{d_\star})$ and $d_\star\ge1$ give $N_{\mathrm{dir}}=(1-p_L)/(\varepsilon^2p_L)=\Theta(\varepsilon^{-2}\tau^{-d_\star})$.

\subsection{Syndrome learning versus direct logical counting}\label{app:quantum-sampling}

This subsection proves Theorem~\ref{thm:records} and the comparison with direct logical counting that follows it. Throughout this subsection, the factors are the $m_{\mathrm{cls}}$ syndrome class factors of Sec.~\ref{sec:identifiability}, and the decoder is that of Proposition~\ref{prop:uniqueness}. For brevity, write $f(q)=p_L(q)$.

\subsubsection{Conversion to coefficient accuracy}\label{app:sensitivity}

By Eqs.~\eqref{eq:configuration-error} and \eqref{eq:selection-sum}, $f$ is a polynomial in the coefficients, and this holds for signed factors as well. Write $q(\tau)$ for the true coefficients as a function of the noise scale. Fix a normalized neighborhood radius $\Delta>0$, which gives a coefficient neighborhood of radius $\Delta\tau$. For $0<\tau\le\tau_0$, assume that $f$ is positive in every neighborhood $\|w-q(\tau)\|_\infty\le\Delta\tau$, and define
\begin{equation}
 C_{\rm sens}:=\max\!\left\{1,\Delta^{-1},
 \sup_{\substack{0<\tau\le\tau_0\\
                 \|w-q(\tau)\|_\infty\le\Delta\tau}}
       \tau\frac{\|\nabla f(w)\|_1}{f(w)}\right\}.
 \label{eq:logical-uniform-M}
\end{equation}
If the supremum is finite, the gradient bound~\eqref{eq:logical-gradient-bound} holds uniformly in these neighborhoods, and any larger valid bound also gives the accuracy bound below. The definition includes $\Delta^{-1}$ so that the coefficient tolerance stays within the neighborhood radius. When $\|\widehat q-q\|_\infty\le\Delta\tau$, the segment between $q$ and $\widehat q$ lies in the neighborhood, so
\begin{align}
 \left|\log\frac{f(\widehat q)}{f(q)}\right|
 &=\left|\int_0^1\nabla\log f(q+s(\widehat q-q))^{\mathsf T}
                      (\widehat q-q)\,\mathrm ds\right|\notag\\
 &\le\frac{C_{\rm sens}}{\tau}\|\widehat q-q\|_\infty.
 \label{eq:learning-relative-transfer}
\end{align}
Exponentiating gives
\begin{equation}
 \frac{|f(\widehat q)-f(q)|}{f(q)}
 \le\exp\!\left(\frac{C_{\rm sens}}{\tau}
 \|\widehat q-q\|_\infty\right)-1.
 \label{eq:logical-relative-transfer}
\end{equation}
For $0<\varepsilon_{\rm lr}\le1$, we have $\log(1+\varepsilon_{\rm lr})\le1$, which together with $C_{\rm sens}\ge \Delta^{-1}$ yields $\varepsilon_q\le\Delta\tau$. Thus, the choice of Eq.~\eqref{eq:logical-noise-tolerance} meets both the neighborhood requirement and the logical accuracy requirement.

\subsubsection[Relative gradient for positive coefficients]{Relative gradient for positive coefficients}\label{app:positive-gradient}

Suppose that Eq.~\eqref{eq:comparable-positive} holds and $1\le d_\star<\infty$. Take $\Delta=c_-/2$ in Eq.~\eqref{eq:logical-uniform-M} and restrict $\tau_0$ so that $c_+\tau_0\le1/4$, as in Lemma~\ref{lem:physical-to-factor}. For any $w$ in the neighborhood, $\Delta\tau\le w_i\le 3q_i/2\le1/2$. Under $\mathbb P_w$, the selections $A_i$ are independent Bernoulli variables with means $w_i$. Write $F$ for $F(E(\boldsymbol A))$ and $\mu=\mathbb E_w K=\sum_iw_i$.

The decoder fixes the set of failing selections independently of $w$. Differentiating the probability of a selection $\boldsymbol a$ in Eq.~\eqref{eq:selection-sum} multiplies it by $a_i/w_i-(1-a_i)/(1-w_i)$. Dividing by $f(w)=\mathbb P_w(F=1)>0$ gives
\begin{equation}
 \partial_i\log f(w)=
 \mathbb E_w\!\left[\frac{A_i}{w_i}-\frac{1-A_i}{1-w_i}\,\middle|\,F=1\right].
 \label{eq:sens-score}
\end{equation}
Summing the absolute values and using $K=\sum_i A_i$ yields
\begin{equation}
 \tau\|\nabla\log f(w)\|_1
 \le \frac{\mathbb E_w[K\mid F=1]}{\Delta}+2m_{\mathrm{cls}}\tau.
 \label{eq:sens-conditional}
\end{equation}
To bound this conditional mean, take one failing selection of $d_\star$ factors. Since $\log(1-w_i)\ge-2w_i$,
\begin{equation}
 f(w)\ge(\Delta\tau)^{d_\star}\prod_i(1-w_i)
 \ge(\Delta\tau)^{d_\star}e^{-2\mu}.
 \label{eq:sens-failure-lower}
\end{equation}
For $s>0$, Jensen's inequality and independence give
\begin{equation}
 e^{s\mathbb E_w[K\mid F=1]}
 \le\mathbb E_w[e^{sK}\mid F=1]
 \le\frac{\prod_i[1+w_i(e^s-1)]}{f(w)}
 \le\frac{\exp[\mu(e^s-1)]}{f(w)}.
 \label{eq:sens-moment}
\end{equation}
Taking logarithms and choosing $s=\nu^{-1}\log(1/(\Delta\tau))$ for any fixed $\nu>1$ gives
\begin{equation}
 \mathbb E_w[K\mid F=1]
 \le\frac{d_\star\log(1/(\Delta\tau))+\mu(e^s+1)}s
 \le \nu d_\star+\frac{2\nu\mu}{(\Delta\tau)^{1/\nu}\log 2}.
 \label{eq:sens-mean}
\end{equation}
Let $M$ satisfy $\mu\le M\tau$ throughout the neighborhood. We may take $M=(c_++\Delta)m_{\mathrm{cls}}$, or $M=9bJ/4$ under Eq.~\eqref{eq:comparable-physical} by the sum bound in Lemma~\ref{lem:physical-to-factor}. Substituting Eq.~\eqref{eq:sens-mean} into Eq.~\eqref{eq:sens-conditional} and taking the supremum in Eq.~\eqref{eq:logical-uniform-M} gives
\begin{equation}
 C_{\rm sens}\le
 \max\!\left\{1,\Delta^{-1},
 \frac{\nu d_\star}{\Delta}
 +\frac{2\nu M\tau_0^{1-1/\nu}}{\Delta^{1+1/\nu}\log 2}
 +2m_{\mathrm{cls}}\tau_0\right\}.
 \label{eq:logical-positive-M}
\end{equation}
Since $m_{\mathrm{cls}}\Delta\le M$, this is $O(d_\star)$ for fixed $\Delta,\nu$ whenever $\tau_0\le1$ and $M\tau_0^{1-1/\nu}=O(d_\star)$. For a fixed code, it suffices to take $\tau_0\le\min\{1,(d_\star/M)^{\nu/(\nu-1)}\}$ in addition to the coefficient bounds. With uniform $c_\pm$, the same conclusion holds for any family with $m_{\mathrm{cls}}=O(d_\star^\nu)$ and $m_{\mathrm{cls}}\tau_0=O(1)$, since $m_{\mathrm{cls}}\tau_0^{1-1/\nu}=m_{\mathrm{cls}}^{1/\nu}(m_{\mathrm{cls}}\tau_0)^{1-1/\nu}$.

On the event in Eq.~\eqref{eq:learning-guarantee}, the learned coefficients obey bounds of the same form as Eq.~\eqref{eq:comparable-positive}. Choosing $0<\Delta<c_-$ in Eq.~\eqref{eq:logical-uniform-M} gives $\varepsilon_q\le\Delta\tau$, so this event yields
\[
	(c_--\Delta)\tau\le\widehat q_c\le(c_++\Delta)\tau
\]
for every nonzero syndrome class $c$. Hence, the learned coefficients satisfy the coefficient assumption of Eq.~\eqref{eq:comparable-positive} with modified constants, and Eq.~\eqref{eq:sample-advantage} also applies to $p_L(\widehat q)$ with $C_{\mathrm{MC}}(n,d)$ chosen uniformly over these bounds.

For signed coefficients, positivity of $f$ and the bound in Eq.~\eqref{eq:logical-gradient-bound} remain assumptions.

\subsubsection{Record counts of the two approaches}\label{app:record-counts}

\begin{proof}[Proof of Theorem~\ref{thm:records}]
Fix the code, the noise source structure of Eq.~\eqref{eq:global-noise}, and an observable set satisfying the near-isometry condition. Under $\eta=O(\tau)$, Eq.~\eqref{eq:learning-spectrum-bounds} and Proposition~\ref{prop:beta-bound} give
\begin{equation}
 \phi=O(\tau),\qquad
 \lambda^-=1-O(\tau),\qquad
 \beta=1+O(\tau).
 \label{eq:appc-weak-noise-spectrum}
\end{equation}
In Proposition~\ref{prop:parameter-inversion}, choose $\varepsilon_q$ from Eq.~\eqref{eq:logical-noise-tolerance}. Since $\varepsilon_{\rm lr}/2\le\log(1+\varepsilon_{\rm lr})\le\varepsilon_{\rm lr}$, Eq.~\eqref{eq:learning-parameter-tolerance} gives
\begin{equation}
 \varepsilon_q=\Theta(\varepsilon_{\rm lr}\tau/C_{\rm sens}),\qquad
 \rho_q=\Theta(\varepsilon_q),\qquad \psi=\Theta(\varepsilon_q).
 \label{eq:appc-quantum-tolerance-scale}
\end{equation}
Using $\phi\le J\eta$ from Appendix~\ref{app:learning-spectrum} in the Bernstein bound gives
\begin{equation}
 \frac{\phi+\psi/3}{\psi^2}
 =O\!\left(\frac{J\tau}{\varepsilon_q^2}+\frac1{\varepsilon_q}\right)
 =O\!\left(\frac{JC_{\rm sens}^2}{\tau\varepsilon_{\rm lr}^2}\right),
 \label{eq:appc-record-scale}
\end{equation}
where $J\ge1$, $C_{\rm sens}\ge1$, and $\varepsilon_{\rm lr}\le1$. Substitution into Eq.~\eqref{eq:learning-bernstein-count} gives Eq.~\eqref{eq:learning-low-noise-count} with $C_{\mathrm{syn}}(n,d)=JC_{\rm sens}^2\log(2N_{\mathrm{mes}}/\delta_{\rm s})$. On the success event of Proposition~\ref{prop:parameter-inversion}, $\|\widehat q-q\|_\infty\le\varepsilon_q$, and Eq.~\eqref{eq:logical-relative-transfer} gives the logical accuracy of Eq.~\eqref{eq:learning-relative-guarantee}.
\end{proof}

Under Eq.~\eqref{eq:comparable-physical}, $C_{\rm sens}=O(d_\star)$ by Appendix~\ref{app:positive-gradient}, so
\begin{equation}
 C_{\mathrm{syn}}(n,d)=O\!\left(Jd_\star^2\log\frac{2N_{\mathrm{mes}}}{\delta_{\rm s}}\right).
 \label{eq:quantum-degree-count}
\end{equation}
Appendix~\ref{app:scdist-records} gives the range in which this estimate is uniform across codes.

For direct counting, we use the concentration bound of Eq.~\eqref{eq:learning-bernoulli-bernstein}. For independent $Y_j\sim\operatorname{Bernoulli}(p_L)$, let $\widehat p_L^{\rm dir}=N_{\mathrm{dir}}^{-1}\sum_jY_j$ and take the deviation to be $\varepsilon p_L$. This gives
\begin{equation}
 \mathbb P\!\left(|\widehat p_L^{\rm dir}-p_L|>\varepsilon p_L\right)
 \le2\exp\!\left[-\frac{N_{\mathrm{dir}}p_L\varepsilon^2}{2(1+\varepsilon/3)}\right]
 \le2e^{-N_{\mathrm{dir}}p_L\varepsilon^2/3},
 \qquad 0<\varepsilon\le1.
 \label{eq:appc-multiplicative-chernoff}
\end{equation}
Requiring the right-hand side to be at most $\delta$ yields the sufficient number of records
\begin{equation}
 N_{\mathrm{dir}}^{\rm suf}
 =\left\lceil\frac{3}{p_L\varepsilon^2}\log\frac2\delta\right\rceil.
 \label{eq:quantum-direct-count}
\end{equation}
For a fixed code under Eq.~\eqref{eq:comparable-positive}, Appendix~\ref{app:efficiency} gives $p_L=\Theta(\tau^{d_\star})$, so the sufficient count for direct counting scales as $\tau^{-d_\star}$.

Finally, we combine the errors of learning and of classical evaluation, as in Sec.~\ref{sec:total-error}. Conditional on each successful learned output $\widehat q$, apply Proposition~\ref{prop:error} with independent main samples. The conditional failure probability is at most $\delta_{\rm MC}$. Including the failure probabilities of observable selection and learning, with probability at least $1-\delta_{\rm d}-\delta_{\rm s}-\delta_{\rm MC}$ we have
\[
 |\widehat p_L-p_L|
 \le\varepsilon_{\rm lr}p_L+B_{\rm MC}+B_{\rm tr},
\]
where the statistical bound and the truncation bound are computed under the learned model. Take $\varepsilon_{\rm lr}=\varepsilon/3$ and require $B_{\rm MC}+B_{\rm tr}\le(\varepsilon/3)f(\widehat q)$. On successful learning, $f(\widehat q)\le(1+\varepsilon/3)p_L$, which gives
\[
 \frac{|\widehat p_L-p_L|}{p_L}
 \le\frac\varepsilon3+
        \frac\varepsilon3\left(1+\frac\varepsilon3\right)
 \le\varepsilon,\qquad 0<\varepsilon\le1.
\]

\subsection[Code size and minimum failure order]{Code size and minimum failure order}\label{app:scdist}

We now allow the code and decoder to vary. Assume Eq.~\eqref{eq:comparable-physical} with a common $\alpha_-$, bounded source sizes, and $0<\tau\le\tau_0$ as in Lemma~\ref{lem:physical-to-factor}. Thus, $\Gamma=1$ and $R=0$. We use $d_\star$ for the minimum failure order of the factors in each bound and assume $1\le d_\star<\infty$. If the decoder corrects all errors of weight below $d/2$, then $d_\star\ge\lceil d/(2r_{\max})\rceil$ since $\wt(E)\le U\le r_{\max}K$.

Two numbers summarize the strata in $\mathcal Z_+$, the total probability $W=\sum_{z\in\mathcal Z_+}\pi_z$ and the mean failure rate $\bar h=p_L/W$. Writing $\pi_z\sqrt{h_z(1-h_z)}=\sqrt{\pi_zh_z}\sqrt{\pi_z(1-h_z)}$ and applying the Cauchy--Schwarz inequality gives
\begin{equation}
 S^2\le\Bigl(\sum_{z\in\mathcal Z_+}\pi_zh_z\Bigr)
       \Bigl(\sum_{z\in\mathcal Z_+}\pi_z(1-h_z)\Bigr)
 =p_L(W-p_L).
 \label{eq:scdist-decomp}
\end{equation}
For a relative standard error $\varepsilon$, Eq.~\eqref{eq:optimal-required-samples-main} then yields
\begin{equation}
 N_{\mathrm{MC}}^{\rm opt}=\frac{S^2}{\varepsilon^2p_L^2}
 \le\frac{1-\bar h}{\varepsilon^2\bar h}.
 \label{eq:scdist-opt-count}
\end{equation}
The right-hand side is the count for drawing from the conditional distribution given $U>t_{\rm ec}$ and multiplying the failure fraction by $W$. For $0<\bar h<1$ and $S>0$, comparison with direct sampling gives
\begin{equation}
 \frac{N_{\mathrm{dir}}}{N_{\mathrm{MC}}^{\rm opt}}
 \ge\frac{1-W\bar h}{W(1-\bar h)}\ge\frac1W .
 \label{eq:scdist-gain}
\end{equation}
The factor $1/W$ arises because a directly drawn error lies outside the zero-failure region only with probability $W$. The remaining count is set by $\bar h$.

\subsubsection[Classical sampling gain]{Classical sampling gain}
\label{app:scdist-geometry}

Some strata in $\mathcal Z_+$ may have $K<d_\star$. They have $h_z=0$, so omitting them leaves both $S$ and $p_L$ unchanged. Applying Eq.~\eqref{eq:scdist-decomp} to the remaining strata gives $S^2\le p_L(W_\star-p_L)$, where $W_\star=\Pr(U>t_{\rm ec},K\ge d_\star)$. Hence
\[
 \frac{N_{\mathrm{MC}}^{\rm opt}}{N_{\mathrm{dir}}}
 \le\frac{W_\star-p_L}{1-p_L}\le W_\star\le W.
\]
This restriction is used only in the proof. The sampling algorithm need not know $d_\star$.

Let $x=\sum_iq_i/d_\star$. For $y\ge1$, independence and $1+t\le e^t$ give
\[
 W_\star\le\Pr(K\ge d_\star)\le\frac{\mathbb E[y^K]}{y^{d_\star}}
 =\frac{\prod_i[1+q_i(y-1)]}{y^{d_\star}}
 \le\left[\frac{e^{x(y-1)}}{y}\right]^{d_\star}.
\]
For $0<x<1$, taking $y=1/x$ gives
\begin{equation}
 \frac{N_{\mathrm{MC}}^{\rm opt}}{N_{\mathrm{dir}}}
 \le W_\star\le (xe^{1-x})^{d_\star}.
 \label{eq:scdist-W}
\end{equation}
Since $xe^{1-x}$ increases on $(0,1)$, the bound also holds with any larger $x<1$, for example $m_{\mathrm{phy}}c_+\tau/d_\star$ for the physical factors when this quantity is below one. For nonnegative coefficients and $0<p_L<1$, Eq.~\eqref{eq:scdist-W} requires no lower bound on the individual $q_i$.

\emph{A bound on the sample count.} With $x=\mathbb E[K]/d_\star$, one failing selection of $d_\star$ factors gives $p_L\ge(c_-\tau)^{d_\star}e^{-2xd_\star}$ by the argument of Eq.~\eqref{eq:sens-failure-lower}. Using $c_-=\alpha_-/4$ and $\sum_i q_i\le3bJ\tau/2$ from Lemma~\ref{lem:physical-to-factor}, for $x<1$ we obtain
\[
 1+\varepsilon^2N_{\mathrm{MC}}^{\rm opt}
 \le\frac{W_\star}{p_L}
 \le\left(\frac{xe^{1+x}}{c_-\tau}\right)^{d_\star}
 \le\left[\frac{e^2}{c_-}\min\!\left\{\frac{3bJ}{2d_\star},\frac1\tau\right\}\right]^{d_\star}.
\]
Thus, if $x<1$ throughout $0<\tau\le\tau_0$, then $C_{\mathrm{MC}}(n,d)\le [3e^2bJ/(2c_-d_\star)]^{d_\star}-1$. Let $n$ be the number of physical qubits. If each physical qubit belongs to a bounded number of noise sources, then $J=O(n)$, and hence $C_{\mathrm{MC}}(n,d)\le(Cn/d_\star)^{d_\star}-1$ for a constant $C$ independent of $n$ and $d$. In this case, if $d_\star=\Theta(d)$, then $x=O(n\tau/d)$, so $x<1$ holds when $n\tau/d$ is sufficiently small.

\emph{Square-root allocation.} For a fixed code, suppose the lowest retained order is $d_\star$ and has a single stratum $z_\star$. Its probability is $\pi_\star=\Theta(\tau^{d_\star})$ and $h_\star$ is bounded away from zero by Eq.~\eqref{eq:appc-path-order}. Every other retained stratum requires at least $d_\star+1$ factors. Thus, the continuous allocation $N_z\propto\sqrt{\pi_z}$ assigns a fraction $1-O(\sqrt{\tau})$ to $z_\star$. Equation~\eqref{eq:variance} gives $\varepsilon^2N_{\rm MC}=(1-h_\star)/h_\star+O(\sqrt{\tau})$, with the same leading term as under optimal allocation.

For example, in the model of Sec.~\ref{sec:numerics-setup} with $d=4k-1$, $t_{\rm ec}=2k-1$ and $U\le2K$. Hence, $K\ge k$ on $\mathcal Z_+$ and $K=k$ requires $U=2k$. A logical $X$ column is a product of $2k-1$ disjoint $XX$ edges and one single-qubit $X$. Splitting these $2k$ factors into equal halves gives errors with the same syndrome that differ by a logical operator. At least one half fails, so $d_\star=k$. The same argument holds for any fixed selection of the other factors. Each half, with the other half absent, has probability at least $[c_-\tau(1-c_+\tau)]^k$. Thus, $p_L\ge[c_-\tau(1-c_+\tau)]^k$ in this example even when $x\ge1$.

\subsubsection[Uniform syndrome record bound]{Uniform syndrome record bound}
\label{app:scdist-records}

Assume the uniqueness and near-isometry conditions of Theorem~\ref{thm:records} with fixed $\kappa$. Merging by syndrome class preserves $p_L$ and hence its lowest order $d_\star$ by the bounds in Appendix~\ref{app:efficiency} for each fixed code. Take $\eta=b\tau$ and choose $\tau_0\le1$ in Eq.~\eqref{eq:physical-noise-threshold} so that $J\tau_0=O(1)$ and $J\tau_0^{1-1/\nu}=O(d_\star)$ for some fixed $\nu>1$. For any code, it suffices to impose the additional bound
\[
 \tau_0\le\min\!\left\{\frac1J,\left(\frac{d_\star}{J}\right)^{\nu/(\nu-1)}\right\}.
\]
For families with $J=O(d_\star^\nu)$, the condition $J\tau_0=O(1)$ alone implies $J\tau_0^{1-1/\nu}=J^{1/\nu}(J\tau_0)^{1-1/\nu}=O(d_\star)$.

With $\Delta=\alpha_-/8$ and $M=9bJ/4$, Eq.~\eqref{eq:logical-positive-M} gives $C_{\rm sens}=O(d_\star)$ uniformly. Also $J_{\mathrm{obs}}\le J$ and $L\le(4^{r_{\max}}-1)J$, so Eq.~\eqref{eq:learning-spectrum-scale} bounds $\lambda^-$ away from zero and $\beta$ from above uniformly. Thus, $\psi=\Theta(\varepsilon_q)$ in Eq.~\eqref{eq:appc-quantum-tolerance-scale} with constants independent of the code. At fixed confidence, choosing $N_{\mathrm{mes}}=O(m_{\mathrm{cls}}\log(m_{\mathrm{cls}}+1))$ as in Proposition~\ref{prop:random-observables} gives, by Eq.~\eqref{eq:quantum-degree-count},
\begin{equation}
 C_{\mathrm{syn}}(n,d)=O\!\left(Jd_\star^2\log(m_{\mathrm{cls}}+1)\right).
 \label{eq:scdist-records}
\end{equation}
In particular, if $J=O(n)$ and $d_\star=\Theta(d)$, then $m_{\mathrm{cls}}\le(4^{r_{\max}}-1)J$ gives $C_{\mathrm{syn}}(n,d)=O(nd^2\log n)$.

\section{Details of the numerical experiments}\label{app:numerics}

\subsection{Noise and decoder}\label{app:numerics-noise}

In the notation of Eq.~\eqref{eq:local-noise}, each code has $d^2$ noise sources on individual qubits and $2d(d-1)$ noise sources on pairs of neighboring qubits. Let $\mu_1$ and $\mu_2$ be the respective mean total error rates, which satisfy
\[
 \mu_1=0.15\mu_2,\qquad
 \frac{d^2\mu_1+2d(d-1)\mu_2}{d^2+2d(d-1)}=\bar\eta.
\]
Here $\bar\eta$ is the mean used to generate the noise instances, whereas $\eta$ is the uniform upper bound of the analysis. For a noise source with $L$ nonidentity Pauli operators, the probabilities are generated as independent lognormal variables,
\begin{equation}
 \begin{gathered}
 \log p_j(a)\sim\operatorname{Normal}\!\Bigl(
 \log\frac{\mu_w}{L}-\frac12\log(1+L/9), \log(1+L/9)\Bigr),\\
 L=4^w-1,\quad w=1,2,
 \end{gathered}
 \label{eq:numerical-noise}
\end{equation}
where the two arguments are the mean and the variance and $w$ is the support size, so that a noise source on two qubits also allows Pauli operators that act on only one of them. With this choice the relative standard deviation of the total error rate of a noise source is $1/3$ before resampling. A noise source with $\sum_{a\ne I}p_j(a)\ge1/2$ is regenerated, and the remaining probability is assigned to the identity. Only the sampling seed changes across trials.

All runs use minimum-weight perfect matching and count any nontrivial logical Pauli operator as a failure. Both experiments use the same compiled PyMatching decoder through Sinter, with uniform edge weights and merged parallel edges. The direct method in the classical comparison samples the original noise channels, and the stratified method combines factors with the same physical Pauli operator. The learning experiment keeps one representative per nonzero syndrome class of Eq.~\eqref{eq:syndrome-class} and uses the same decoder for the learned estimate and for the reference from the known model.

\subsection{Classical accuracy and runtime}\label{app:numerics-classical}

In the timed runs, the cumulative number of classical samples starts at $10^5$ and doubles at each checkpoint. In each additional batch, every stratum in $\mathcal Z_{\rm s}$ first receives $200$ samples, and the rest are allocated in proportion to $\sqrt{\pi_z}$, so that every stratum in $\mathcal Z_{\rm s}$ has a positive allocation without prior knowledge of $h_z$. At each checkpoint, Clopper--Pearson intervals are constructed for the binomial failure counts in the strata, their endpoints are combined with the weights $\Gamma(-1)^r\pi_z$, and the truncation bound is added. The total failure probability $0.05$ is split equally across up to $64$ checkpoints and all sampled strata, so that coverage is preserved at stopping. Direct sampling uses the same procedure for a single binomial count. For an interval $[p_-,p_+]$ around the point estimate $\widehat p_L$, the stopping criterion is
\begin{equation}
 R_{\rm MC}=\max\{\widehat p_L-p_-,\,p_+-\widehat p_L\},\quad
 p_->0,\quad \frac{R_{\rm MC}}{p_-}\le0.1,
 \label{eq:numerical-stop}
\end{equation}
where $R_{\rm MC}$ is the radius of the interval. The cutoff is set by $\Gamma\widetilde{\mathbb P}(K>K_{\max})\le10^{-20}$, with the tail probability computed from the known factor probabilities. Figure~\ref{fig:results-accuracy} compares the two estimates at stopping. The stratified validation trials reuse the final stratum allocations with new samples. In the direct validation trials, we sample in batches which noise sources act in each shot. When $k$ sources act, at most $2k$ qubits are affected, so shots with $2k\le(d-1)/2$ are counted as successes without decoding. These shots are included in the reported shot counts.

The two methods run in succession in the computing environment of Sec.~\ref{sec:numerics-setup}, with one numerical-library thread per worker process. The reported runtime is the sum of the elapsed times of the individual run sessions, including model construction, table construction, process startup, sampling, decoding, interval computation, and the saving of results. Pauses between sessions and plotting are excluded. Figure~\ref{fig:results-cost} reports the recorded time of one complete evaluation.

\subsection{Syndrome learning and record counts}\label{app:numerics-quantum}

The syndrome records are generated by Stim. The $N_{\mathrm{mes}}$ observables of Sec.~\ref{sec:numerics-quantum} are chosen uniformly without replacement from the nonzero stabilizer products. For $d=5,7,9,11,13,15$, the values of $m_{\mathrm{cls}}$ are $331,723,1267,1963,2811,3811$. All $N_{\mathrm{mes}}$ statistics are computed from the same batch of $N_{\rm syn}$ syndrome records. The inversion uses diagonally weighted least squares,
\begin{equation}
 \begin{gathered}
 \widehat t=\mathop{\arg\min}_{t\in\mathbb R^{m_{\mathrm{cls}}}}
 \sum_{l=1}^{N_{\mathrm{mes}}}
 \frac{\bigl((At)_l-\log\widehat\lambda_l\bigr)^2}
      {\widehat s_l^2},\\
 \widehat s_l=
 \max\!\left\{\frac{\sqrt{(1-\widehat\lambda_l^2)/N_{\rm syn}}}
                       {\widehat\lambda_l},\,10^{-12}\right\},
 \end{gathered}
 \label{eq:numerical-wls}
\end{equation}
in which $\widehat s_l$ estimates the standard deviation of $\log\widehat\lambda_l$. A failed inversion, including any case with $\widehat\lambda_l\le0$, counts as a failure of the entire group of ten trials. After solving, $\widehat q_c=(1-e^{\widehat t_c})/2$ is computed and negative coefficients are retained. Conditional samples are allocated in proportion to $\sqrt{\pi_z}$, with at least $500$ samples per stratum, and the classical computational error is recorded separately.

At each parameter point, all trials use the same noise instance, the same observables, and the same reference value. The reference $p_{\rm ref}$ comes from independent stratified sampling under the known model, usually with $2\times10^8$ classical samples. At $d=13$ and $d=15$ the counts are increased to $1.6\times10^9$ and $6.4\times10^9$, respectively. For direct sampling, error-stratified sampling, and syndrome learning alike, the relative error in validation trial $b$ is
\begin{equation}
 g_b=\frac{|\widehat p_{L,b}-p_{\rm ref}|}{p_{\rm ref}}.
 \label{eq:numerical-empirical-error}
\end{equation}
A stopping count passes this accuracy check if at least $9$ of the $10$ values of $g_b$ are at most $10\%$ and their mean is at most $10\%$.
At every parameter point, we also repeat the accuracy check using the larger of the two relative deviations from the endpoints of the reference interval. This sensitivity check does not affect the choice of $N_{\rm syn}$. The largest relative radius of the reference intervals is $1.86\%$. Figure~\ref{fig:results-quantum} shows all trials and their classical error bars, and the uncertainty of the reference is tracked separately.

For each fitted model we start with the largest classical sample count used to evaluate a single fit in the pilot trials at that parameter point. We double the cumulative count for the same fit until the classical interval radius satisfies $R_{{\rm MC},b}\le 0.02p_{\rm ref}$. As in Appendix~\ref{app:numerics-classical}, we divide the failure probability $0.05$ among the sampled strata and the possible checkpoints, here $32$.

The direct shot counts in Fig.~\ref{fig:results-quantum}(a,b) are those at which the direct runs stopped according to Eq.~\eqref{eq:numerical-stop}. For syndrome learning, one syndrome record is a full syndrome measurement, and the plotted count is the per-trial record count validated by the accuracy check based on Eq.~\eqref{eq:numerical-empirical-error}. The classical samples used for the reference, for the evaluation after learning, and for the repeated trials are counted separately from the $N_{\rm syn}$ syndrome records of one run.

\end{document}